\documentclass[11pt]{article}
\usepackage[margin=1in]{geometry}
\usepackage{latexsym}
\usepackage{graphics}
\usepackage{amsmath}
\usepackage{amsfonts}
\usepackage{amsthm}
\begin{document}
\bibliographystyle{plain}
\title{Extension of Symmetry and the  Uniqueness of Black Holes.}

\author{Spyros Alexakis\thanks{University of Toronto,
alexakis@math.toronto.edu.}}
\date{} \maketitle

\newcommand{\Ric}{\operatorname{Ric}}
\newcommand{\Hess}{\operatorname{Hess}}
\newcommand{\grad}{\operatorname{grad}}
\newcommand{\MatterField}{{\Psi_{\rm m}}}
\emergencystretch=2em
\def\a{{\alpha}}
\def\b{{\beta}}
\def\be{{\beta}}
\def\ga{\gamma}
\def\Ga{\Gamma}
\def\de{\delta}
\def\De{\Delta}
\def\ep{\epsilon}
\def\eps{\epsilon}
\def\ka{\kappa}
\def\la{\lambda}
\def\La{\Lambda}
\def\si{\sigma}
\def\Si{\Sigma}
\def\om{\omega}
\def\Om{\Omega}
\def\th{\theta}
\def\ze{\zeta}

\def\nab{\partial}
\def\varep{\varepsilon}
\def\vphi{\varphi}
\def\al{\alpha}
\def\les{\lesssim}
\def\c{\cdot}
\def\rh{{\rho}}

\def\AA{{\mathcal A}}
\def\Aa{{\mathcal A}}
\def\BB{{\mathcal B}}
\def\Bb{{\mathcal B}}
\def\CC{{\mathcal C}}
\def\MM{{\mathcal M}}
\def\NN{{\mathcal N}}
\def\II{{I}}

\def\FF{{\mathcal F}}
\def\EE{{\mathcal E}}
\def\HH{{\mathcal H}}
\def\LL{{\mathcal L}}
\def\GG{{\mathcal G}}
\def\TT{{\mathcal T}}
\def\WW{{\mathcal W}}

\def\OO{{\mathcal O}}
\def\SS{{\mathcal S}}

\def\Ss{{\mathcal S}}
\def\UU{{\mathcal U}}
\def\JJ{{\mathcal J}}
\def\KK{{\mathcal K}}
\def\Lie{{\mathcal L}}

\def\PP{{\mathcal P}}
\def\RR{{\mathcal R}}
\def\QQ{{\mathcal Q}}
\def\ZZ{{\mathcal Z}}
\def\VV{{\mathcal V}}

\def\HHb{\underline{\mathcal H}}

\def\A{{\bf A}}
\def\B{{\bf B}}
\def\D{{\bf D}}
\def\F{{\bf F}}
\def\H{{\bf H}}
\def\I{{\bf I}}
\def\J{{\bf J}}
\def\M{{\bf M}}
\def\N{{\bf N}}
\def\L{{\bf L}}
\def\O{{\bf O}}
\def\Q{{\bf Q}}
\def\Z{{Z}}
\def\R{{\bf R}}
\def\P{{\bf P}}
\def\U{{\bf U}}
\def\V{{\bf V}}
\def\K{{\bf K}}
\def\T{{T}}
\def\E{{\bf E}}
\def\X{{\bf X}}
\def\g{{\bf g}}
\def\m{{\bf m}}
\def\t{{\bf t}}
\def\u{{\bf u}}
\def\SSS{{\mathbb S}}
\def\RRR{{\mathbb R}}
\def\MMM{{\mathbb M}}
\def\CCC{{\mathbb C}}
\def\f12{{\frac 1 2}}
\def\ub{\underline{u}}

\def\dual{{\,\,^*}}
\def\div{{\mbox div\,}}
\def\curl{{\mbox curl\,}}
\def\lot{\mbox{ l.o.t.}}
\def\mb{{\,\underline{m}}}
\def\lb{{\,\underline{l}}}
\def\Hb{\,\underline{H}}
\def\Lb{{\,\underline{L}}}
\def\Yb{\,\underline{Y}}
\def\Zb{\,\underline{Z}}
\def\Omb{\underline{\Om}}
\def\Deb{\underline{\De}\,}
\def\deb{{\,\underline{\de}\,}}
\def\Kb{{\,\underline K}}
\def\NNb{\underline{\NN}}

\def\Xh{\,^{(h)}X}
\def\Yh{\,^{(h)}Y}
\def\trch{{\mbox tr}\, \chi}
\def\trchb{{\mbox tr}\, \chib}
\def\chih{{\hat \chi}}
\def\chib{{\underline \chi}}
\def\chibh{{\underline{\chih}}}
\def\phib{{\underline{\phi}}}
\def\etab{{\underline \eta}}
\def\omb{{\underline{\om}}}
\def\bb{{\underline{\b}}}
\def\aa{{\underline{\a}}}

\def\ul{{\underline{l}}}
\def\xib{{\underline{\xi}}}

\def\thb{{\underline{\theta}}}
\def\va{\vartheta}
\def\vab{{\underline{\vartheta}}}
\def\Omm{\overline{m}}
\def\Mm{m}
\def\Ll{\underline{l}}
\def\Kk{l}
\def\rhod{{\,\dual\rho}}
\def\f{\widetilde{f}}
\def\W{\widetilde{W}}
\def\G{\widetilde{G}}
\newcommand{\uN}{{\underline{N}}}
\newcommand{\tdelta}{\tilde{\delta}}
\def\um{\underline{u}}
\def\Lp{L}
\def\Lm{\underline{L}}

\def\e{\epsilon}
\newtheorem{proposition}{Proposition}
\newtheorem{theorem}{Theorem}
\newcommand{\Sum}{\sum}
\newtheorem{lemma}{Lemma}
\newtheorem{observation}{Observation}
\newtheorem{formulation}{Formulation}
\newtheorem{definition}{Definition}
\newtheorem{remark}{Remark}
\newtheorem{conjecture}{Conjecture}
\newtheorem{corollary}{Corollary}
\numberwithin{equation}{section} \numberwithin{lemma}{section}
\numberwithin{theorem}{section} \numberwithin{definition}{section}
\numberwithin{proposition}{section}
\numberwithin{remark}{section} \numberwithin{corollary}{section}

\newcommand{\tZ}{{\widetilde Z}}

\abstract{We address the question of uniqueness of stationary  black holes in 3+1 dimensions.
We approach this challenge via the technique of extension of symmetry.
We show that for rotating non-degenerate bifurcate event horizons, the jet of a rotational Killing field $\Z$ that
exists  on the  horizon
 in fact extends to the entire ergoregion ${\cal E}^{3+1}$ surrounding it,  and from there to the entire black hole exterior.
This is accomplished by constructing a continuous and increasing family of piecewise smooth surfaces which are convex with respect to
certain null geodesics,  so that the foliation  exhausts the entire ergoregion ${\cal E}^{3+1}$.
Earlier results on the extension of Killing fields across such surfaces establish that $\Z$ extends as  a
Killing field to  the entire black hole exterior.
 For a single vacuum (or electrovacuum) black hole one derives that the black hole must agree with the Kerr (or Kerr-Newman) solutions,
by appealing to the classical Carter-Robinson theorem.  The result also shows that multiple stationary black holes with rotating nondegenerate horizons
must necessarily be rotationally symmetric; the non-existence of these was recently shown.

Our methods extend beyond vacuum and electrovacuum, and beyond $\Lambda=0$:
We generalize the extension of Killing fields construction to the broad class of Einstein-matter black holes,
for matter fields whose equations of motion are of wave type.
For a subclass of these matter models, we also obtain a uniqueness theorem when $\Lambda=0$.
The stress-energy tensor of the additional matter fields vanishes, and the exterior is Kerr in vacuum or Kerr--Newman in electrovacuum.
We derive these no-hair results without assuming analyticity or rotational symmetry a priori.
}

\tableofcontents

\section{Introduction}

This paper addresses the question of uniqueness of stationary  black holes using the broader
technique  of \emph{extension of symmetry}.
The Einstein equations on a $(3+1)$-dimensional space-time $({\cal M}^{3+1},g)$ take the form:

\begin{equation}\label{eq:einstein-matter}
\begin{cases}
\displaystyle
\operatorname{Ric}_{\mu\nu}(g)
-\frac12 R(g)\,g_{\mu\nu}
+\Lambda g_{\mu\nu}
=8\pi {\mathsf T}_{\mu\nu}[g,\MatterField],\\[6pt]
\mathcal{E}_{g}(\MatterField)=0,
\end{cases}
\end{equation}
where $\mathcal{E}_{g}(\MatterField)=0$ denotes the matter field equations
and $\Lambda$ is the cosmological constant.
The stress-energy tensor satisfies
\begin{equation}
\nabla^\mu {\mathsf T}_{\mu\nu}=0.
\end{equation}

We are interested in such space-tiimes which are \emph{stationary} (with respect to both the metric and the matter fields), and
which contain black holes.
Informally speaking, stationarity means that the space-time metric and the matter field remain invariant with respect to the flow
of a vector field $\T$  which in an neighborhood of spatial infinity generates motion in time.   The domain of outer communications is then bounded by  transversally intersecting null surfaces,
which intersect along a space-like sphere (or multiple such spheres in the context of many black holes).
\medskip

Stationary black holes are believed to capture the final states of general  black hole evolution, in the large,  \cite{HawkingEllis1973}.
Hence the interest in understanding what these can be.  In vacuum and electrovacuum,  one has the celebrated examples of the
Kerr and Kerr-Newman solutions, which include the static Schwarzschild and Reissner-Nordstrom examples as special cases.
(Historically discovered for $\Lambda=0$ first and subsequently obtained for nonzero cosmological constants).  So already one
can ask whether there are more stationary single black holes beyond these explicit examples.
A further natural question is whether there can exist stationary black holes for other matter models.  In general, when the entire
class of black holes in a certain matter model can be described by a finite list of physical parameters measured at
spatial infinity (total mass, charge, angular momentum) then one refers to this fact (for each given matter model)  as a
``no hair'' statement. So identifying the matter models for which ``no hair'' is true is ultimately a statement about the final
states of black hole evolution captured by a finite number of physical  parameters,which can be measured from
infinity.    (Of course this is to be accepted once we know that the final states are stationary).  In particular, one can ask whether
stationary black holes with matter might have to belong to the explicit Kerr or Kerr-Newman family? Such a statement would
suggest that in the course of the evolution of black holes  all the matter was radiated away towards infinity and into the black hole, and the final limit (while apriori
allowed to contain some additional matter) is in fact purely vacuum or electrovacuum.
This can not be true in general--indeed there are examples of stationary single  black holes  with matter.
But for many commonly used matter models such as massless or massive real scalar fields, one does not have stationary examples with nontrivial matter.

 If one seeks stationary solutions with \emph{ multiple} black holes, one has the Majumdar-Papapetrou examples, \cite{Majumdar1947,Papapetrou1947, HartleHawking1972}.
These however have \emph{extremal} horizons, which from an intrinsic geometric standpoint mean they have a degeneracy.
It has been believed  for some time that one cannot have subextremal multi-black hole configurations, at least in vacuum
and suitable other matter models.
\medskip

 This paper will address many of these questions,  and link them to the question of \emph{extension of symmetry}.
 For the space-time metric, a symmetry for us will be a Killing field., i.e. a vector field $V$ on ${\cal M}^{3+1}, g)$
 for which
\[
{\cal L}_Vg=0
\]
  One such example is the stationary Killing field $\T$  itself.
 However we note that there can be additional symmetries, and in the Kerr and Kerr-Newman
 solutions there is a second, rotational Killing field $\Z$. (``Rotational'' means that $\Z$  has closed orbits of period $2\pi$).
In the presence of matter fields (collectively denoted by $\MatterField$),  the matter field \emph{inherits} the space-time symmetry $V$  if

\[
{\cal L}_V \MatterField=0.
\]
For  a solution to the Einstein-matter system,  a \emph{symmetry} will be a Killing field of the metric $g$,
which is inherited by the matter fields.

\subsubsection*{Stationary and axi-symmetric black holes: Past results.}

The first uniqueness theorems on stationary black holes in $(3+1)$-dimensions concerned space-times that are assumed to enjoy an additional symmetry:
 In particular one assumes the existence of a rotational Killing field $\Z$ throughout the black hole exterior.
 Restricting attention to $\Lambda=0$ here,  the
Carter--Robinson theorem states that the domain
of outer communications of a four-dimensional, asymptotically flat,
stationary and axisymmetric vacuum black hole with a connected,
nondegenerate event horizon is, under the usual global regularity
hypotheses, isometric to a subextremal Kerr exterior. The solution is
uniquely determined by its ADM mass $M$ and angular momentum $J$, with
$|J|<M^2$. Carter reduced the vacuum equations to a boundary value
problem on the two-dimensional orbit space, and Robinson established
uniqueness \cite{Carter,Robinson}. For a complete modern proof under
the hypothesis of $I^+$-regularity, see Chru\'sciel and Costa
\cite[Sec.~6, especially Corollary~6.3]{CC}.

Hawking's rigidity theorem supplies the axial symmetry in the rotating
case when one assumes stationarity and real analyticity \cite{Hawking}:
Let $\T$ denote the stationary Killing field, normalized at infinity,
and let $\Z$ denote the commuting rotational Killing field, normalized
to have period $2\pi$. The Hawking Killing field is
$K=\T+\Omega_{\rm ang} \Z$, where $\Omega_{\rm ang}$ is the constant angular velocity of
the horizon. The field $K$ is normal to the horizon, is tangent to its
null generators, and vanishes on the bifurcation sphere when one is
present. Combining rigidity with axisymmetric uniqueness gives the Kerr
classification starting from stationarity alone in the analytic class.
A precise statement for a connected, nondegenerate horizon is
given in \cite[Theorem~1.3]{CC}.

Naturally, once wants to remove the assumption of analyticity.
The first result to do this is due to Ionescu and Klainerman, \cite{IonescuKlainerman2009}, where the authors impose
the vanishing of a certain scalar quantity on the horizon, using the Mars-Simon tensor
whose vanishing is a perfect local characterization of Kerr among stationary space-times.
This paper was also the first to bring the technique of unique continuation
into this circle of questions.  (Our extension of symmetry result will rely on this technique also, albeit in a
very different approach).

Subsequently,
the author, Ionescu, and Klainerman (AIK) proved a \emph{local} rigidity theorem
without analyticity or a smallness assumption \cite{AIK-GAFA}.
For a smooth, regular, bifurcate, non-expanding vacuum horizon,  AIK
constructed the Hawking Killing field in a full spacetime neighborhood
of the bifurcation sphere. If a stationary Killing field $\T$ preserves
both branches of the horizon and is not identically zero on the
bifurcation sphere, they also obtained a rotational Killing field $\Z$
commuting with $\T$ in that neighborhood, and in fact a neighborhood of the event horizon.

Under suitable global regularity hypotheses,   AIK obtained smooth Kerr uniqueness in two settings. In \cite{AIK-CMP}
  a uniform smallness condition on a weighted contraction
of the Mars--Simon tensor allowed them to extend the rotational
symmetry throughout the domain of outer communications and apply the
Carter--Robinson theorem.  This was recently successfully extended to the rigidity of Kerr-Newman
black holes in the context of the Einstein-Maxwell system in \cite{LaiLiYu}.
 In \cite{AIK-Duke},  AIK  instead assumed the
existence of a maximal exterior hypersurface ending on the bifurcation
sphere $S$ and the horizon smallness condition
$\|g(\T,\T)\|_{L^\infty(S)}<\varepsilon^2$, where $\varepsilon$ depends
on the geometric regularity bounds. Their central estimate placed the
entire ergoregion inside the neighborhood where the local rigidity
theorem already supplied the rotational symmetry. They thereby
identified the full exterior with a slowly rotating Kerr exterior.

Several recent preprints address uniqueness for smooth, asymptotically
flat, stationary vacuum black holes  with $\Lambda=0$.
Radu \cite{Radu-nontrapping} obtained global Kerr rigidity under the
geometric assumption that no null geodesic orthogonal to the stationary
Killing field $\T$ is trapped in the exterior. In a second paper
\cite{Radu-ADM}, he obtained rigidity under  global regularity,
bifurcation, and maximal-slice hypotheses when the ADM angular momentum
is sufficiently small relative to the geometric bounds. This replaces
the smallness assumption on $\T$ at the bifurcation sphere in
\cite{AIK-Duke} by a condition measured at spatial infinity.

Very recently. Huang, Jiongyue Li, Junbin Li, and Zhu \cite{HLLZ-smooth} assert
 Kerr uniqueness for a single smooth, rotating,
nondegenerate vacuum black hole under a global regularity and
maximal-slice hypotheses. Their theorem assumes neither analyticity nor
a smallness condition and concludes that the full domain of outer
communications is isometric to a subextremal Kerr exterior. Their
argument uses a Harrison transformation to construct an auxiliary
family of Einstein--Maxwell solutions.  The argument rests on null area comparison and an
area--charge inequality to claim  the identities on the bifurcation
sphere required by the Kerr characterization of Ionescu and Klainerman.

The question of multiple black holes (several horizon components) has also seen recent progress.
Han, Khuri, Weinstein, and Xiong \cite{HKWX} showed that a stationary,
axisymmetric vacuum and electro-vacuum configuration with two or more horizon components
must have a conical singularity on each bounded axis segment between
successive components, provided each degenerate component has nonzero
angular momentum. In particular, their result excludes regular
equilibrium configurations with several nondegenerate  horizons, in the setting of electrovacuum
 spacetimes which have both Killig fields $\T$ and $\Z$.

\subsection{Main Definitions and Results. }

\emph{Informal presentation of results. }
The main paper presents our results in the setting of zero cosmological constant $\Lambda$  and vacuum.
In Section~\ref{sec:matter-extension} we explain how the  argument extends to the presence of ``wave-type'' matter fields and other cosmological constants.

Our results are of two kinds: The first is an extension of symmetry result purely inside a connected ergoregion bounding a bifurcate event horizon
starting with a rotational symmetry (rotational Killing field) on that  bifurcate horizon.  The
techniques are almost entirely restricted to the ergoregion itself. It is only at one point where the global
structure of the space-time enters into play.

 The second result then uses the fact that the extension of $\Z_i$ (the rotational Killing field on each nondegenerate bifurcate
 rotating  horizon component ${\cal H}_i$) to each component ${\cal E}_i$
 of the  ergoregion ${\cal E}=\bigcup_i {\cal E}_i$ that contains ${\cal H}_i$ in its closure
  extends to the complement $({\cal E})^c$.  A little extra work shows that
 there exists \emph{one} rotational vector field in the entire black hole exterior, which leads to the black hole uniqueness and non-existence theorems we obtain, by appealing to Carter-Robinson and the recent work \cite{HKWX} respectively.

\medskip

We will be assuming that each connected component of the event horizon will be non-degenerate, bifurcating and rotating:

\begin{definition}[Nondegenerate and rotating horizon:
bifurcate formulation]
Let $(\mathcal M,g)$ be a smooth four-dimensional vacuum spacetime
with stationary Killing field $\T$.

We impose nondegeneracy in the bifurcate formulation: there exist
a smooth embedded spacelike sphere ${\cal B}\simeq S^2$ and a neighborhood
$\mathcal O$ of ${\cal B}$ in which the future and past horizon branches
$\mathcal H^+$ and $\mathcal H^-$ are smooth embedded null
hypersurfaces, intersecting transversally along ${\cal B}$.
We require both branches to be nonexpanding,
\[
\operatorname{tr}\chi^+=0,
\qquad
\operatorname{tr}\chi^-=0,
\]
where $\chi^\pm$ are their null second fundamental forms,
and require $\T$ to be tangent to both branches.
The surface ${\cal B}$ is called the \emph{bifurcation sphere}.

The horizon is called \emph{rotating with respect to $\T$} if
\[
\T|_{{\cal B}}\not\equiv0.
\]
Since $\T$ is tangent to the spacelike surface ${\cal B}$, this is
equivalent to
\[
g(\T,\T)(p)>0
\quad\text{for some }p\in {\cal B}.
\]
The condition does not exclude zeros of $\T$ on ${\cal B}$.
If $\T|_{{\cal B}}\equiv0$, the horizon is called \emph{nonrotating}.
\end{definition}

\begin{remark}
For a Killing horizon with generator $K$, the usual definition
of nondegeneracy is $\kappa_K\ne0$, where
\[
\nabla_KK=\kappa_K K
\]
on the horizon. The bifurcate formulation above is the geometric
hypothesis used before constructing the horizon Killing field $K$;
it includes explicit smoothness and nonexpansion assumptions.
\end{remark}

These event horizons lie in space-times that are globally hyperbolic and stationary,  which is defined as follows:

\begin{definition}[Globally hyperbolic stationary
Einstein--matter exterior, $\Lambda=0$]
Let $(\mathcal M,g)$ be a smooth, time-oriented,
four-dimensional Lorentzian spacetime, and let $\MatterField$ denote
the matter fields. Assume that $(g,\MatterField)$ satisfies the
Einstein--matter equations
\[
\operatorname{Ric}_{\mu\nu}
-\frac12 Rg_{\mu\nu}
=8\pi\mathsf T_{\mu\nu}[g,\MatterField],
\]
together with the equations of motion of the matter fields.

We call $(\mathcal M,g,\MatterField)$ \emph{stationary and
asymptotically flat} if it admits a complete Killing field $T$
such that
\[
\mathcal L_Tg=0,
\qquad
\mathcal L_T\MatterField=0,
\]
where invariance of gauge fields is understood up to gauge
transformations, and there exists a $T$-invariant asymptotic end
\[
\mathcal M_{\mathrm{ext}}
\simeq
\mathbb R_t\times
\bigl(\mathbb R^3\setminus\overline{B_R}\bigr)
\]
with coordinates in which
\[
T=\partial_t,
\qquad
g_{\mu\nu}=\eta_{\mu\nu}+O_2(r^{-1}).
\]
Here $O_2(r^{-1})$ means that spatial derivatives of order
$j\le2$ decay as $O(r^{-1-j})$. The field $T$ is future
timelike sufficiently far out, with $g(T,T)\to-1$.

The associated \emph{domain of outer communications} is
\[
\mathcal D
=
I^+(\mathcal M_{\mathrm{ext}})
\cap
I^-(\mathcal M_{\mathrm{ext}}).
\]

We call the stationary exterior \emph{globally hyperbolic}
if $(\mathcal D,g)$ admits a smooth spacelike Cauchy
hypersurface $\Sigma_0$, meaning that every inextendible
causal curve in $\mathcal D$ meets $\Sigma_0$ exactly once.
Equivalently, $\mathcal D$ is strongly causal and
\[
J^+(p;\mathcal D)\cap J^-(q;\mathcal D)
\]
is compact in $\mathcal D$ for every $p,q\in\mathcal D$.

Stationarity does not require $\T$ to be timelike throughout
$\mathcal D$; the ergoregion is defined as the set:
\[
\mathcal E
=
\{p\in\mathcal D:g(\T,\T)(p)>0\}.
\]
\end{definition}
(Note in particular that the domain of outer communications is an open set and does not include the horizon.)

The object of
special interest here will be the ergoregion ${\cal E}$.  We will be assuming throughout that each connected component of the event horizon is surrounded by an ergoregion component; and the union of all these ergoregion components that surround the event horizon components \emph{exhaust} the ergoregion:

Write \({\cal B}_j={\cal H}_j^+\cap{\cal H}_j^-\) for the bifurcation spheres. We assume that $\partial {\cal D}=\bigcup_{j=1}^{n_{\rm H}}({\cal H}_j^+\cup{\cal H}^-_j)$, where each connected component
${\cal H}_j^+\bigcup {\cal H}^-_j$ is the inner boundary of a connected component ${\cal E}_j$ of the ergoregion ${\cal E}$, and also $\bigcup_{j=1}^{n_{\rm H}} {\cal E}_j={\cal E}$.  (In particular we assume there are no ``islands'' of ergoregion that do not contain a black hole).We assume this correspondence (of ``no islands'') throughout the paper.

{We note that there are examples of black holes (with matter) which \emph{do}
contain islands of ergoregion. Numerical solutions have been constructed
in~\cite{DybaKulczyckiMach2020}.
Moschidis~\cite[Sec.~2.4]{Moschidis}
constructs an asymptotically flat stationary metric with a nonempty event
horizon and an ergoregion separated from the horizon by a region where
\(\T\) is timelike. The dominant energy condition does not hold in these examples.}
\begingroup
Our hypothesis on
the exterior ergosurface is the following. With $\mathcal{X}=g(T,T)$, we require
\begin{equation}\tag{E}\label{eq:exterior-ergosurface}
  g^{-1}(d\mathcal{X},d\mathcal{X})\ne0
  \qquad\text{on }\{\mathcal{X}=0\}\cap\mathcal D .
\end{equation}
This condition is imposed only in the open domain of outer communications
$\mathcal D$, excluding the event horizon. At each point of this zero set
we have $d\mathcal{X}\ne0$ and hence $T\ne0$, since
$d\mathcal{X}(V)=2g(\nabla_VT,T)$. As $T$ is null there and
$g(\nabla\mathcal{X},T)=T(\mathcal{X})=0$, it follows that
$g^{-1}(d\mathcal{X},d\mathcal{X})>0$. Thus the exterior ergosurface is timelike.
\endgroup

In the bulk of our paper we will prove the following two theorems:

\begin{theorem}\label{thm1}
Consider a vacuum $\Lambda=0$  space-time $({\cal M}^{3+1}, g)$ which is
smooth,  time-oriented, globally hyperbolic
asymptotically flat, and stationary,  and contains
at least one black hole.

Let ${\cal H}_i={\cal H}_i^+\cup{\cal H}_i^-,\ i=1,\dots,n_{\rm H}$ be the connected components of the bifurcate event horizons which are all assumed non-degenerate and rotating.
Let ${\cal E}_i$ be their corresponding ergoregions. In particular define
${\cal E}:=\{P\in {\cal M}^{3+1}: g(\T,\T)>0 \}$.  Then  ${\cal E}_i$ is the connected component of ${\cal E}$ that contains  ${\cal H}_i$ in its
closure.
Assume that $\mathcal{X}=g(T,T)$ satisfies \eqref{eq:exterior-ergosurface},
i.e.\ $g^{-1}(d\mathcal{X},d\mathcal{X})\ne0$ on $\{\mathcal{X}=0\}\cap\mathcal D$.

Then each ergoregion ${\cal E}_i$ admits a second, rotational,  Killing field $\Z_i$.
\end{theorem}

\begin{theorem}\label{thm2}
Consider a vacuum $\Lambda=0$  space-time $({\cal M}^{3+1}, g)$ which is
smooth,  time-oriented, globally hyperbolic
asymptotically flat, and stationary,  and contains
at least one black hole.
Assume that the bifurcate event
horizon  components ${\cal H}^+\bigcup {\cal H}^-$ are all rotating and  non-degenerate.

Assume further that $\mathcal{X}=g(T,T)$ satisfies
$g^{-1}(d\mathcal{X},d\mathcal{X})\ne0$ on $\{\mathcal{X}=0\}\cap\mathcal D$,
as in \eqref{eq:exterior-ergosurface}. Assume also the ``no islands of
ergoregion'' condition stated before Theorem~\ref{thm1}.

Then the space-time admits a rotational Killing field $\Z$ throughout the black hole exterior region.
\end{theorem}

In view of the Carter-Robinson theorem,  we derive the Corollary:

\begin{corollary}\label{cor1}
Under the assumptions of the theorem \eqref{thm2}, if the event horizon had one connected component then
 the vacuum black hole is isometric to a Kerr exterior black hole.
 \end{corollary}

In view of the recent theorem of \cite{HKWX} we derive:
\begin{corollary}\label{cor2}
Under the hypotheses of Theorem~\ref{thm2}, there is no stationary
vacuum black hole with $\Lambda=0$ and more than one nondegenerate
rotating bifurcate event horizon.
 \end{corollary}

Section~\ref{sec:matter-extension} discusses the extension of rotational symmetry for general $\Lambda$ and black hole uniqueness for $\Lambda=0$ in the presence of matter.
\medskip

We now introduce some background that will be needed for this work.
\subsection{The projected Einstein equations.}

We will be working with the projected Einstein equations.  We recall these here:

Let $(\mathcal {\cal M}^{3+1},g)$ be a $4$-dimensional Lorentzian spacetime satisfying the vacuum Einstein equations
\[
\operatorname{Ric}(g)=0,
\]
and suppose $T$ is a Killing vector field:
\[
\mathcal L_{T} g=0.
\]

The presence of a Killing field allows one to project the Einstein equations
to the $3$-dimensional quotient manifold obtained by dividing out the flow
of $T$.

Define the squared norm of the Killing field by
\[
\mathcal{X} := g(T,T),
\]
and define the twist $1$-form
\[
\omega_\mu
:=
\epsilon_{\mu\nu\alpha\beta}
T^\nu \nabla^\alpha T^\beta .
\]

In vacuum one has
\[
d\omega =0,
\]
so locally there exists a twist potential $\mathcal{Y}$ such that
\[
\omega = d\mathcal{Y}.
\]

Define the metric transverse to $T$ by
\[
\gamma_{\mu\nu}
=
g_{\mu\nu}
-
\mathcal{X}^{-1}T_\mu T_\nu .
\]

This descends to a metric on the $3$-dimensional quotient manifold.
In particular there is a natural projection map $\pi$ from the original ergo-region  ${\cal E}^{3+1}$ to the quotient
${\cal E}^{2+1}$ of the ergoregion by $\T$.  We then use the projected metric:

\[
h_{\mu\nu}=\mathcal{X}\cdot \gamma_{\mu\nu}.
\]

 We first  introduce a correspondence between the physical and the projected picture.  A vector field $A$ in ${\cal M}^{3+1}$ gives rise to a vector field in ${\cal E}^{2+1}$.

The vacuum Einstein equations then reduce to the system
\begin{equation}\label{riccI.form}
\operatorname{Ric}(h)
=
\frac{1}{2\mathcal{X}^{2}}
\left(
\nabla \mathcal{X} \otimes \nabla \mathcal{X}
+
\nabla \mathcal{Y} \otimes \nabla \mathcal{Y}
\right),
\end{equation}
together with
\[
\Box_h \mathcal{X}
=
\frac{1}{\mathcal{X}}
\left(
|\nabla \mathcal{X}|_h^2
-
|\nabla \mathcal{Y}|_h^2
\right),
\]
and
\[
\Box_h \mathcal{Y}
=
\frac{2}{\mathcal{X}}
\langle \nabla \mathcal{X},\nabla \mathcal{Y}\rangle_h .
\]

Introducing the complex Ernst potential
\[
E := \mathcal{X}+i\mathcal{Y},
\]
the scalar equations combine into the Ernst equation
\[
\operatorname{Re}( E)\,\Box_h E
=
\langle \nabla E,\nabla E\rangle_h .
\]

Geometrically:

\begin{itemize}
\item $\mathcal{X}$ measures the norm of the Killing field,
\item $\mathcal{Y}$ measures the obstruction to hypersurface orthogonality,
\item $\mathcal{Y}\equiv 0$ corresponds to the static case.
\end{itemize}

\medskip

We will be considering the reduced equations exclusively in the ergo-region.
\medskip

Throughout the paper,
the ergoregion in the physical space-time will be denoted by ${\cal E}^{3+1}$. In the projected picture it will be denoted by
${\cal E}^{2+1}$.
\subsection{Some Background and Technical Facts}

For some of the constructions below it is useful to have a fixed \emph{Riemannian} metric as a reference, which we will use
to define suitable notions of continuity.  We consider a $\T$-invariant Riemannian
 metric $G$. An explicit construction of $G$ would be to take the induced  Rimenannian metric $g^3$ of $g^{3+1}$ on
 a space-like Cauchy hypersurface ${\cal S}\subset M^{3+1}$,  defined in coordinates via:

 \[
 g^3=\sum_{i,j=1}^3 g^3_{ij}(x^1,x^2, x^3)dx^idx^j,
 \]
and extend $g^3$  to an artificial Riemannain meric $G$ on $M^{3+1}$ via:

\[
G(t,x^1,x^2,x^3)=dt^2+ \sum_{i,j=1}^3 g^3_{ij}(x^1,x^2,x^3)dx^idx^j.
\]
The reference metric $G$ can also be considered in the projected picture.  In that case it is simply the metric $g^3$ on the Cauchy surface ${\cal S}$.
This reference metric $G$ allows us to define a notion of distance of hypersurfaces and continuity
for 1-parameter families of hypersurfaces.

\begin{definition}
Consider two compact surfaces with boundary $Y_1, Y_2\subset {\cal E}^{2+1}$. Recall  the Hausdorff distance of $Y_1, Y_2$ relative to the metric $G$:
\[
d_H(Y_1, Y_2)= sup_{y_1\in Y_1} {\rm dist}_G(y_1,Y_2).
\]

Now, consider a 1-parameter family of surfaces $Y_{z}, z\in [0,\delta]$. We call
this family continuous if the function
$(z,z')\to d_H(Y_{z},Y_{z'})$ is continuous for $z,z'\in[0,\delta]$.
\end{definition}
In general all references to continuity in this paper will be with regards to the fixed reference Riemannian metric $G$. We use \(\varphi\) for the flow parameter of the rotational Killing field \(\Z\) or its projection \(\tZ\), and \(z\) for the deformation parameter in families of curves and hypersurfaces.
\medskip

\emph{Killing fields:} Next, we recall the Killing equation and note some simple facts about geodesics in a metric that admits a Killing field:
First, on any open subset ${\cal O}\subset M^d$ where a metric $g$ over ${\cal O}$ admits  a Killing field $Y$,
 letting $\langle \cdot,\cdot\rangle$ be the inner product defined by $g$, the Killing equation can be re-written as:
  \[
  \langle\nabla_A Y,B\rangle+\langle \nabla_B Y,A\rangle=0.
  \]
  Here $A,B$ are any vector fields over ${\cal O}$.

Thus,  we derive that if $\gamma_V(s)$, $s\in [-\delta_1,\delta_2]$ is an affinely parametrized
  geodesic segment lying in $\cal O$,   with tangent vector $\dot{\gamma}_V(s)=V(s)$
then $g(V(s),Y)$ is constant along $\gamma_V(s)$.  This follows from:

\begin{equation}\label{nable Killing}
\nabla_V \langle V, Y\rangle= \langle\nabla_VV,Y\rangle+\langle V,\nabla_VY\rangle.
\end{equation}

In particular geodesics in ${\cal E}^{3+1}$ which are normal to $\T$ at one point remain normal to $\T$ for the entire geodesic.
\medskip

\subsection{Extension of Killing fields: Prior results.}\label{sec:ext}

Our proof largely will depend on the extension of Killing fields from the bifurcate event horizon ${\cal H}^+\bigcup{\cal H}^-$ to the entire space-time, then relying on classical
earlier characterizations of stationary and axi-symmetric vacuum space-times, \cite{CC}.
\medskip

A starting point will be
past results on the existence of a rotational Killing field in an open neighborhood of the bifurcate horizon, which was achieved in \cite{AIK-GAFA}.
We recall some facts on this first extension, and some consequences.

\subsubsection*{First extension around the event horizon. }

In \cite{AIK-GAFA} the author, Ionescu and Klainerman under the assumptions of Theorem \ref{thm1} above,
established the existence of a second rotational Killing vector field for the space-time in an open neighborhood $\Omega_{\cal H}$  of the bifurcate horizon
 in ${\cal M}^{3+1}_{\rm ext}$.

Note that  the Hawking Killing field $K$ extends to  $\Omega_{\cal H}$ as a Killing field.
 After shrinking
$\Omega_{\mathcal H}$, $K$ is timelike on its exterior portion
\cite{AIK-GAFA}. Along the rotation axis where $\Z=0$,  the stationary Killing field
$T$ is a nonzero constant multiple of $K$. Thus $T$ is timelike at
exterior axis points arbitrarily close to either pole of the
bifurcation sphere. By continuity, $\Omega_{\mathcal H}$ contains a
nonempty open set $U$ in the domain of outer communications such that
\[
    U \subset \{g(T,T)<0\} \subset \mathcal E^{c}.
\]

We will take this initial domain $\Om_{\cal H}$ as the starting point based on which we will
construct further extensions of the Killing field $\Z$. We wish to record some key facts about this first domain, and in particular its boundary
component that lies in the ergoregion ${\cal E}^{3+1}$. By construction letting ${\cal S}_{\cal H}$ be the boundary of $\Om_{\cal H}$
we know that the surface ${\cal S}_{\cal H}$ is smooth,  strictly pseudo convex and also $\T,\Z$-invariant.
Moreover ${\cal S}_{\cal H}$ and $\partial {\cal E}^{3+1}$ form angles which in the direction \emph{outside} $\Om_{\cal H}$ and \emph{inside} ${\cal E}^{3+1}$ are
 $<\pi/2$.  Denote those angles by $\vartheta_L,\vartheta_R$.

{In vacuum, the metric is analytic in the region
\(\mathcal U=\{p\in\mathcal D:\mathcal{X}(p)<0\}\) where \(\T\) is timelike,
by M\"uller zum Hagen's theorem~\cite{MullerZumHagen}.
Since \(\mathcal U\) is connected and simply connected by
Observation~\ref{obs:common-timelike-exterior}, (see below) Nomizu's theorem~\cite{Nomizu}
extends the local Killing field \(\Z\) uniquely throughout \(\mathcal U\).
The field \(\Z\) also extends smoothly up to \(\partial{\cal E}^{3+1}\)
and satisfies the Killing equation there.}

  \medskip

\subsubsection{Local extension of Killing fields.}
The key local extension  result that this paper will rely on is the following Proposition on extension of Killing fields across
$\T$-conditionally pseudo-convex hypersurfaces in the space-time

\begin{proposition}
[Extension across a strictly $T$-conditionally pseudoconvex hypersurface]\label{local extn prop}
Let $(M,g)$ be a smooth Lorentzian manifold, and let $U$ be a neighborhood
of a point $p\in M$ on which $\operatorname{Ric}(g)=0$. Let $T$ be a smooth nowhere
vanishing Killing field on $U$. Suppose $\rho\in C^2(U)$ satisfies
$\rho(p)=0$, $d\rho(p)\ne0$, and $T(\rho)=0$ on $U$. Set
\[
  O=\{x\in U:\rho(x)<0\},\qquad \Sigma=\{x\in U:\rho(x)=0\}.
\]
Assume that every nonzero $V\in T_pM$ satisfying
\[
  d{\rho}_p(V)=0,\qquad g_p(V,V)=0,\qquad g_p(V,T_p)=0
\]
obeys $(\nabla^2\rho)_p(V,V)<0$. If $Z$ is a smooth Killing field on $O$
with $[T,Z]=0$, then there exist a connected neighborhood $V\subset U$
of $p$ and a unique smooth Killing field $Z_{\rm ext}$ on $V$ such that
\[
  Z_{\rm ext}|_{V\cap O}=Z|_{V\cap O},\qquad [T,Z_{\rm ext}]=0
  \quad\text{on }V .
\]
\end{proposition}

This result is proven in \cite{AIK-GAFA, AIK-CMP}.
The insight is to view the extension of symmetry as a consequence of unique continuation across pseudo-convex
hypersurfaces,  the latter being obtained by  suitable Carleman
estimates  for the wave operators. The role of pseudo-convexity in such arguments goes back to  \cite[\S28.3]{Hormander}
Unique continuation for solutions to Einstein equations appeared in \cite[Theorem~1.2]{Alexakis}.
A more geometric (tensorial) proof of extension of Killing fields  was obtained in
  \cite{IK-JAMS}. In fact when we generalize this result to Einstein coupled to suitable matter fields, in order
   to extend not just the Killing field but also prove that
  this symmetry is inherited by s the matter fields, we will employ this latter proof.

\begin{remark}
The requirement of $\T$-conditional pseudo-convexity can be re-phrased as a second fundamental form of the hypersurface $H$, when the latter is assumed ${\cal C}^2$.
In particular the requirement of the Proposition can be re-phrased as follows:
FOr every $N\in T_p$ with $N$ null and $N\perp \T$, we assume the second fundamental form $K$ of $H$ at the point $p$ (defined with respect to the unit normal vector field $\nu$ to $H$ at $p$ with $\nu(\rho)(p)>0$) satisfies:\[
K(N,N)<0.
\]
Then  $\Z$ extends  as a Killing field across $H$ to an open ball around $p$.

This is the formulation we will be following in this paper.
\end{remark}

This  convexity of a surface with respect to null geodesics which are normal to $\T$ will be called $\T$-conditional
pseudo-convexity.

\begin{remark}
We explain in Section~\ref{sec:matter-extension} how this proposition can be generalized in the presence of matter fields and with non-zero cosmological constants.
\end{remark}

We will not be using only smooth surfaces to perform our extensions of Killing fields.  Our construction will rely on continuous expanding families of domains in ${\cal E}$
whose boundaries are allowed to be finite unions of ${\cal C}^2$ surfaces which join at angles that are \emph{favorable} in terms of pseudo-convexity.
(Another way to say this is that at those angles the pseudo-convexity should be seen as \emph{automatic}).
We will perform our analysis in the setting of the projected Einstein equations in the ergoregion.  Prior to introducing this analysis we put down some conventions we will be applying throughout.

\subsubsection{Extension of $\Z$ to the complement of the ergoregion}

We will use that $\Z$ that was obtained in an open neighborhood of the event horizon in \cite{AIK-GAFA}
 can be extended to ${\cal E}^c$. under the ``no islands of ergoregion'' assumption. This follows from the following observation:

\begingroup
\begin{observation}[The common timelike exterior]
\label{obs:common-timelike-exterior}
Assume that $(\mathcal D,g)$ is smooth, simply connected and vacuum,
with complete stationary Killing field $T$, stationary splitting
$\mathcal D\simeq\mathbb R\times\Sigma_0$, and
\[
g^{-1}(d\mathcal X,d\mathcal X)\ne0
\quad\text{on }\{\mathcal X=0\}\cap\mathcal D.
\]

Let the spacelike section \(\Sigma_0\) extend smoothly to the rotating
bifurcation spheres \(\mathcal B_i\), which form its boundary in
\(\overline\Sigma_0\). The closure of the spatial ergosurface
\(S=\{\mathcal{X}=0\}\cap\Sigma_0\) meets each \(\mathcal B_i\) precisely
at the two zeros of \(T|_{\mathcal B_i}\). Both poles also lie in the
closure of \(\{\mathcal{X}<0\}\cap\Sigma_0\).

Suppose that \(\overline S\)
is compact in \(\overline\Sigma_0\) and that the correspondence
between horizon components and ergoregion components is one-to-one.
Then
\[
 \mathcal U:=\{p\in\mathcal D:\mathcal{X}(p)<0\}
\]
is connected and simply connected. In particular, the initial
neighborhood of each horizon meets the timelike component containing
the asymptotically flat end.
\end{observation}

\begin{proof}
\emph{Contact at the poles.} On each \(\mathcal B_i\), the restriction of \(T\) is a nontrivial
Killing field of a Riemannian two-sphere. Each zero is a nondegenerate
rotation of index \(+1\), since a Killing field with vanishing first
jet is identically zero. Thus there are exactly two zeros by
Poincar\'e--Hopf. Only these poles can belong to the closure of the
spatial ergosurface \(S=\{\mathcal{X}=0\}\cap\Sigma_0\).

At a pole \(p\), \(\nabla T(p)\) acts by a rotation of speed
\(\omega\ne0\) on \(T_p\mathcal B_i\) and a boost of rate \(\kappa\)
on its normal plane. If \(\kappa=0\), the time-\(2\pi/|\omega|\) map
would fix \(p\) with identity differential, hence be the identity
locally and therefore throughout \(\mathcal D\), contrary to
stationarity at infinity. In boundary normal coordinates \((r,y)\)
on the section, with \(r>0\) on the exterior side and \(y\) geodesic
coordinates on \(\mathcal B_i\) centered at \(p\), we have
\[
 \mathcal{X}(r,y)=\omega^2|y|^2-\kappa^2r^2
                    +O\bigl((r+|y|)^3\bigr).
\]
Every nearby zero with \(r>0\) thus has \(|y|/r\) close to
\(|\kappa/\omega|\). Setting \(y=r\rho\theta\), \(\theta\in S^1\),
and applying the implicit function theorem to \(r^{-2}\mathcal{X}\)
gives one circle for each small \(r>0\), bounding a disk on which
\(\mathcal{X}<0\) in the interior. Hence exactly one annular end of
\(S\) approaches each pole.

\emph{The common exterior.} By Lemma~\ref{lem:exterior-ergosurface},
\(\mathcal{Y}|_S\) has no critical points.

The twist potential extends continuously to each pole by local
exactness of the smooth twist form. On the compact closure of each
component of \(S\), its distinct minimum and maximum must therefore
occur at two different poles. By regularity, each component borders
a single ergoregion component on its positive side. Only the two
poles of \(\mathcal B_i\) are available to the components bordering
\(\mathcal E_i\). Thus \(\mathcal E_i\) has exactly one spatial
ergosurface \(S_i\), joining these two poles.

Any two points of \(U=\mathcal U\cap\Sigma_0\) can be joined in
\(\Sigma_0\) by a path transverse to \(S\). Replace each excursion
through \(\mathcal E_i\) by a path in the negative collar of the
connected surface \(S_i\). This proves that \(U\) is connected.

Finally, \(\mathcal{Y}|_{S_i}\) is a proper submersion onto the open
interval between its two extreme values. The flow of the intrinsic
gradient divided by its squared norm trivializes this submersion
over the interval. Its fiber is a connected compact one-manifold
without boundary, hence a circle. Thus \(S_i\) is a cylinder.
A small polar circle generates \(\pi_1(S_i)\) and, pushed slightly
into \(U\), contracts in the polar disk constructed above.
Thickening the regions by collars, van Kampen's theorem now gives a
retraction of \(\pi_1(\Sigma_0)\) onto \(\pi_1(U)\) by sending each
ergoregion group to the identity. Since \(\Sigma_0\) is simply
connected, so is \(U\). The stationary splitting gives the assertion
for \(\mathcal U\).
\end{proof}
\endgroup

\subsection{Conventions}

We make some conventions throughout the paper.  For one, whenever we mention a domain
$\Om$ in ${\cal E}^{2+1}$ will  assume $\Om_{\cal H}\bigcap {\cal E}^{2+1}\subset\Om$.

Also, all domains $\Omega$ we will be constructing that contain $\Omega_{\cal H}$ will
have two boundary components:
 The ``outer'' boundary $\partial_{out}\Omega$ will be the connected component of
 $\partial (\Omega\setminus\Omega_{\cal H})$ which is disjoint from
 $\overline{\Omega_{\cal H}}$.
 (Intuitively, it is the ones that is far from the event horizon).

Finally, continuous families of  domains $\Omega_{z}$ will be called ``outward
increasing''
if $\Omega_0$ contains the initial domain $\Omega_{\cal H}$ and then
$\Omega_{z}\subset \Omega_{z'}$, $z<z'$ and the Hausdorff distance of the boundaries
$\partial \Omega_{z}$ is continuous in $z$. The notion naturally extends to families of
surfaces ${\cal S}_{z}$ which are boundaries of a continuous family of outward-expanding
domains. It also extends to a continuous family of curves $c_{z}$ that lie on an
expanding family of surfaces ${\cal S}_{z}$.
\medskip

In the curvature formulas on \({\cal E}^{2+1}\), wherever the Killing field
$\tZ$ is time-like, we write \(H:=\|\tZ\|=\sqrt{-h(\tZ,\tZ)}\).
{Unless otherwise stated, extending \(\tZ\) from a domain \(\omega\)
to a larger domain \(\omega'\supset\omega\) means extending it
\emph{as a Killing field}. We assume that any additional properties
of \(\tZ\), such as \(2\pi\)-periodicity, persist on \(\omega'\).}

We also make some further conventions: We will often be silently using the fact that a Killing field in a space-time solving the Einstein equations  extends across an outward  pseudo-convex foliation which expands outward, assuming it  exists on the inner part of the first leaf. (This is a descriptive version of
Proposition \ref{local extn prop}, or Proposition \ref{extension prop} below).  So we will frequently just speak of the ``extension ''of a pseudo-convex hypersurface meaning that we are constructing a continuous outward expanding foliation all of whose leaves are pseudo-convex. The fact that the Killing field will automatically extend across such a foliation will be silently used throughout.

\subsection{A brief outline of the ideas.}

 The argument we follow to prove the extension of the Killing field $\Z$
(Theorem \ref{thm1}) starts as follows:

 The extension of $\Z$ starts
  from the initial domain suplied in \cite{AIK-GAFA}. We
 will be  constructing a continuous, outward expanding family of co-dimension-1
 hypersurfaces $Y_{z}$  in ${\cal E}^{3+1}$ which will be $\T$-conditionaly
 pseudo-convex.

The construction of this family is performed in the $2+1$-dimensional setting of the \emph{projected} Einstein equations;
for the purposes of the discussion here we present the construction that one obtains in the physical $3+1$-dimensional picture.

 This family $Y_{z}$  will exhaust all of ${\cal E}^{3+1}$.
 The surfaces in question will be piecewise ${\cal C}^2$, with the following properties:

\begin{itemize}
\item $Y_{z}$ is  time-like; in fact the span of $\T,\Z$ which are tangent to $Y_{z}$ are time-like.

\item The ${\cal C}^2$ smooth portions will be $\T$-conditionaly pseudo-convex, with the
\emph{magnitude} of pseudo-convexity (essentially the coefficient $K(N,N)$, suitably weighted) being bounded below and above.

\item At the co-dimension-1 parts of each $Y_{z}$ where two ${\cal C}^2$
sheets join up,  the angle $\omega$ (which will be $\T,Z$-invariant)
will be $<\pi$ in the \emph{outward}  direction; as we will show, the latter should be seen
as \emph{automatic} $\T$-conditional pseudo-convexity.

\item This family will be anchored at $\partial{\cal E}^{3+1}$ but the anchoring will move along $\partial {\cal E}^{3+1}$
in $z$.
\end{itemize}

 The construction of this family is essentially a sequence of small steps in $z$,
 where each step $|z_2-z_1|=\zeta$ has covered a region of some definite \emph{thickness}
 $\eta>0$ away from the boundary of the ergoregion.  How much thickness relates to the bounds we have on the extrinsic
 curvature of the smooth parts of a given leaf $Y_{z}$,  how large a certain null ambient curvature component is (denote this by
 $R_{N\nu N\nu},$ where $N$ is null, $N\perp \T$, and $\nu\perp, N, \T$), and how time-like the span of $\T,\Z$ is on $Y_{z}$.

 On this ambient curvature,  we have apriori \emph{upper} bounds (in absolute value)
 essentially by virtue of our apriori smoothness bounds.  The key aspect of our construction is that one has
 \emph{positivity} of this curvature component in the projected Einstein equations.
 (We call this the ``hidden convexity'' further down).

 What this allows us to do is to construct families of extensions of any given incomplete (and short enough) pseudo-convex
 $\T,\Z$-invariant surface in its normal direction which \emph{bends towards}
 the initial surface at its boundary.  (This is an essential feature of positive
 curvature; a useful mental picture here is how geodesics in a positively curved riemannian
  2-surface bend towards each other then viewed in Gaussian coordinates).
   The result is that we can \emph{push outward} from a given
 initial $\T$-conditionally pseudoconvex initial surface (assumed smooth everywhere in this example)
by creating a  piecewise pseudo-convex surface with (up to a rescaling) same amount of pseudo-
convexity at its smooth parts,
but with the smooth parts joining up at angles that are \emph{automatically} pseudo-convex,  in that in
the outward direction they are $<\pi$. \footnote{One exceptional case hwere is when we commence with an entire smooth surface and we push outward by preserving the surface as a smooth one,  and  making the pseudo-conexity increase.}

 This construction can be iterated as long as we know that the leaves we are constructing remain time-like.
 The moral reason for this is that the surfaces we construct are made up of smooth parts whose
 convexity is \emph{uniformly controlled}; as we show this gives uniform generalized ${\cal C}^2$ bounds on the
 smooth surfaces.
 The fact that the outward  angles between these smooth parts are all $\le\pi$ should be seen (morally) as
 a form of uniform smoothness bounds on the pseudo-convex leaves that we construct,  throughout the
 ergoregion.  As a consequence,
away from the boundary of the ergoregion we obtain a lower
bound on the size of the region we cover (and thus the regions into which we extend $\Z$) at each step,
as long as the span of $\T,\Z$ remains uniformly time-like.  So the two issues to be addressed are how to
perform our construction
on a suitably small collar
neighborhood of the boundary $\partial{\cal E}^{3+1}$,  and how to ensure that the $\Z$
we are constructing (in the projected picture) remains uniformly time-like.

For the former challenge, we make use of condition~\eqref{eq:exterior-ergosurface} on the exterior ergosurface. This gives us enough control on this boundary
(which in the projected picture is \emph{singular}) to explicitly construct  a family of curves that are automatically pseudo-convex near this boundary.  (Indeed, the extremely positive curvature of the projected metric near $\mathcal{X}=0$ in some sense makes it easy to explicitly construct pseudoconvex surfaces very close to $\{\mathcal{X}=0\}$).
These are joined to the foliation  we have performed in the interior of ${\cal E}^{3+1}$ to construct the foliation that will sweep out the entire ${\cal E}^{3+1}$.
To address the latter challenge,  we use the fact that our constructions provide a \emph{global} convexity of our surfaces $Y_{z}$, along
with the fact that this all lies in a black hole exterior.  The argument that the span of $\T,\Z$ remains time-like is by contradiction; had this failed one  then constructs a complete,  totally geodesic and null hypersurface in the black hole exterior, which has been proven \cite{CC,ChruscielGalloway}
to be impossible.  This is the only point in the entire proof of Theorem \ref{thm2}  where the argument relies on the global structure of our space-time.
\medskip

\emph{Theorem \ref{thm2}:} Having obtained the extension of $\Z$ to the entirety of the ergoregion ${\cal E}$, the
fact that $\Z$ extends throughout the space-time follows readily from continuation arguments
for analytic metrics (the metric in the complement of ${\cal E}$ is analytic).

The black hole uniqueness theorem then follows from the classical theorem of Carter and Robinson, \cite{Carter, Robinson}  (see also \cite{CC}, for an entirely rigorous proof).
We can also obtain the non-existence of multiple black holes by the recent result \cite{HKWX},   after just observing that
 the rotational vector fields that we generate from each of the separate ergoregions
 must agree.
 \medskip

In Section~\ref{sec:matter-extension} we explain how the argument for extending the rotational
symmetry $\Z$ in Theorem~\ref{thm2} applies to suitable Einstein--matter systems for
arbitrary $\Lambda$. Here the rotational Killing field must preserve both the metric and the matter fields. To deduce a uniqueness result analogous to Corollary~\ref{cor1},
one also needs a classification of stationary, axisymmetric solutions of the
corresponding field equations. For $\Lambda=0$ we use the no-hair theorems of
Section~\ref{sec:nohair} to obtain this conclusion under the hypotheses of Theorem~\ref{gen thm}.
For $\Lambda\ne0$ we limit the discussion to the extension of rotational symmetry.  The question of classification of stationary, rotational nondegenerate  black holes is thus reduced to stationary those that are both stationary and axi-symmetric.

\subsubsection*{Acknowledgements and use of AI statement.}

This work was supported by multiple NSERC Discovery Grants, most recently RGPIN-2026-07051.
The author announced and presented these results at the Fields Institute Conference on General Relativity
in May 2026.
The main results were obtained by the author  long before the recent advances in Artificial Intelligence.
That being said artificial intelligence has been used
in writing the present paper, in discussing  prior results as well as  deriving many Lemmas; many of these are computational,  some involve summarizing and directly adaprting work in the literature,
and some involving simple ODE facts and estimates; notably all Lemmas with an explicit label are initially  generated by AI and slightly edited.
The sketch on how to extend the results to a suitably broad class of matter fields and for $\Lambda\ne 0$ (in the last section)
artificial intelligence has been used to
prompt the Lemmas and write out their proof (these too have been lightly edited).
AI has also been used in editing the paper, uniformizing notation, and identifying parts of the argument that
required further elaboration; some of its suggestions have been implemented.
 Needless to say that the
responsibility for all proofs lies with the author.

\section{Pseudo-convexity and extension of Killing fields.}

We commence with a suitable  notion of pseudo-convexity of oriented
hypersurfaces in a Lorenzian manifold. This notion will allow
hypersurfaces that are not necessarily ${\cal C}^1$.

\begin{definition}\label{pseudo-convex}
Consider a Lorenzian manifold  $(M,g)$ and a point $P\in {\rm int}(M)$.
A  Lipschitz  hypersurface $H$ which
divides
$M$ locally into two parts $H_{\rm in}, H_{\rm out}$
is pseudo-convex at a point $P\in H$ ``from'' $H_{\rm in}$ ``into'' $H_{\rm out}$
if there exists a ${\cal C}^2$ hypersurface
$Y\subset \overline{H_{\rm in}}$ with $P\in Y$ so that $Y$ is
pseudo-convex with respect to
the unit vector at $P$ that is normal to $Y$ at $P$  that points into
$H_{\rm out}$.  In particular any null geodesic at $P$ that is tangent to $H$ locally
 lies in $H_{\rm in}$ with first order of contact with $H$.

 We will call such a hypersurface ``pseudo-convex from
$H_{\rm in}$ into $H_{\rm out}$''.

This notion extends to hypersurfaces that are boundaries of domains $\Omega$,  where $\Omega$
will be $H_{in}$ for $H=\partial\Omega$.
\end{definition}

\begin{remark}
Note that we do not require smoothness of $H$ to define pseudo-convexity. In this paper the pseudo-convex surfaces will be allowed to be piecewise ${\cal C}^2$
surfaces that join up at favorable angles.
\end{remark}

In ambient dimensions 2+1, the intersections of the 2-surfaces will be along smooth curves, which are orbits of the Killing field
$\tZ$ which will be known to exist in $H_{in}$.

We pay attention to hypersurfaces $H$ which  divide the
ergo-region into two connected sets, $\Om_{\rm in}, \Om_{\rm out}$.
In all our settings there will be a natural distinction between
$\Om_{\rm in}$ and $\Om_{\rm out}$: ${\rm int}[\Omega_{\rm in}]$ will be a
subset of a larger subset which contains the bifurcation sphere.
\medskip

The above definition is directly applicable in our setting of the projected equations,
 at points that lie in the \emph{interior} of the ergoregion.  The reason is the following Lemma:

 \begin{lemma}\label{equivalence}
 Consider the projected manifold for the ergoregion $({\cal E}^{2+1},h)$ and a hypersurface $H\subset {\cal E}^{2+1}$, which is pseudo-convex at a
 point  $P\in {\rm int}({\cal E}^{2+1})$.  Then consider the ``lift'' $\tilde{H}={\rm Lift}_{\T}[H]=\bigcup_{t\in \mathbb{R}}\psi_{t,\T}(H)$ of this hypersurface in
  ${\cal E}^{3+1}\subset {\cal M}^{3+1}$.
 Then $\tilde{H}$ is $\T$-conditionally pseudo-convex at
 every point $\psi_{t,\T}(P)$.

 Conversely, any $\T$-conditionally pseudo-convex hypersurface $\tilde{H}$ in
  ${\cal M}^{3+1}$ which is $\T$-invariant correspond to a pseudo-convex hypersurface in the projected picture.
 \end{lemma}
\begin{proof}
\begingroup
Let $\nabla,D,\widetilde\nabla$ be the Levi-Civita connections of $g,\gamma,h=\mathcal{X}\gamma$,
respectively. Suppose first that $H$ is $C^2$. Let $\bar N$ be a tangent field on $H$,
null at $P$, and let $N$ be its $T$-orthogonal lift. The Koszul formula applied to horizontal
lifts gives $\pi_*(\nabla_NN)=D_{\bar N}\bar N$. Since $\gamma(\bar N,\bar N)=0$ at $P$,
the conformal change formula yields
\[
 \widetilde\nabla_{\bar N}\bar N=\pi_*(\nabla_NN)+\bar N(\log\mathcal{X})\,\bar N
 \qquad\text{at }P.
\]
The extra term is tangent to $H$. For consistently oriented unit normals $n$ to $\widetilde H$
and $\mathbf n$ to $H$ we have $\pi_*n=\mathcal{X}^{1/2}\mathbf n$. Hence
\[
 h(\widetilde\nabla_{\bar N}\bar N,\mathbf n)=\mathcal{X}^{1/2}g(\nabla_NN,n).
\]
Since $\mathcal{X}>0$, the null second fundamental forms have the same sign. Moreover,
a null $g$-geodesic initially orthogonal to $T$ remains so by \eqref{nable Killing} and projects to a null $h$-geodesic up to reparametrization.\par
A $C^2$ supporting hypersurface as in Definition~\ref{pseudo-convex} lifts to one for $\widetilde H$.
Conversely, let $Y$ support $\widetilde H$ at $q$ over $P$. Then $T_q\in T_qY$, since otherwise
$\pi|_Y$ would be a local diffeomorphism at $q$ despite $\pi(Y)\subset\overline{H_{\rm in}}$.
Choose a local section $S$ tangent to $T_q^\perp$ at $q$. The lift of $\pi(Y\cap S)$ shares
the normal to $Y$ at $q$ and contains $Y\cap S$, so its second fundamental form agrees with
that of $Y$ on horizontal tangents. Thus $\pi(Y\cap S)$ is the required support for $H$.\endgroup
\end{proof}

\begin{definition}\label{lifts}
For any hypersurface $H\subset \tilde{\cal E}^{2+1}$ we define its lift to ${\cal E}^{3+1}$ via the flow $\psi_{t,\T}$ generated by $\T$.

\[
 {\rm Lift}_\T[H]=\bigcup_{t\in \mathbb{R}}\psi_{t,\T}(H)
\]
This operation  extends to any subset  $\Omega\subset {\cal E}^{2+1}$ in fact, defining:

\[
{\rm Lift}_\T[\Omega]=\bigcup_{t\in \mathbb{R}}\psi_{t,\T}(\Omega)
\]
\end{definition}
\medskip

In all settings below,  any domains
$\Om_{\rm in}\subset{\cal E}^{2+1}$ will also contain a rotational Killing field $\tZ$.
The lifts ${\rm Lift}_\T[\Om_{\rm in}]$ of these domains will contain a Killing field $\Z$ which commutes with $\T$ and
projects to $\tZ$ in the reduced
picture.  This Killing field will extend to $H$ continuously.  Moreover the domains $\Om_{\rm in}$ will be invariant under the flow of $\tZ$.   Thus in particular we will
 have ${\cal L}_Z g=0$ or ${\cal L}_{\tZ} h=0$ on
 $\overline{\Om_{\rm in}}$,  by continuity of the Killing equation.

We then extend the definition of ${\rm Lift}_\T$ to the vector field $\tZ$:

\begin{definition}\label{lift Z}
Consider any 1-dimensional curve  $c\subset {\cal E}^{2+1},$ with \\
$c=\bigcup_{s\in [s_l,s_r]}c(s), s\in [s_l,s_r]$.  Assume the Killing field $\tZ$ exists in a domain
$\overline{\Omega}\subset {\cal E}^{2+1}$ which contains $c$, and $\overline{\Omega}$ is $\tZ$-invariant  We then define:
\[
{\rm Lift}_{\tZ} [c]=\bigcup_{\varphi\in [0,2\pi)} \psi_{\varphi,\tZ} (c)
\]
\end{definition}
 We  introduce the convention
 that unless stated otherwise, any hypersurface $H\subset \cal E$ that divides
$\cal E$ into ${\cal E}_{in},{\cal E}_{out}$ where ${\cal E}_{in}$ has a rotational Killing field $\tZ$, then $H$ will be $\tZ$-invariant.
\medskip

\begin{remark}
We will also need a notion of pseudo-convexity for surfaces $H\subset \overline{\cal E}^{3+1}$ at points $P\in \partial {\cal E}^{3+1}$.
The projected metric $h$ is not a suitable framework in which to study the pseudo-convexity of $H$ at $P$, since $h$ is badly singular at $P$.
Instead,  we use the full space-time.   We will then apply the same definition as in Definition \ref{pseudo-convex}, where
the surfaces $H$ need to be $\T$-invariant.

 \end{remark}
In particular it is useful to note the following ``automatic'' pseudo-convexity:

\begin{lemma}
\label{pseud autom}Consider any $T$-invariant
domain $\Omega$ in $\overline{{\cal E}^{3+1}}$ in which the Killing field $Z$ from $\Omega_{\cal H}\subset \Omega$ has extended.  Choose a point $Q\in \partial {\cal E}^{3+1}\bigcap \partial \Omega$.

Taking $x,y$ coordinates normal to $T, Z$,  the metric $g$ in $\Omega$  will be assumed  of the form:
\[
g_{tt}dt^2+2g_{t\varphi}dtd\varphi+g_{\varphi\varphi}d\varphi^2 +g_{xx}dx^2+2g_{xy}dxdy+g_{yy}dy^2.
\]
where $T=\partial_t, Z=\partial_\varphi$ and all metric components depend only on $x,y$.  The above coordinate system holds in the region $F(x,y)\le 0$ where
$F(x,y)=y-Mx-x^2b_0(x,y)$.  Here $M>0$ and $b(x,y)$ is a smooth function.
In an open  neighborhood $\omega$ of $Q$ we have
 $\overline{\Omega}\bigcap \omega= \{F\le 0\}\bigcap \omega$.

Then the Lipschitz surface ${\cal L}= \big( \{x=0, y\ge 0\}\bigcap \omega\big)\bigcap \big{(} F=0\}\bigcap \omega\}$ is $T$-conditionally pseudo-convex at $Q$ from
$\omega_{in}=({\cal E}^{3+1})^c\bigcup
\{F\le 0\}\bigcap \omega$ into
$\omega_{out}= \big( {\cal E}^{3+1}\bigcap \{F\ge 0\}\big)\bigcap \omega$.
\end{lemma}

\begin{proof}
The proof follows since the unique $T$-normal geodesic through $Q$ is tangent to $T(Q)$ and is tangent to $y=0$ there.  Thus if we consider the curve $y=\frac{M}{2}x$ in $\omega$ (which  cuts through $\partial {\cal E}^{3+1}$), we  readily find that this surface is smooth and T-conditionally pseudoconvex, and entirely contained in $\overline{\omega_{in}}$.  For a calculation that makes the T-conditional pepseudo-convexity visible in the projected picture see
Lemma \ref{KNN Ric asymptotics} (in particular \eqref{eq:Kasym}).
\end{proof}
 \medskip

A key proposition we will be using throughout the paper concerns the
extendability of Killing fields in vacuum space-times across pseudo-convex
hypersurfaces (in our more general notion of pseudo-convexity). The key result we will use is the following direct consequence of Proposition \ref{local extn prop}.
\begin{proposition}
\label{extension prop}
Consider an open set ${\cal O}\subset{\cal E}^{2+1}$
oriented time-like hypersurface $H\subset{\cal O}$, and assume that for some point $P\in H$,
$H$ is pseudo-convex into $H^+$, in the sense of definition   \ref{pseudo-convex}.
Assume further that there exists  a Killing field $\Z$ in ${\rm Lift}[H^-]$, locally near $P$,  and that $\Z$
 extends to  $H$ which is $\Z$-invariant.

Then the Killing field $\Z$ extends to a $\T$-invariant  open neighborhood of $H$, which a fortiori is also $\Z$-invariant.
Moreover, if $\Z$ commutes with $\T$ in $H^-$ then the extension into $H^+$ still commutes with $\T$.

Ib the $(3+1)$-ergoregion, for points $P\in \{X=0\}$,
  assuming that $H$ if locally of the form $\{F=0\}$ as in Lemma \ref{pseud autom},  then $\Z$ extends to an open neighborhood of $H$ in ${{\cal M}^{3+1}}$.
\end{proposition}

\begin{proof}
Let us first note that for each point $P\in H$ there exists an extension of $\Z_P$ to an open neighborhood $\omega(P)$ by virtue of Proposition \ref{local extn prop}
(The Proposition is applied to the ${\cal C}^2$ hypersurface $Y$ and the local half-space
 $Y^-$ that it defines).  Our claim will follow once we know that $\Z_P=\Z_Q$ in intersections $\omega(P)\bigcap\omega(Q)$.

 This fact follows immediately from the following Lemma:

\begin{lemma}
 Consider any manifold with a Lorenzian metric, and let $\Omega\subset M$ be an open connected set. Assume that there exist two Killing fields $\tZ_1,\tZ_2$ in $\Omega$, and that $\tZ_1=\tZ_2$ in an open subset $\omega\subset\Omega$.  Then $\tZ_1=\tZ_2$ throughout $\Omega$.
 \end{lemma}

 \begin{proof}
 This follows since a Killing field in an open connected domain is uniquely determined by the values of $\tZ,\nabla\tZ$ at one point $Q$ in $\Omega$.  This follows since $\tZ$ must satisfy the
 prolongation of the Killing  equation $\nabla^2_{ab}\tZ_c=R_{dabc}\tZ^d$.
 \end{proof}

In view of this Lemma, our Proposition follows directly from Proposition \ref{local extn prop} at points in the interior of ${\cal E}$.
A little extra care is need on applying it at the points on $H\bigcap \partial{\cal E}$,  where  that argument is not directly applicable.
 We can apply it however, by considering a ${\cal C}^2$ extension of $\{F=0\}=H$ \emph{into} ${\cal E}^c$. By making the extension small enough into ${\cal E}^{3+1})^c$. We have $\Z$ existing in ${\cal E}^{3+1})^c$ again by the prior Proposition.
\end{proof}

We will need to extend this proposition to produce an extension on domains of definite size.  What will be important will be to be able to foliate the domains into which we wish to extend by
pseudo-convex hypersurfaces.  In particular we claim:

\begin{proposition}\label{foln extension}
Consider a domain $\Om\subset{\cal E}^{2+1}$  $\Om_{\cal H}\subset\Om$ in which $\tZ$ is known to exist.  Assume the boundary $\partial_{out}\Om$ is piecewise ${\cal C}^2$.
Assume there exists a continuous outward-increasing 1-parameter family of ${\cal C}^2$ hypersurfaces $Y_{z}, z\in [0,\delta]$  so that $Y_0=\partial_{out}\Om$.
Assume further that all
hypersurfaces $Y_{z}, z>0$ intersect $\partial{\cal E}$,  and moreover that the closed hypersurfaces $Y_{z}\bigcap \overline{\cal E}$
are $\T$-conditionally
pseudoconvex. at all points, in the sense of Definition \ref{pseudo-convex}.

Then $\tZ$ extends  to $\bigcup_{z\in [0,\delta]}Y_{z}$.
\end{proposition}

 \begin{proof}
This follows from   Proposition \ref{extension prop} straightforwardly by an open-closed argument.
 \end{proof}
 \medskip

 The next challenge is to construct such continuous outwards-expanding pseudo-convex families $Y_{z}$. This will be taken up in the next section.
 We first introduce a useful tool for this construction.

\subsection{Canonical splitings in space-time admitting stationarity and rotation.}

Our result will be based on showing that the Killing field $\Z$ extends throughout the ergo-region.
We do this essentially by a continuity argument, gradually constructing a foliation of ${\cal E}$ by suitable surfaces
across which $\Z$ can be continuously extended.

In our construction, a very useful benchmark for studying the ``progress'' of how far in ${\cal E}$  we have extended will be provided by certain
\emph{totally geodesic} surfaces that can be constructed on any connected region where we have already shown $\Z$ to exist.
This is because of a certain integrability of the space ${\rm Span}\langle \T, \Z\rangle^\perp$ which stems from the
 fact that $\Z$ is a rotation on the bifurcation sphere.
 In particular we have the following result:

\subsubsection{Circularity, and Papapetrou surfaces }

\begin{lemma}[Circularity from a local rotational axis]\label{Papapetrou}
Let $(\Omega,g)$ be a connected, simply connected, four-dimensional
Lorentzian manifold satisfying $\operatorname{Ric}(g)=0$.
Let $T,Z$ be smooth Killing fields on $\Omega$ with $[T,Z]=0$.
Suppose that, on some open subset of $\Omega$, $Z$ generates
rotations about a nonempty axis. In particular,  $Z$ has closed and $2\pi$-periodic orbits and $Z(p)=0$
for some $p\in\Omega$.

Then the circularity identities
\begin{equation}\label{circ ids}
T^\flat\wedge Z^\flat\wedge dT^\flat=0,
\qquad
T^\flat\wedge Z^\flat\wedge dZ^\flat=0
\end{equation}
hold throughout $\Omega$.

Consequently, on the open set where
$\operatorname{span}\{T,Z\}$ is 2-dimensional,   its orthogonal
distribution is integrable. Through each point of this set
passes a unique maximal connected immersed integral surface,
orthogonal to both Killing fields. These Papapetrou surfaces
are spacelike wherever $\operatorname{span}\{T,Z\}$ is timelike.
\end{lemma}

\begin{proof}
Choose an orientation and define the twist one-forms
\[
\omega_T=*(T^\flat\wedge dT^\flat),
\qquad
\omega_Z=*(Z^\flat\wedge dZ^\flat).
\]
The vacuum equations imply $d\omega_T=d\omega_Z=0$.
Since $T,Z$ are commuting Killing fields,
\[
\mathcal L_Z\omega_T=\mathcal L_T\omega_Z=0.
\]
Cartan's formula therefore gives
\[
d\bigl(\omega_T(Z)\bigr)=0,
\qquad
d\bigl(\omega_Z(T)\bigr)=0.
\]
Both scalars are constant on $\Omega$. At the axis point $p$,
$Z(p)=0$ and thus  $\omega_Z(p)=0$, so both constants vanish.
Equivalently,
\[
T^\flat\wedge Z^\flat\wedge dT^\flat
=
T^\flat\wedge Z^\flat\wedge dZ^\flat
=0.
\]
These are the Frobenius conditions for
$\ker T^\flat\cap\ker Z^\flat$. The assertions about integral
surfaces follow from the Frobenius theorem. Their spacelike
character follows wherever the Killing plane is timelike.
\end{proof}

We will call such surfaces Papapetrou surfaces.  These also exist in the projected picture:

\begin{proposition}\label{papa prop}
Consider $\Omega\subset {\cal E}^{3+1}$ be a $\T$-invariant
open region in ${\cal E}^{3+1}$ where the vacuum  space-time metric $g$
admits a second, rotational Killing field $\Z$ which commutes with
the original Killing field $\T$.  Assume further that $\Z,\T$ satisfy the circularity conditions \eqref{circ ids}  in
 some open subset of $\Omega$.

Then consider the reduced setting $(\tilde{\Omega},h)\subset ({\cal E}^{2+1},h)$. Then the planes
$\tZ^\perp$ in $\tilde\Omega$ are an integrable distribution, which is also totally geodesic in $h$.
\end{proposition}
\begin{proof}
The proof is essentially immediate from Lemma \ref{Papapetrou} : Consider any
Papapetrou surface $\Sigma$ in $\Omega$  and consider its image in the projected picture.
The surface $\Sigma$ is still totally geodesic since it was normal to $\T$.
And it is still normal to $\tZ$ since it was normal to both $\T,\Z$ in the original picture.
So $\tilde{\Sigma}$ is the required surface in the projected picture.
\end{proof}
\medskip

So in the projected picture, in any connected open set  where we have proven that $\tZ$ extends
we automatically have a $\tZ$-normal totally geodesic hypersurface which we call the Papapetrou surface.

We note that this notion of ``outer boundary'' extends in the same way to the Papapetrou surfaces
$\Sigma\subset\Omega$ as it was defined for $\T,\Z$-invariant domains $\Omega$ before.
Moreover, normal vector fields to outer boundaries $\partial_{out}\Omega$ or
$\partial_{out}\Sigma$
   will be called ``outward pointing'' if they point outside  $\Omega$ or $\Sigma$.
 Also often the outer boundaries $\partial_{out}\Omega$, $\partial_{out}\Sigma$ will
 consist of  piecewise ${\cal C}^2$ surfaces/curves
 that joint at angles. These angles will be ``outward $<\pi$'' if the angles
 \emph{inside} $\Omega/\Sigma$ is $>\pi$.

\subsection{Pseudo-convexity registered on the  Papapetrou surfaces.}

In this section we will be considering any domain  ${\cal O}\subset {\cal E}^{2+1}$ which admits a Killing field $\tZ$, and $\cal O$ is $\tZ$-invariant. We will study some properties of Papapetrou surfaces in such domains.
\medskip

We consider a $\tZ$-invariant domain $\cal O$, and note that the condition that
$\partial \cal O$ is pseudo-convex at $P\in\partial\cal O$ can
 be recast in a very simple way in terms of the Papapetrou surface $\Sigma$ through
 $P$.

 Consider the point $P\in\partial\cal O$ as above, and consider a ${\cal C}^2$ $\tZ$-
 invariant hypersurface $H$ through $P$. Consider further the two distinct null
 vectors $N,\uN$ that are tangent to $H$ at $P$.

 \begin{definition}
 Consider the maximally extended geodesics $\gamma_N(s),\gamma_\uN (s)$
 emanating from $N,\uN$, \emph{inside} $\overline{\cal O}$. Consider the surfaces
 ${\rm Lift}_{\tZ}\gamma_N, {\rm Lift}_{\tZ}\gamma_\uN$. We define the intersections
 ${\rm Lift}_{\tZ}\gamma_N\bigcap \Sigma(P)$,
 ${\rm Lift}_{\tZ}\gamma_\uN\bigcap \Sigma(P)$ to be
 ``p-curves''.
    \end{definition}

We will show next that:

\begin{lemma} The p-curves ${\rm Lift}_{\tZ} \gamma_N\bigcap \Sigma(P)$,
 ${\rm Lift}_{\tZ}\gamma_\uN\bigcap \Sigma(P)$ \emph{coincide}.
 We can therefore speak of \emph{the} p-curve corresponding to either $N$ or $\uN$.
\end{lemma}

\begin{proof}
Locally choosing coordinates $x,y$ on $\Sigma$, we complement these by the $\varphi$
coordinate on the $\tZ$-direction, the metric $h$ can be written in the form:

\begin{equation}\label{split.form}
h^{2+1}=h_{xx}dx^2+2h_{xy}dxdy+h_{yy}dy^2+h_{\varphi\varphi}d\varphi^2.
\end{equation}
Then null vectors $N,\uN$ at the same point come in pairs: If $N=a\tZ+V$, then $\uN=-a\tZ+V$ is also null.
The result follows by considering the geodesic equation in these two coordinates for these two vectors.
\end{proof}

\medskip
Then we observe that pseudo-convexity can be entirely re-cast as convexity with
respect to p-curves on the surface $\Sigma$:

\begin{lemma}
A local,  ${\cal C}^2$ $\tZ$-invariant oriented hypersurface $H\subset {\cal O}\subset{\cal E}^{2+1}$ is pseudo-convex at a point $P\in H\bigcap \Sigma$ if and only if the intersection $H_{\rm cut}=H\bigcap \Sigma$ has
the property that the p-curve that is tangent to $H_{\rm cut}$ at $P$ lies in $H_{\rm in}$ with first order of contact.

A domain $D\subset \Sigma$ with $\partial D$ being Lipschitz at $P$ is pseudo-convex at $P$ if and only
 if there exists a ${\cal C}^2$ curve $y\subset \overline{D}$ with $y\bigcap \partial D=P$ and
$y$ is p-convex at $P$.
\end{lemma}
\medskip

In view of this:
\begin{definition}\label{def p-convex}
We call domains  in a Papapetrou surface  $\Sigma\subset\Omega$ ``p-convex'' if they are intersections of $\tZ$-invariant pseudo-convex
surfaces (in the sense of Definition \ref{pseudo-convex}) with $\Sigma$.
\end{definition}

As we just saw,  p-convex domains in $\Sigma$ have the property that their $\tZ$-lift is pseudo-convex in ${\cal E}^{2+1}$.
\medskip

This leads us to introduce the notion of \emph{supporting directions}:

\begin{definition}
Consider any $\tZ$-invariant domain  ${\cal O}\subset {\cal E}^{2+1}$, and a Papapetrou surface $\Sigma^2\subset {\cal O}$.
Consider
 any domain $\cal D$ in $\Sigma$ which is p-convex  at a point $P\in\partial \cal D$.
Consider  the set of unit vectors $v$  at $P$ for which the p-curve emanating from $v$ is tangent (at $P$) to
some ${\cal C}^2$ domain in  $ \overline{\cal D}$
with first order of contact.

This set of vectors is called the set of ``supporting vectors'' of $\cal D$ at $P$ and denote it by ${\rm Supp}[{\cal D},P]$.
\end{definition}

We call the $p$-curve emanating from any
$v\in {\rm Supp}[{\cal D},P]$ a \emph{supporting $p$-curve}
of ${\cal D}$ at $P$.

Note that if $\partial\cal D$ is p-convex then by definition,  every point  on $\partial {\cal D}$ has at least one supporting vector.
\medskip

\begin{lemma}\label{pseud true}
Consider a domain $\Om\subset {\cal E}^{2+1}$ where $\tZ$ exists, with associated Papapetrou curface $\Sigma_\Omega\subset\Om$.
Assume the outer boundary of $\Sigma_\Omega$  consists of a finite union of ${\cal C}^2$-segments $c_i$ which join up at
angles which are outward $\le\pi$: ${\cal C}=\bigcup_{i=1}^Mc_i$.
Assume the $c_i=\bigcup_{s\in[s_l,s_r]} c_i(s)$'s are outward strictly p-convex.  Then ${\cal C}$
is p-convex in the sense of definition \ref{def p-convex}.
\end{lemma}

\begin{proof}
The only thing to do is for each corner point $P$ to construct a smooth supporting curve that touches ${\cal C}$ at $P$ only.
This is essentially immediate, after  we express the pseudo-convexity coefficient $K_{VV}(P)$ of a $\tZ$-invariant ${\cal C}^2$ surface $Y\owns P$ in $\Om$
and and the  touching coefficient of $Y\bigcap \Sigma$ with its tangent  p-curve through $P$.

\begin{lemma}
\label{touching coeff}
Consider a connected domain $\Omega$ where $\tZ$ extends, and consider the associated Papapetrou surface
$\Sigma_\Om\subset\Om$.  Consider a $\tZ$-invariant surface $Y\subset\Omega$ which is piecewise ${\cal C}^2$.

Consider a piecewise ${\cal C}^2$-curve $c(s)$,  and a point $P\in c$ where $c$ is smooth
and take $V$ any null vector tangent to ${\rm Lift}_{\tZ}[c]$ at $P$.
Let $\gamma(s)$ be the corresponding p-curve, with $s$ normalized so that $V(s)=1$ where $\tZ(s)=0$,
and $\gamma(0)=P$.  Construct Gaussian normal coordinates on $\Sigma$ near $P$ off of $\gamma(s)$.  Let $t$ be the
coordinate off of $\gamma$, normalized so that $\partial_t|_{t=0}=n$, where $n$ is the unit normal vector to $\gamma$ pointing towards $c$.

Express $c$ locally as a graph of the form $c=\{t=f(s)  \}$.  Then
\[
K_{VV}(P)=-\frac{d^2}{ds^2}|_{s=0}f.
\]

\end{lemma}
We can now complete the proof of Lemma \ref{pseud true}.

 Consider a very small ball around $P$ that contains no other corner points.  suppose $P$ joins
$c_{j-1}, c_j$ which have supporting half-spaces $H_{j-1}, H_j\subset \Om$ at $P$.  The unit tangent vectors $\dot{c}_{j-1}(s_{j-1})$ and
 $\dot{c}_j(s_{j-1})$ form an angle $\omega\in (0,\pi)$.  We may then take a vector $\dot{c}_{j-1}(s_{j-1})+\dot{c}_j(s_{j-1})$ at $P$, which bisects $\omega$.  We can consider a p-curve through $P$ with unit tangent vector
 \[
\vec{w}(P)=\frac{\dot{c}_{j-1}(s_{j-1})+\dot{c}_j(s_{j-1})}{\|\dot{c}_{j-1}(s_{j-1})+\dot{c}_j(s_{j-1})\|}
 \]
This curve is by construction locally contained in $H_{j-1}\bigcup H_j$.  We can then consider the perpendicular vector $\vec{w}^\perp(P)$ which points into $\Om^c$. Making the p-curve emanating from $\vec{w}(P)$ the $x$-axis and the geodesics emanating from $\vec{w}^\perp$ the y-direction, we can merely construct the half-space
 $y\le \alpha x^2$, with $\alpha>0$ and $|x|$ small enough. \end{proof}

\medskip

We next compare the null second fundamental form of a $\tZ$-invariant
surface ${\cal S}\subset\Om\subset{\cal E}^{2+1}$ with the geodesic
curvature of the curve $c={\cal S}\cap\Sigma_\Om$. Write $h=h^{2+1}$.
Choose the unit normal $n$ to $c$ in $\Sigma_\Om$ so that, at $P$,
it points out of the supporting half-space of $c$. Parametrize $c$
by $\sigma$, with $c({\sigma}_*)=P$ and $h(\dot c({\sigma}_*),\dot c({\sigma}_*))=1$.

Let $t$ be signed geodesic distance from $c$ in $\Sigma_\Om$,
increasing in the direction of $n$, and extend $\sigma$ along the normal
geodesics by keeping it constant. Using $\varphi$ as the flow parameter
of $\tZ$, we obtain coordinates $(\sigma,t,\varphi)$ near $P$ in which
${\cal S}=\{t=0\}$ and $\partial_{\varphi}=\tZ$. By the orthogonal
splitting \eqref{split.form}, $\nu=\partial_t$ is the unit normal
to ${\cal S}$ and agrees with $n$ along $c$.

Set $h_{\sigma\sigma}=h(\partial_{\sigma},\partial_{\sigma})$ and introduce the orthonormal
tangent frame
\[
u=\frac{\tZ}{H},
\qquad
e=\frac{\partial_{\sigma}}{\sqrt{h_{\sigma\sigma}}}.
\]
We use the sign convention
\[
K(U,V)=h(\nabla_U\nu,V),
\qquad
\kappa_p(P)=h(\nabla_e\nu,e)\big|_P,
\]
so that $\kappa_p(P)$ is positive when the length element of $c$
at $P$ increases under the normal variation in the direction $n$.
We take \(\widehat N=u+e\) and \(\underline{\widehat N}=u-e\), with normalization
\begin{equation}\label{eq norm}
h({\widehat N},{\underline{\widehat N}})=-2,
\qquad
h({\widehat N},\tZ)=h({\underline{\widehat N}},\tZ)=-H.
\end{equation}
With these conventions, the curvature components at $P$ are given by:
\begin{equation}\label{kappa KNuN forms}
\begin{aligned}
\kappa_p(P)
&=\left.\frac{\partial_t h_{\sigma\sigma}}{2h_{\sigma\sigma}}\right|_{P}, \\[4pt]
K_{{\widehat N}{\underline{\widehat N}}}(P)
&=\left.
  \left(
  -\frac{\partial_t h_{\sigma\sigma}}{2h_{\sigma\sigma}}
  -\partial_t\log H
  \right)\right|_{P}, \\[4pt]
K_{{\widehat N}{\widehat N}}(P)=K_{{\underline{\widehat N}}{\underline{\widehat N}}}(P)
&=\left.
  \left(
   \frac{\partial_t h_{\sigma\sigma}}{2h_{\sigma\sigma}}
  -\partial_t\log H
  \right)\right|_{P}.
\end{aligned}
\end{equation}

We also introduce the notion of surfaces $\Sigma$ being  \emph{globally p-convex} that will be used much later in our proof.

\begin{definition}
Consider a connected domain $\Omega\subset {\cal E}^{2+1}$ where $\tZ$ is known to exist and  let $\Sigma_\Om\subset \Om$ be a Papapetrou hypersurface.
 We call $\Sigma_\Om$ \emph{globally} p-convex
if for any $P\in \partial\Sigma$ and any supporting vector $V$ at $P$,
the maximally extended in $\Sigma_\Om$ p-curve $c_{V(P)}(s)$, $s\in [\sigma_-,\sigma_+]$ terminates on $\Om_{\cal H}$.
I.e. $c_{V(P)}(\sigma_-),c_{V(P)}(\sigma_+)$ lie on $\Om_{\cal H}$.
\end{definition}
\medskip

\subsection{The hidden convexity in the projected Einstein equations.}

 We now consider variations of $\tZ$-invariant hypersurfaces and measure the effect
 of the variation on the pseudo-convexity coefficient. We consider the first variation under a vector field $f\cdot \nu$, where $f$ is a scalar valued function over the original
hypersurface $Y_0$.

Let $Y_{z}$ be a family of timelike hypersurfaces with spacelike unit
normal $\nu$, and let
\[
K(X,Y)=g(\nabla_X\nu,Y).
\]
Suppose the variation vector field is
\[
\frac{d}{dz}=V=f\nu.
\]
If $\{E_i\}$ is an orthonormal frame parallel propagated along $\nu$,
\[
\nabla_\nu E_i=0,
\]
then
\[
\boxed{
\dot K_{ij}
=
-\nabla_i\nabla_j f
-
fK_i{}^kK_{kj}
-
fR_{i\nu j\nu}.
}
\]

Here the sign convention on the curvature tensor is such that:
\[
{\rm Ric}_{ac}[h]=h^{bd}R_{abcd}.
\]

Thus, letting ${\widehat N},{\underline{\widehat N}}$ being parallel-transported null frames along $\nu$ with $h({\widehat N},{\widehat N})=h({\underline{\widehat N}},{\underline{\widehat N}})=0, h({\widehat N},{\underline{\widehat N}})=-2$, with ${\widehat N},{\underline{\widehat N}}$ are initially
normalized by imposing \eqref{eq norm}
we consider the above equation to derive that the component $K_{{\widehat N}{\underline{\widehat N}}}$ satisfies the equation:

\begin{equation}
\label{KnuN evol}
\frac{d}{dz} K_{{\widehat N}{\underline{\widehat N}}}(z)=-\nabla_{{\widehat N}}\nabla_{{\underline{\widehat N}}}f +[\frac{1}{2}K_{{\widehat N}{\underline{\widehat N}}}K_{{\widehat N}{\underline{\widehat N}}}+\frac{1}{2}K_{{\widehat N}{\widehat N}}K_{{\underline{\widehat N}}{\underline{\widehat N}}}-R_{\nu {\widehat N}\nu {\underline{\widehat N}}}]f.
\end{equation}

The components $K_{{\widehat N}{\widehat N}}, K_{{\underline{\widehat N}}{\underline{\widehat N}}}$ satisfy:

\begin{equation}
\label{KNN evol}
\frac{d}{dz} K_{{\widehat N}{\widehat N}}(z)=-\nabla_{{\widehat N}}\nabla_{{\widehat N}}f+K_{{\widehat N}{\underline{\widehat N}}} K_{{\widehat N}{\widehat N}}f-R_{\nu {\widehat N}\nu {\widehat N}}f,
\end{equation}

\begin{equation}
\label{KuNuN evol}
\frac{d}{dz} K_{{\underline{\widehat N}}{\underline{\widehat N}}}(z)=-\nabla_{{\underline{\widehat N}}}\nabla_{{\underline{\widehat N}}}f +K_{{\widehat N}{\underline{\widehat N}}} K_{{\underline{\widehat N}}{\underline{\widehat N}}}f-R_{\nu{\underline{\widehat N}} \nu{\underline{\widehat N}}}f.
\end{equation}

We recall that by the definition of the Ricci curvature $R_{{\widehat N}\nu {\widehat N}\nu}={\Ric}_h({\widehat N},{\widehat N})$.
Let us now consider the case where $h$ is known to admit a Killing field $\tZ$ at the point $P$ of evaluation.
Then
\[
K_{{\widehat N}{\underline{\widehat N}}}=-K_{{\widehat N}{\widehat N}}- 2\partial_{\nu}\log H.
\]

Thus equation \eqref{KNN evol} can be re-expressed as:

\begin{equation}
\label{KNN weighted evol}
\frac{d}{dz} K_{{\widehat N}{\widehat N}}(z)+ 2\partial_{z}\log H\cdot K_{{\widehat N}{\widehat N}}=-\nabla_{{\widehat N}}\nabla_{{\widehat N}}f- \bigg( K_{{\widehat N}{\widehat N}} K_{{\widehat N}{\widehat N}}+R_{\nu {\widehat N}\nu {\widehat N}}\bigg)f,
\end{equation}
Therefore:

\begin{equation}\label{var KNN corr}
H^{-2}\cdot \frac{d}{dz} \big[ H^2\cdot K_{{\widehat N}{\widehat N}}(z)]=-\nabla_{{\widehat N}}\nabla_{{\widehat N}}f-\bigg( K_{{\widehat N}{\widehat N}} K_{{\widehat N}{\widehat N}}+R_{\nu {\widehat N}\nu {\widehat N}}\bigg)f.
\end{equation}

We will be constructing a foliation of strictly smooth pseudo-convex hypersurfaces in the projected metric,
which sweep out the entire ergoregion in the projected picture.  In particular we will construct a continuous  1-parameter family $L_{z}, z\in [0,T)$ of
time-like  pseudo-convex hypersurfaces  which exhaust ${\cal E}^{2+1}$ and across which $\tZ$ extends.
We will show that in fact the extended $\tZ$ is tangent to the leaves $L_{z}$ everywhere.

Concurrently with the continuous construction of $Y_{z}$ we will show the extension of the Papapetrou
surface as a totally geodesic hypersurfaces, everywhere normal to $\tZ$.
Thus ultimately we will have a \emph{global} Papapetrou surface throughout ${\cal E}^{2+1}$.

 \subsection{Some useful technical facts}

We next put down some useful facts about the span of $\T,\Z$ in the $(3+1)$-dimensions in
connected open sets where $\T,\Z$ are Killing and commute.
We are interested in the span being time-like., which is measured by the signed area of the rectangle defined by $\T, \Z$.
 \subsubsection{Lower bounds on the time-like span of $\T,\Z$.}

\begin{lemma}[Carter identity and propagation of the area function]
Let $(M,g)$ be a Lorentzian manifold, and let $T,Z$ be
commuting Killing fields satisfying
\[
T^\flat\wedge Z^\flat\wedge dT^\flat=0,
\qquad
T^\flat\wedge Z^\flat\wedge dZ^\flat=0.
\]
Define
\[
w:=T^\flat\wedge Z^\flat,
\qquad
W:=g(T,Z)^2-g(T,T)g(Z,Z).
\]
Then Carter's identity holds:
\[
\boxed{w\wedge dW=W\,dw.}
\]

Let $G$ be an auxiliary Riemannian metric, and let
$\gamma:[0,S]\to M$ be a $C^1$ curve satisfying
\[
g(\dot\gamma,T)=g(\dot\gamma,Z)=0,
\qquad
w|_{\gamma(s)}\ne0.
\]
Then
\[
\frac{d}{ds}W(\gamma(s))=a(s)W(\gamma(s)),
\]
where $a$ can be chosen continuously and satisfies
\[
|a(s)|
\le
\frac{|dw|_{G}}{|w|_{G}}(\gamma(s))\,|\dot\gamma(s)|_{G}.
\]
Consequently, if $W(\gamma(0))>0$, then
\[
W(\gamma(0))e^{-I(s)}
\le W(\gamma(s))
\le W(\gamma(0))e^{I(s)},
\]
where
\[
I(s):=\int_0^s
\frac{|dw|_{G}}{|w|_{G}}(\gamma(\tau))
|\dot\gamma(\tau)|_G\,d\tau.
\]

In particular, suppose along $\gamma$ that
\[
|T^\flat\wedge Z^\flat|_G\ge m>0,
\]
and
\[
|T^\flat|_G\le N_T,\quad |Z^\flat|_G\le N_Z,
\qquad
|dT^\flat|_G\le D_T,\quad |dZ^\flat|_G\le D_Z.
\]
Writing
\[
C:=\frac{D_TN_Z+N_TD_Z}{m},
\qquad
L_G(s):=\int_0^s|\dot\gamma(\tau)|_G\,d\tau,
\]
we have
\[
\boxed{
W(\gamma(0))e^{-CL_G(s)}
\le W(\gamma(s))
\le W(\gamma(0))e^{CL_G(s)}.
}
\]
\end{lemma}

\begin{proof}
On $\{W\ne0\}$, commutation and orthogonal transitivity
give local coordinates $(t,\varphi,x^A)$ such that
\[
T=\partial_t,\qquad Z=\partial_{\varphi},
\qquad g_{tA}=g_{\varphi A}=0.
\]
In these coordinates,
\[
w=-W\,dt\wedge d\varphi,
\]
which immediately gives $w\wedge dW=W\,dw$.
On the interior of $\{W=0\}$ both sides vanish, and
continuity proves the identity everywhere.

Put $V=\dot\gamma$. Locally along $\gamma$, choose
$G$-orthonormal vectors $E_1,E_2$ such that
\[
w(E_1,E_2)=|w|_G.
\]
 Orthogonality gives $w(V,\cdot)=0$.
Evaluating Carter's identity on $(E_1,E_2,V)$ yields
\[
|w|_G\,V(W)=W\,dw(E_1,E_2,V).
\]
Hence one may take
\[
a(s)=\frac{dw(E_1,E_2,V)}{|w|_G},
\qquad
|a(s)|\le \frac{|dw|_G}{|w|_G}|V|_G.
\]
This coefficient is independent of the choice of oriented
orthonormal basis of the two-plane determined by $w$.

Integration of the scalar ODE gives
\[
W(\gamma(s))
=
W(\gamma(0))
\exp\left(\int_0^s a(\tau)\,d\tau\right),
\]
and therefore the bounds involving $I(s)$. Finally,
\[
dw=dT^\flat\wedge Z^\flat-T^\flat\wedge dZ^\flat
\]
implies
\[
|dw|_G
\le |dT^\flat|_G|Z^\flat|_G
   +|T^\flat|_G|dZ^\flat|_G.
\]
Thus $I(s)\le CL_G(s)$, proving the final estimate.
\end{proof}

\subsubsection{The initial pseudo-convexity and bounds.}
We recall that our construction will commence from the boundary of the domain $\Omega_{\cal H}$, which
we know to be strictly pseudo-convex in the $(3+1)$-picture, and in particular $\T$-conditionally pseudo-convex.  We consider it in the projected picture in
${\cal E}^{2+1}$. We let $N$ be an intrinsically affine null tangent on $\partial\Omega_{\cal H}$ normalized
so that $h(N,\tZ)=-1$.  We measure the second fundamental form of $\partial\Omega_{\cal H}$ with
respect to the outward-pointing unit normal vector field $\nu$.  Let $K(N,N)$ be the second fundamental
form of this surface.  We know that $K(N,N)<0$ on the entire surface.
We will see by later calculations that in fact $-\mathcal{X}^{3/2}H^2K(N,N)$ is bounded above and below.
We will let $k_{\min}>0$ and $K_{\max}>0$ to be the lower and upper bounds of this quantity on
$\partial\Omega_{\cal H}$:

\[
k_{\min}\le -\mathcal{X}^{3/2}H^2K(N,N)\le K_{\max}
\]

We also choose a quantity $\delta_1>0$ small enough so that
$d\mathcal{X}\ne 0$ in $\{{\cal E}^{2+1}\setminus \Omega_{\cal H})\bigcap \{{\mathcal{X}}\le\delta_1\}$, \emph{and}
all level sets $\{\mathcal{X}=\delta\}$ with
$\delta<\delta_1$ in ${\cal E}^{2+1}\setminus (\Omega_{\cal H})^c$ are pseudo-convex in the direction
 pointing
\emph{towards} $\{\mathcal{X}=0\}$.

\section{The construction of the pseudo-convex foliation.}

Since pseudo-convexity of a $(1+1)$-hypersurface  ${\cal S}\subset {\cal E}^{2+1}$ at a point $P\in {\cal S}$ in our metric $h$ in the form \eqref{split.form}
relies on a choice of scale for a given null vector, we now introduce a normalization of this scale.  Recall that $h_{\varphi\varphi}=-H^2$.

\begin{definition}\label{Psi surf}
Consider a surface ${\cal S}\subset\overline{\Omega}\subset {\cal E}^{2+1}$,   where the Killing field $\tZ$ exists in  $\overline{\Omega}$,   and $\cal S$ is $\tZ$-invariant  and time-like.
We normalize the scale of the null tangent vectors to $\cal S$ by considering  null tangent vectors ${\widehat N}$ with
\[
h({\widehat N},\tZ)=-H.
\]
For such an ${\widehat N}$ we recall that $K_{{\widehat N}{\widehat N}}=h(\nabla_{{\widehat N}}\nu,{\widehat N})$ (where $\nu$ is the outward pointing unit normal to ${\cal S}$)
and  define:
\[
\Psi({\cal S},P)=K_{{\widehat N}{\widehat N}}[{\cal S}](P).
\]
When the point $P$ or the surface ${\cal S}$ is clear we can write $\Psi({\cal S})$ or
$\Psi(P)$.
\end{definition}

It will also be useful to introduce a measure  of pseudo-convexity (in fact, on $\Sigma$ we will call this type of convexity
p-convexity) of curves that lie on a Papapetrou surface,
using the \emph{lifts} of these curves to define $\tZ$-invariant $(1+1)$-surfaces.
We then define:

\begin{definition}
\label{Psi curve}
Consider a ${\cal C}^2$ curve $c\subset{\Omega}$, transverse to $\tZ$.  For any point
$P\in c$ we define:

\[
\Psi(c,P)=K_{{\widehat N}{\widehat N}}[{\rm Lift}_{\tZ}(c)](P).
\]
\end{definition}

\medskip

It is also useful to introduce a parameter  on both the curves $c$ and on their null
\emph{lifts} in ${\rm Lift}_{\tZ}(c)$.

\begin{definition}\label{param s to N c}
For the null direction with positive spatial projection along the oriented curve,
write \(\ell_g\) for the parameter with \(\widehat N(\ell_g)=1\), extended
constantly along \(\tZ\)-orbits. On the spatial curve this is arclength.
For the affine normalization of the null lift, the corresponding notation is
\[
 N=H^{-1}\widehat N,\qquad h(N,\tZ)=-1,\qquad
 N(s)=1,\qquad ds=H\,d\ell_g .
\]
Thus the signed curvature is \(\Psi=K(\widehat N,\widehat N)=H^2k\),
where \(k=K(N,N)\). In the conformal chart we use
\(d\ell_g=\sqrt{Xa}\,d\ell_E\), with \(\ell_E\) Euclidean arclength.

\end{definition}

Our goal is to commence with a Papapetrou surface $\Sigma_\Omega\subset{\cal E}^{2+1}$ which is p-convex,
with a lower-bound on its (suitably weighted) p-convexity at its smooth parts (i.e. ~on $\Psi(P), P\in c$) and to obtain an extension of $\Sigma_\Om$ beyond $c$ by a continuous expanding family of p-convex curves
$c_{z}$ (which lift to pseudo-convex $\tZ$-invariant surfaces ${\cal S}_{z}$)
covering a distance which is bounded below in terms of some parameters.  We
will also derive  uniform bounds on the pseudo-convexity $\Psi$
of the constructed curves $c_{z}$. This will allow us to iterate the procedure.

Our argument will make a distinction between a very thin collar neighborhood of $\partial{\cal E}^{2+1}$
and the rest of the ergoregion.
We commence with some calculations of the second fundamental form on some specially constructed surfaces in
a neighborhood of $\partial{\cal E}^{2+1}$.
We will also show that each connected component ${\cal E}^{2+1}_i$ of ${\cal E}^{2+1}$ must be simply connected in the Papapetrou surface. (I.e.  no ``holes'' can be present).

\subsection{The boundary $\partial {\cal E}^{2+1}$ of the ergoregion,  and anchored incomplete pseudo-convex surfaces.}

Commence with the physical $3+1$-dimensional picture.
We consider a small  collar neighborhood $\mathcal{X}\in (0,\delta)$ of $\{\mathcal{X}=0\}$; $\delta>0$ will be chosen suitable small further
down.  Recall that we have the Killing field $\Z$ existing on $({\cal E}^{3+1})^c$.
We choose  $\mathcal{Y}$ as a coordinate along $\{\mathcal{X}=0\}$ and extend it to a collar neighborhood of this surface as follows:
Refer to the physical picture. We will show that on $\partial {\cal E}^{3+1}$
 \[
d\mathcal{Y}\perp d\mathcal{X},\space{\rm and}\text{ }  |d\mathcal{X}|_g=|d\mathcal{Y}|_g.
 \]

\begin{lemma}\label{lem:ergosurface-identities}
Let $(\mathcal M,g)$ be an oriented four-dimensional Lorentzian vacuum
manifold, and let $T$ be a Killing field. Define
\[
\mathcal{X}=g(T,T),
\qquad
\nabla_a\mathcal{Y}=\epsilon_{abcd}T^b\nabla^cT^d
\]
locally. Then, on $\{\mathcal{X}=0\}$,
\[
g^{-1}(d\mathcal{X},d\mathcal{X})=g^{-1}(d\mathcal{Y},d\mathcal{Y}),\qquad
 g^{-1}(d\mathcal{X},d\mathcal{Y})=0.
\]
\end{lemma}

\begin{proof}
Set $F_{ab}=\nabla_aT_b$, which is antisymmetric by the Killing equation.
Writing
\[
(*F)_{ab}=\frac12\epsilon_{ab}{}^{cd}F_{cd},
\]
we have
\[
\nabla_a\mathcal{X}=2F_{ab}T^b,
\qquad
\nabla_a\mathcal{Y}=2(*F)_{ab}T^b.
\]
The four-dimensional Lorentzian algebraic identity
\[
F_{ac}F_b{}^c-(*F)_{ac}(*F)_b{}^c
=\frac12 g_{ab}F_{cd}F^{cd}
\]
therefore gives, upon contraction with $4T^aT^b$,
\[
g^{-1}(d\mathcal{X},d\mathcal{X})-g^{-1}(d\mathcal{Y},d\mathcal{Y})
=2\mathcal{X} F_{ab}F^{ab}.
\]
The right-hand side vanishes on $\{\mathcal{X}=0\}$.
\begingroup
Contracting $F_{ac}(*F)_b{}^c=\tfrac14 g_{ab}F_{cd}(*F)^{cd}$ with
$4T^aT^b$ gives $g^{-1}(d\mathcal{X},d\mathcal{Y})=\mathcal{X} F_{cd}(*F)^{cd}$,
which also vanishes on this set.\par
\endgroup
\end{proof}

We next show that the closure of each spatial ergosurface
component meets the horizon under the compactness hypothesis below.

 \begin{lemma}[Exclusion of detached regular ergosurface components]\label{lem:exterior-ergosurface}
Let $(\mathcal D,g)$ be a smooth, simply connected, four-dimensional
vacuum domain of outer communications, with complete stationary
Killing field $T$ and stationary splitting
\[
\mathcal D \simeq \mathbb R\times\Sigma_0,
\qquad T=\partial_t.
\]
Let $\pi:\mathcal D\to\Sigma_0$ denote the projection along the flow of $T$,  and set
\[
\mathcal{X}=g(T,T).
\]
\begingroup
Assume that
\[
 g^{-1}(d\mathcal{X},d\mathcal{X})\ne0
 \qquad\text{on }\{\mathcal{X}=0\}\cap\mathcal D .
\]
Then the restriction of the twist potential $\mathcal{Y}$ to the spatial
ergosurface $\{\mathcal{X}=0\}\cap\Sigma_0$ has no critical points.
Consequently, $\{\mathcal{X}=0\}\cap\mathcal D$ has no connected component
$S$ for which $\pi(S)$ is compact.\par
\endgroup

In particular, suppose that $\Sigma_0$ is the interior of a manifold
with boundary $\overline{\Sigma}_0$, whose boundary consists of
horizon cross-sections, and that $\{\mathcal{X}=0\}\cap\Sigma_0$ has compact
closure in $\overline{\Sigma}_0$. Then the closure of every connected
component of $\{\mathcal{X}=0\}\cap\Sigma_0$ meets
$\partial\overline{\Sigma}_0$.
\end{lemma}

\begin{proof}
Define the twist one-form
\[
\omega=*\bigl(T^\flat\wedge dT^\flat\bigr).
\]
The vacuum equations imply $d\omega=0$. Since $\mathcal D$ is
simply connected, there exists a smooth twist potential $\mathcal{Y}$ with
\[
d\mathcal{Y}=\omega.
\]
Moreover, $\omega(T)=0$, and hence $T(\mathcal{Y})=0$.

\begingroup
Let $S$ be any connected component of $\{\mathcal{X}=0\}\cap\mathcal D$.
By stationarity, $S=\mathbb R\times S_0$ with $S_0=S\cap\Sigma_0$.
Condition~\eqref{eq:exterior-ergosurface} implies $d\mathcal{X}\ne0$
there. Since $T(\mathcal{X})=0$ and $T$ is transverse to $\Sigma_0$,
$S_0$ is a smooth surface without boundary.

At a critical point $P$ of $\mathcal{Y}|_{S_0}$, the covector
$d\mathcal{Y}(P)$ annihilates both $T_PS_0$ and $T(P)$. Together these
span $\ker d\mathcal{X}(P)$, so $d\mathcal{Y}(P)=c\,d\mathcal{X}(P)$ for some
$c\in\mathbb R$. By Lemma~\ref{lem:ergosurface-identities}, writing
$Q=g^{-1}(d\mathcal{X},d\mathcal{X})(P)$, we obtain
\[
 Q=c^2Q,\qquad cQ=0 .
\]
Thus $Q=0$, contrary to \eqref{eq:exterior-ergosurface}.
It follows that $\mathcal{Y}|_{S_0}$ has no critical points. If
$\pi(S)=S_0$ were compact, $\mathcal{Y}|_{S_0}$ would attain a maximum,
a contradiction.\par
\endgroup

For the final assertion, a component of the spatial zero set whose
closure avoids $\partial\overline{\Sigma}_0$ would be compact in
$\Sigma_0$. Its stationary lift to the physical picture  would therefore be a component
of $\{\mathcal{X}=0\}\cap\mathcal D$ with compact projection, which has just
been excluded.
\end{proof}

\begingroup
Restrict attention to $\partial\mathcal E_i\cap\mathcal D$.
By Lemma~\ref{lem:exterior-ergosurface}, $\mathcal{Y}$ is a local
coordinate transverse to the symmetry orbits wherever $T,Z$ are
independent, since $T(\mathcal{Y})=Z(\mathcal{Y})=0$. We choose its sign
so that $\mathcal{Y}$ increases from left to right along $\{X=0\}$  in the projected picture.\par
\endgroup
\medskip

We next construct  a system of coordinates in ${\cal E}^{2+1}$ near $\partial {\cal E}^{2+1}$,
and outside the first region $\Omega_{\cal H}$ of extension (in particular we are
staying away from the vanishing points of $\Z$).
\medskip

{\bf Coordinates near $\partial {\cal E}_i^{3+1}\bigcap (\Om_{\cal H})^c$:} Having obtained $\Z$ in
$({\cal E}^{3+1})^c$, we derive that $\Z$ extends continuously to $\{\mathcal{X}=0\}$ by the Killing equation. We
can then use this to construct coordinates \emph{slightly inward} from $\{\mathcal{X}=0\}$ into the ergoregion
${\cal E}_i^{3+1}$ (and thus in ${\cal E}_i^{2+1}$ also).  The new cooridnates will be $\varphi, x,y$ The
construction is such that once we know that the Killing field $\Z$ extends into  some domain
$\Omega\subset{\cal E}_i^{3+1}$ with
 $\Omega_{\cal H}\subset \Omega$,  we automatically will have that $\partial_\varphi=\tZ$,
 and the surfaces $\varphi={\rm Const}$ will be Papapetrou surfaces.

\begingroup
On ${\cal E}^{3+1}_i\setminus \Omega_{\cal H}$,  condition~\eqref{eq:exterior-ergosurface}
and continuity give $g^{-1}(d\mathcal{X},d\mathcal{X})>0$ in a sufficiently
thin collar $0\le\mathcal{X}<\delta_1$ of the exterior ergosurface.

The vector field
\[
 V=\frac{\nabla\mathcal{X}}{g^{-1}(d\mathcal{X},d\mathcal{X})}
\]
satisfies $V(\mathcal{X})=1$. Extend the coordinate $\varphi$ from
$\mathcal{X}=0$ by keeping it constant along the integral curves of $V$.
On each level set of $\varphi$ choose isothermal coordinates $x,y$
with $\{x=0\}=\{\mathcal{X}=0\}$.\par
\endgroup

 We will restrict attention to $\varphi=0$. Once we have extended to a domain where $\partial_{\varphi}$ is proven to be Killing,
 we will know that
 everything we obtain at $\{\varphi=0\}$ (the Killing field $\tZ$,  and p-curves defined by this)
 will extend to all the other level sets of $\varphi$.  We let $Y_L, Y_R$ the coordinates of
 $\partial_{\cal H}\Omega\bigcap {\cal E}$.

We note that if we let $\{\varphi=0\}=\Sigma$ then
\[
h|_\Sigma
         =x\,a(x,y)(dx^2+dy^2)
\]
for a smooth positive function $a$.
In the collar calculations, \(X,Y\) denote the isothermal coordinates \(x,y\). We retain \(\mathcal{X}=g(T,T)\) and \(d\mathcal{Y}=\omega\) for the Ernst fields.

Let
\[
{\cal R}_{\delta_1}=\{\varphi=0,\ Y\in[Y_L,Y_R],\ X\in[0,\delta_1]\}.
\]
 We next consider the intersection $\partial \Omega_{\cal H}\bigcap {\cal R}_{\delta_1}$.  This is a smooth curve,  intersecting
 $\{X=0\}$ at two values $Y_L, Y_R$.  These curves for $X\in [0,\delta_1]$  can be expressed as: $c_{\rm Left}:=\{ Y-Y_L= M_LX+b_L(X,Y)\cdot X^2\}$
  and
 $c_{\rm Right}:=\{Y-Y_R=-M_RX+b_R(X,Y)X^2\}$.
 Here $M_L, M_R>0$ and the functions $b_L(X,Y), b_R(X,Y)$ are smooth.
   We recall that the curves are outward pseudo-convex,  because $\partial_{\rm out}\Omega_{\cal H}$ is pseudo-convex.
 For $c_{\rm Left}$ in the direction of increasing $Y$ the
 curves are pseudo-convex.  For $c_{\rm Right}$ in the direction of decreasing $Y$ it is pseudo-convex.
\medskip

We put down some special surfaces in the  collar neighborhood $\{X\le\delta_1\}$ of
$\partial {\cal E}^{2+1}=\{X=0\}$ and evaluate special components of their second fundamental
forms and the Ricci curvature on those.  These will be used in the foliation
by pseudo-convex surfaces that we will construct.

\subsubsection{Null extrinsic curvature on a timelike $\tZ$-invariant sheet near $\partial{\cal E}^{2+1}$ and its variations.}

We will consider a $\tZ$-invariant surface ${\cal S}$ in any $\overline{\Omega}\subset{\cal E}^{2+1}$
 where $\tZ$  is known to exist and evaluate
a component of its extrinsic curvature and of the Ricci curvature of $h$ near the boundary $\partial{\cal E}^{2+1}$. (In fact we allow ${\cal S}\subset \overline{\Omega}$).

\begin{lemma}\label{KNN Ric asymptotics}
For \(0<X\le\delta\le\delta_1\), let
\[
 h=-H(X,Y)^2\,d\varphi^2+q(X,Y)(dX^2+dY^2),\quad H>0,\quad q(X,Y)=Xa(X,Y)>0.
\]
Suppose \(a(X,Y)\) extends \(C^4\) to \(X=0\) and \(H\) is \(C^2\) for \(X>0\).
Let \(\mathcal S\) be the \(\varphi\)-invariant surface defined by
\begin{equation}\label{F expn}
 F(X,Y)=Y-MX-X^2b_0(X,Y)=0,\qquad M>0,
\end{equation}
where \(b_0\) is \(C^2\) up to the boundary near \((X,Y)=(0,0)\).
On $X>0$ take the spacelike $h$-unit normal \(\nu\) with positive \(Y\)-component and
use \(K(U,W)=h(\nabla^h_U\nu,W)\). Let \(N=d\gamma/ds\) be the velocity of an affinely
parametrized null geodesic of the \emph{induced metric on \(\mathcal S\)},
normalized by \(h(N,\partial_{\varphi})=-1\).

Suppose in addition that \(a_0=a(0,0)>0\) and \(H\) extends \(C^2\)
to \(X=0\) with \(H_0=H(0,0)>0\). As \(X\downarrow0\) along \(\mathcal S\),
\begin{align}
 K(N,N)&=-\frac{M}{2H_0^2\sqrt{a_0(1+M^2)}}X^{-3/2}
              +O(X^{-1/2}),\label{eq:Kasym}\\
 \Ric_h(N,N)&=\frac{1}{2H_0^2a_0}X^{-3}+O(X^{-2}),\label{eq:Rasym}\\
 K(N,N)^2+\Ric_h(N,N)
  &=\left(\frac{1}{2H_0^2a_0}+
       \frac{M^2}{4H_0^4a_0(1+M^2)}\right)X^{-3}+O(X^{-2}).
       \label{eq:sumasym}
\end{align}
If we choose an affine parameter corresponding to $N$, with \(s=0\) lying on $\{X=0\}$ we have:
\begin{equation}
 \lim_{s\to0}s^2\bigl(K(N,N)^2+\Ric_h(N,N)\bigr)
      =\frac{2(1+M^2)+M^2/H_0^2}{9}.
 \label{eq:slimit}
\end{equation}
\end{lemma}
{\bf Note:} Whenever this calculation is invoked,  the domain where $\tZ$ exists for us will be $F\le 0$.
In particular the metric $h$ only needs to take the form assumed by the lemma on the set
$-\delta'\le F\le 0$, $X\le\delta\le\delta_1$, for any .$\delta'>0$ that we wish.   This will also be true of all
subsequent Lemmas in this section.
\medskip

{\bf Note:} We note that the smallnesss of $\delta$ to obtain the uniform bound
$O(X^{-\dots})$ on the remainder terms of the above expansions is uniform, if we have unifomrm ${\cal C}^2$ bounds on the metric components and pointwise bounds on the graphing function $F$.

\begin{proof}
Let \(D,\ D^2,\ \Delta_0\) denote Euclidean gradient, Hessian, and Laplacian
in \((X,Y)\). Along \(F=0\) define
\[
 n=\frac{DF}{|DF|},\qquad \tau=\frac{(F_Y,-F_X)}{|DF|},\qquad
 \phi=\tfrac12\log q,\qquad \psi=\log H.
\]
With \(n(u)=n\cdot Du\), set
\begin{align}
 C&=\frac{D^2F(\tau,\tau)}{|DF|}+n(\phi-\psi),\label{eq:C}\\
 R&=-\Delta_0\phi+D^2\psi(n,n)+(n(\psi))^2
       +D\phi\cdot D\psi-2n(\phi)n(\psi).\label{eq:R}
\end{align}

For either null direction $N,\uN$  the second fundamental form compoents $K_{NN}, K_{\uN\uN}$  are
\begin{equation}
\boxed{\begin{gathered}
 K(N,N)=K(\uN,\uN)=\frac{C}{H^2\sqrt q},\qquad \Ric_h(N,N)=\frac R{H^2q},\\
 K(N,N)^2+\Ric_h(N,N)=\frac{R+C^2/H^2}{H^2q}.
\end{gathered}}
 \label{eq:exact}
\end{equation}

\emph{The normalized null vector field.}
Write \(g=q(dX^2+dY^2)\), \(\tZ=\partial_{\varphi}\), and
\(e=\tau/\sqrt q\). The pair \(e,\nu=n/\sqrt q\) is \(g\)-orthonormal.
Since \(h(\tZ,\tZ)=-H^2\) and \(e\) is tangent to the spatial section of
\(\mathcal S\), the two normalized null fields are
\begin{equation}
 N_\sigma=\frac{1}{H^2}\tZ+\sigma\frac{1}{H}e,\qquad \sigma\in\{+1,-1\}.
 \label{eq:N}
\end{equation}
Write \(N=N_+\) and \(\uN=N_-\). This normalization is affine for the induced metric.
On the Lorentzian surface \(\mathcal S\), \(\nabla^{\mathcal S}_N N\) is orthogonal to \(N\) and hence a multiple of \(N\). Differentiating
\(h(N,\tZ)=-1\) and using the Killing equation for \(\tZ\) on \(\mathcal S\)
shows that this multiple vanishes.

\medskip
\noindent\emph{The second fundamental form.}
For \(\varphi\)-independent spatial fields \(U,W\), the connection of
\(h=-H^2d\varphi^2+g\) satisfies
\[
 \nabla^h_U W=\nabla^g_U W,\qquad
 \nabla^h_U \tZ=\nabla^h_\tZ U=U(\psi)\tZ,\qquad
 \nabla^h_\tZ \tZ=H\grad_g H.
\]
It follows that \(K(\tZ,e)=0\) and \(K(\tZ,\tZ)=-H^2\nu(\psi)\).
On the spatial slice, the conformal connection formula for
\(g=e^{2\phi}(dX^2+dY^2)\) gives
\[
 K(e,e)=g(\nabla^g_{e}\nu,e)
       =q^{-1/2}\left(\frac{D^2F(\tau,\tau)}{|DF|}+n(\phi)\right).
\]
Here \((D_\tau n)\cdot\tau=D^2F(\tau,\tau)/|DF|\) since \(DF\cdot\tau=0\).
Substitution in
\(K(N,N)=H^{-4}K(\tZ,\tZ)+H^{-2}K(e,e)\) proves the first formula in
\eqref{eq:exact}. For the opposite convention
\(K(U,W)=h(\nabla^h_UW,\nu)\), the sign of this contraction reverses.

\medskip
\noindent\emph{The ambient Ricci curvature component $\Ric_h(N,N)$.}
The connection identities above give
\(\mathrm{Riem}^h(U,\tZ)\tZ=H\nabla^g_U\grad_g H\) and
\(\mathrm{Riem}^h(\tZ,U)W=-H^{-1}\Hess_g H(U,W)\tZ\).
Tracing, one obtains the  Ricci curvature components
\[
 \Ric_h(\tZ,\tZ)=H\Delta_gH,\quad \Ric_h(\tZ,U)=0,\quad
 \Ric_h(U,W)=\Ric_g(U,W)-H^{-1}\Hess_gH(U,W).
\]
Let \(K_g\) be the Gaussian curvature of \(g\). Since \(\Ric_g=K_g g\)
and \(e,\nu\) form a \(g\)-orthonormal basis, contraction with \eqref{eq:N}
yields
\begin{equation}
 \Ric_h(N,N)=\frac{1}{H^2}
      \left(K_g+\frac{\Hess_gH(\nu,\nu)}{H}\right).
 \label{eq:intrinsicRic}
\end{equation}
In fact, \(\Delta_gH-\Hess_gH(e,e)=\Hess_gH(\nu,\nu)\).
Now \(K_g=-q^{-1}\Delta_0\phi\), while the conformal connection and
\(H=e^\psi\) give
\[
 \frac{\Hess_gH(\nu,\nu)}{H}
 =\frac{1}{q}\left(D^2\psi(n,n)+(n(\psi))^2
       -2n(\phi)n(\psi)+D\phi\cdot D\psi\right).
\]
This proves the second identity in \eqref{eq:exact}. Squaring the first
and adding gives the third.

\medskip

\noindent\emph{Endpoint and affine parameter.}
Since \(F_Y(0,0)=1\), the implicit function theorem gives a \(C^2\)
graph \(Y=u(X)\) with \(u(0)=0\) and \(u'(X)=M+O(X)\). Hence
\[
 n^X=-\frac{M}{\sqrt{1+M^2}}+O(X),\qquad
 n(\phi)=\frac{n^X}{2X}+O(1),\qquad
 -\Delta_0\phi=\frac{1}{2X^2}-\tfrac12\Delta_0\log a .
\]
The additional endpoint assumptions bound \(D\psi,D^2\psi\),
\(D^2F/|DF|\), and the first two derivatives of \(\log a\). Equations
\eqref{eq:C}--\eqref{eq:R} thus give
\[
 C=-\frac{M}{2\sqrt{1+M^2}}\,X^{-1}+O(1),\qquad
 R=\frac{1}{2X^2}+O(X^{-1}).
\]
Along the graph \(a=a_0+O(X)\) and \(H=H_0+O(X)\). Substitution into
\eqref{eq:exact} proves \eqref{eq:Kasym}--\eqref{eq:sumasym}.

Finally, \(\tau^X=(1+u'(X)^2)^{-1/2}\), and \eqref{eq:N} gives the exact
relation
\[
 \left|\frac{ds}{dX}\right|
    =H\sqrt q\sqrt{1+u'(X)^2}.
\]
Integrating from \(X=0\) gives
\[
 |s|=\frac23H_0\sqrt{a_0(1+M^2)}\,X^{3/2}\bigl(1+O(X)\bigr).
\]
In particular,
\[
 |s|K(N,N)\longrightarrow-\frac{M}{3H_0},\qquad
 s^2\Ric_h(N,N)\longrightarrow\frac{2(1+M^2)}9 .
\]
Combining the two limits gives \eqref{eq:slimit}.
\end{proof}

We note that the leading order coefficient of $X^{-3/2}$ of $K(N,N)$ as $X<<1$
sees \emph{only}  the slope of the tangent line to the graph of
$u(X)$, and thus
 \emph{not}  the actual geodesic curvature of the  curve $Y=u(X)$,
 which is captured by a less singular power of $X$.
 This leading coefficient stems from the singular conformal factor
$X$ in the metric $h$.
It suggests that the prescription of the limit $X^{3/2}K(N,N)$ of a putative $\tZ$-invariant
surface ${\cal S}\subset\Omega$  \emph{at}  a point $P\in\partial{\cal E}^{2+1}$
is equivalent to prescribing the tangent line to ${\cal S}\bigcap \Sigma_\Omega$.

This is indeed the case, and will lead us to study the variation of the quantity
$\widetilde\Psi=X^{3/2}\Psi$
under a normal variation of the surface ${\cal S}$.  The study of the corresponding operator (a type of
Jacobi operator for this quantity) will then allow us to construct \emph{outward-extending} foliations
of a pseudo-convex surface starting from perturbations of the points on
$\partial {\cal E}^{2+1}\bigcap \Sigma_\Omega$.

Consider any $\tZ$-invariant surface ${\cal S}\subset \overline{\Omega}$, and let
$c={\cal S}\bigcap \overline{\Sigma_{\Omega}}$.
Consider the parameter $s$ on $c(s)$ normalized so that $h(N,\tZ)=-1$.  We
normalize $s$ to vanish on the boundary $X=0$, and $s_R$ where it ends on $X=0$ again.
We first introduce a weighed version $\widetilde\Psi$  of the pseudo-convexity coefficient $\Psi$

\paragraph{The weighted null curvature.}
We define
\[
\boxed{\qquad
\widetilde{\Psi}:=X^{3/2}\Psi=X^{3/2}H^2 k.
\qquad}
\]
Here
\[
h=-H^2\,d\varphi^2+Xa(X,Y)(dX^2+dY^2),
\]
and \(K(A,B)=h(\nabla_A\nu,B)\) is the second fundamental form
of the \(\varphi\)-invariant surface generated by \(c\), with respect
to its outward unit normal \(\nu\). On each varied surface we
normalize the null tangent \(N=d/ds\) by
\[
h(N,\partial_{\varphi})=-1,
\]
where \(s\) is the intrinsic affine parameter.

\paragraph{The linearized operator.}
For a normal variation of $c$  with velocity \(f\nu\), define on \(X>0\)
\begin{equation}\label{eq:weighted-null-jacobi}
\boxed{
\begin{aligned}
\widetilde{\mathcal O}_c[f]
&:=-\frac{1}{H^2X^{3/2}}\,\delta_{f\nu}\widetilde{\Psi}\\
&=\frac{d^2f}{ds^2}
 +\left(
     \operatorname{Ric}_h(N,N)+H^2k^2
     +2k\,\partial_\nu\log H
     -\frac32 k\,\frac{\nu(X)}{X}
   \right)f .
\end{aligned}}
\end{equation}
Thus \(\widetilde{\mathcal O}_c[f]=0\) means that, at corresponding
interior points of a smooth normal variation \(c_{z}\),
\[
\widetilde{\Psi}_{c_{z}}=\widetilde{\Psi}_{c_0}+O(z^2).
\]

We next define a suitable notion of Dirichlet data for the operator $\tilde{\cal O}_c$ at pints on $\{X=0\}$.
\paragraph{Dirichlet data at \(X=0\).}
Suppose \(c\) extends \(C^2\) to an endpoint \(P_e=(0,Y_e)\)
in the conformal coordinates and meets \(X=0\) transversely.
Orient its Euclidean unit tangent
\(\tau=(\tau^X,\tau^Y)\) so that
\[
n_0=(-\tau^Y,\tau^X),\qquad
\nu=\frac{n_0}{\sqrt{Xa}}.
\]
To move the endpoint along \(X=0\) with prescribed velocity
\(\dot Y_e\,\partial_Y\), impose the renormalized Dirichlet condition
\begin{equation}\label{eq:weighted-null-jacobi-dirichlet}
\boxed{\qquad
\lim_{s\to s_e}
\frac{f(s)}{\sqrt{X(s)\,a(X(s),Y(s))}}
=\tau^X(P_e)\,\dot Y_e .
\qquad}
\end{equation}
Indeed, \(f/\sqrt{Xa}\) is the Euclidean normal speed, and
\(n_0\cdot(\dot Y_e\,\partial_Y)=\tau^X(P_e)\dot Y_e\).

\begin{remark}[The left Dirichlet datum in affine coordinates]
Let \(s=0\) at the left endpoint \(P_L=(0,Y_L)\), with \(s\)
increasing into the curve and \(h(N,\partial_{\varphi})=-1\). Put
\[
w_L=\tau^X(P_L)>0,\qquad H_L=H(P_L),\qquad a_L=a(P_L),
\]
where \(\tau\) is the Euclidean unit tangent. Since
\(ds=H\sqrt{Xa}\,d\ell_E\), with \(\ell_E\) Euclidean arclength,
\[
s=\frac{2H_L\sqrt{a_L}}{3w_L}\,X^{3/2}+O(X^{5/2}).
\]
Thus the renormalized Dirichlet condition
\[
\lim_{s\downarrow0}\frac{f(s)}{\sqrt{X(s)a(c(s))}}
=w_L\dot Y_L
\]
is equivalently the prescription
\[
\boxed{\qquad
\lim_{s\downarrow0}\frac{f(s)}{s^{1/3}}=A_L,\qquad
A_L=w_L\dot Y_L\sqrt{a_L}
\left(\frac{3w_L}{2H_L\sqrt{a_L}}\right)^{1/3}.
\qquad}
\]
In particular, prescribing \(A_L\) prescribes the velocity
\(\dot Y_L\) of the left endpoint along \(X=0\).
\end{remark}

A second important point is that the equation $\tilde{\cal O}_c[f]=0$ admits a \emph{second, singular} branch of the solution
near $X=0$: Normalizing $s$ so that $s=0$ at $X=0$ the second branch would have a term $s^{2/3}$
after the leading order coefficient of $s^{1/3}$.  (This will be seen in the next Lemma we show).  This should be
seen as (singular) ``Neumann data''
for our degenerate second order ODE.

However wherever we \emph{can} impose initial data of solutions to this ODE, we will be setting the coefficient of the second
coefficient to zero.  As we will see, this will result in smooth solutions to the nonlinear problem of \emph{new} $\tZ$-invariant surfaces
{which preserve the cutoff curvature \(\Psi_\delta\) (defined below) along normal trajectories.}  The Jacobi fields near $P_L$ with this singular
 Neumann coefficient set to zero will be called regular.

For a regular Jacobi field, the Euclidean normal speed
\(f/\sqrt{Xa}\) is \(C^1\) up to \(P_L\), so it equals
\(w_L\dot Y_L+O(X)\). This gives the sharper expansion
\[
f(s)=A_Ls^{1/3}+O(s).
\]
The Dirichlet datum fixes \(A_L\); and  the imposition of regularity excludes the
second local mode of order \(s^{2/3}\), which would have corresponded to (singular)  ``Neumann data''.

Next we study the behaviour of solutions $f$ to $\tilde{\cal O}_c[f]=0$ on smooth curves that start with a left endpoint on $\{X=0\}$ but terminate
on $\{X=0\}$ on their right endpoint.  At that point the existence of the singular branch is unavoidable.

\subsubsection{Suitably weighted extrinsic curvatures and their Jacobi equations.}

We will be  interested in curves $c(s)$ that extend smoothly on their right endpoint back to $\{X=0\}$.
We next note that \emph{generically}, solutions to $\tilde{\cal O}_c[f]=0$ with the prescribed Dirichlet smooth data at the left endpoint will \emph{not} remain smooth until the right endpoint.
This is because of a certain non-smooth term that may appear in the right endpoint.:

\newcommand{\Ps}{\widetilde\Psi}
\newcommand{\Op}{\widetilde{\mathcal O}}

\begin{lemma}[Right-end expansion for left Dirichlet data]
\label{lem:right-end-jacobi-defect}
Let
\[
 h=-H^2\,d\varphi^2+Xa(dX^2+dY^2),\qquad m=\sqrt{Xa},
\]
where \(H,a>0\) are smooth up to \(X=0\).
Let \(c\) be an immersed arc, smooth in its interior and \(C^2\) up to
its two endpoints in the conformal coordinates. Assume that \(X>0\) in
the interior and that \(c\) meets \(X=0\) transversely at both ends.
Orient \(c\) from left to right. Write \(\ell_E\) for Euclidean arclength,
\(\tau=(w,\tau^Y)\) for its Euclidean unit tangent, and
\(n=(-\tau^Y,w)\) for its Euclidean unit normal. Thus \(w_L>0>w_R\).

On the \(\varphi\)-invariant surface generated by \(c\), take \(\nu=n/m\),
\(K(A,B)=h(\nabla_A\nu,B)\), and let \(N=d/ds\) be the intrinsic null
tangent with \(h(N,\partial_{\varphi})=-1\) and spatial projection directed
along \(\tau\). Then \(ds=Hm\,d\ell_E\).  Let $s\in [s_L, s_R]$ with $c(s_L), c(s_R)\in \{X=0\}$.
Set
\[
 \Ps=H^2X^{3/2}K(N,N),\qquad
 \Op_c[f]=-\frac{\delta_{f\nu}\Ps}{H^2X^{3/2}},\qquad
 r(s)=\int_{s_L}^{s}\frac{d\sigma}{m(\sigma)^2},\quad
 L=r(s_R),\quad U=\frac{f}{m}.
\]
On either endpoint graph \(Y=u(X)\), the vertical displacement at fixed
\(X\) is \(v=U/w\).

Prescribe the left endpoint displacement \(\dot y_L\), and select the
solution regular there. These conditions are
\[
 U(0)=w_L\dot y_L,\qquad U_r(0)=0.
\]
Equivalently, if the Dirichlet datum is written
\(A_L=\lim_{s\downarrow s_L} f(s)/(s-s_L)^{1/3}\), its value gives
\(U(0)=A_L\gamma_L^{1/3}/\sqrt{a_L}\), where
\(\gamma_L=2H_L\sqrt{a_L}/(3w_L)\); left regularity still gives \(U_r(0)=0\).
There is a unique such solution of \(\Op_c[f]=0\). On the right graph it
has the expansion
\begin{equation}\label{eq:right-graph-expansion}
 v(X)=v_R+d\sqrt X+O(X),\qquad
 v_X(X)=\frac{d}{2\sqrt X}+O(1),\qquad
 d=\frac{2H_R}{\sqrt{a_R}\,w_R^2}\,U_r(L).
\end{equation}
In particular, the right graph displacement extends \(C^1\) to \(X=0\)
if and only if \(d=0\). In the affine parameter, putting
\(\sigma=s_R-s\) and \(\gamma_R=2H_R\sqrt{a_R}/(3|w_R|)\), one has
\begin{equation}\label{eq:right-affine-expansion}
 f(s)=\sqrt{a_R}\,w_R\left(
    \frac{v_R}{\gamma_R^{1/3}}\,\sigma^{1/3}
   +\frac{d}{\gamma_R^{2/3}}\,\sigma^{2/3}\right)+O(\sigma).
\end{equation}
\end{lemma}
We shall refer to the coefficient $d$ as the
\emph{right-end defect} of the solution $f$.
We note that the RHS expansion holds for smooth solutions on a curve $c(s)$, $s\in [s_*, s_R]$,
$X(s)>0 \forall s\in [s_*, s_R)$ with initial data $f, f_s$ specified at $s=s_*$.

\begin{proof}
Let \(D=\log(\sqrt a/H)\), and let \(\kappa_E\) be defined by
\(\partial_{\ell_E}\tau=\kappa_E n\). The conformal curvature formula gives
\[
 \sqrt a\,\Ps=X(-\kappa_E+\partial_nD)+\tfrac12 n^X .
\]
The variation \(f\nu=Un\) has
\(\delta n=-U_{\ell_E}\tau\) and
\(\delta\kappa_E=U_{\ell_E\ell_E}+\kappa_E^2U\).
Differentiating the preceding identity and using
\(dr/d\ell_E=e^{-D}/\sqrt X\) gives
\begin{align}
 U_{rr}+QU&=0,\label{eq:right-regular-jacobi}\\
 Q&=\frac{a}{H^2}\left[
 X\bigl(\kappa_E^2-\nabla^2D(n,n)\bigr)
 +n^X(\kappa_E-\partial_n D)
 +\sqrt a\,\Ps\,\partial_n\log\sqrt a\right].
 \label{eq:right-regular-potential}
\end{align}
Here \(\nabla^2D\) is the Euclidean Hessian. Every term in \(Q\)
extends continuously to the endpoints. Equivalently, if the affine
equation is written \(f_{ss}+Vf=0\), then
\(Q=m^4(V+m_{ss}/m)\), since \(U_r=mf_s-m_sf\).

Near either end put \(x=\sqrt X\). Along the graph,
\[
 \frac{dr}{dx}=\frac{2H}{\sqrt a\,w}.
\]
This has a finite nonzero limit at each end, so \(L<\infty\).
Equation~\eqref{eq:right-regular-jacobi} is a regular initial-value
problem on \([0,L]\). As \(w\) is \(C^1\) in \(X\) with \(w_R\ne0\),
Taylor expansion of \(U(r(x))/w(x^2)\) at \(x=0\) gives
\eqref{eq:right-graph-expansion}. More explicitly, \(w_x=O(x)\)
and \(v_x=d+O(x)\). If \(d=0\), continuity of \(U_{rr}\) gives a
limit for \(U_r(r(x))/x\), hence for \(v_X\). The same calculation
at the left end identifies \(U_r(0)=0\) as the left regularity
condition. Finally,
\[
 \sigma=\int_0^X\frac{H\sqrt{a}\,\sqrt{\xi}}{|w|}\,d\xi
       =\gamma_R X^{3/2}(1+O(X)),
\]
with the coefficients evaluated along the right graph. Substitution in
\(f=\sqrt{Xa}\,w v\) yields \eqref{eq:right-affine-expansion}.
\end{proof}

{We now introduce a cutoff weight for the variation of \(H^2\Psi\).}

\begin{lemma}[First variation of the cutoff weighted null curvature]
\label{lem:cutoff-null-curvature-operator}
Let \(h=-H^2d\varphi^2+g\), where \(g=Xa(dX^2+dY^2)\) and \(H,a>0\)
are smooth on \(X>0\). Let \(S\) be the \(\varphi\)-invariant surface
generated by an oriented smooth curve \(c\) in the spatial slice.
Choose a spatial unit normal \(\nu\) and use
\(K(A,B)=h(\nabla_A\nu,B)\). On each varied surface let \(N=d/ds\)
be the intrinsic affine null tangent normalized by
\(h(N,\partial_{\varphi})=-1\), with spatial projection directed along \(c\).
Write \(k=K(N,N)\).

Fix any \(\delta>0\) and set
\[
 \gamma_\delta(X)=\min\{X^{3/2},\delta^{3/2}\},\qquad
 \Psi_\delta=\gamma_\delta(X)H^2\Psi=\gamma_\delta(X)H^4 k .
\]
For a \(\varphi\)-invariant normal variation \(f\nu\), define
\begin{equation}\label{eq:cutoff-first-variation-definition}
 \mathcal O'_c[f]:=-\frac{1}{\gamma_\delta(X)H^4}\,
                        \delta_{f\nu}\Psi_\delta .
\end{equation}
On \(X\ne\delta\) this operator is
\begin{equation}\label{eq:cutoff-first-variation-formula}
 \boxed{\displaystyle
 \mathcal O'_c[f]=\frac{d^2f}{ds^2}+
 \left(\Ric_h(N,N)+H^2 k^2
 -\mathbf 1_{\{0<X<\delta\}}\frac32 k\,\partial_\nu\log X\right)f .}
\end{equation}
Thus \(\mathcal O'_c[f]=0\) is the linearized equation for preserving
\(\Psi_\delta\). At a transverse crossing of \(X=\delta\) it is
understood with the transmission conditions \([f]=[df/ds]=0\).
\end{lemma}

\begin{proof}
Let \({\ell_g}\) be spatial \(g\)-arclength, \(e=\partial_{{\ell_g}}\), and
\(\kappa=g(\nabla^g_e\nu,e)\). Put \(q=\partial_\nu\log H\).
The normalization gives \(N=H^{-2}\partial_{\varphi}+H^{-1}e\),
\(ds=H\,d{\ell_g}\), and \(H^2 k=\kappa-q\). Under the variation \(f\nu\),
\[
 \delta\kappa=-f_{{\ell_g}{\ell_g}}-(K_g+\kappa^2)f,\qquad
 \delta q=f\,\nabla_g^2\log H(\nu,\nu)
              -f_{{\ell_g}}\,\partial_{{\ell_g}}\log H ,
\]
where \(K_g\) is the Gaussian curvature. Using
\(H^2 f_{ss}=f_{{\ell_g}{\ell_g}}-(\partial_{{\ell_g}}\log H)f_{{\ell_g}}\) and the static
identity \(H^2\Ric_h(N,N)=K_g+H^{-1}\nabla_g^2 H(\nu,\nu)\), we obtain
\[
 -H^{-4}\delta_{f\nu}(H^4 k)
 = f_{ss}+\left(\Ric_h(N,N)+\frac{(\kappa-q)^2}{H^2}\right)f
 = f_{ss}+\bigl(\Ric_h(N,N)+H^2 k^2\bigr)f .
\]
The remaining product-rule term in
\eqref{eq:cutoff-first-variation-definition} is
\(-k f\,\partial_\nu\log\gamma_\delta\). It equals
\(-\tfrac32 kf\,\partial_\nu\log X\) for \(X<\delta\) and vanishes
for \(X>\delta\). At the kink the pointwise two-sided variation can
fail to exist. Since the continuous cutoff is differentiated only
once, the coefficient has a jump with no Dirac mass. This gives the
stated transmission conditions.
\end{proof}

{For \(0<X<\delta\), we have \(\Psi_\delta=H^2\widetilde\Psi\), so
\[
 \mathcal O'_c[f]=\widetilde{\mathcal O}_c[f]-2k(\partial_\nu\log H)f .
\]
In \eqref{eq:right-regular-jacobi} this replaces \(Q\) by
\(Q-2m^4k\,\partial_\nu\log H
=Q-2a^{3/2}H^{-2}\widetilde\Psi\,\partial_n\log H\),
which is continuous up to \(X=0\). Thus the regular Dirichlet condition
and the endpoint expansions of Lemma~\ref{lem:right-end-jacobi-defect}
apply also to \(\mathcal O'_c\).
We next choose \(\delta\) to make its potential positive.}

Let \(h=-H^2d\varphi^2+Xa(dX^2+dY^2)\), with \(H,a>0\) smooth up to
\(X=0\). Let \(c\) be a \(C^2\) arc, smooth in its interior, with
interior in \(X>0\) and both endpoints on \(X=0\). Let \(\tau,n\)
be its Euclidean unit tangent and chosen unit normal. On the surface
generated by translation in \(\varphi\), put \(\nu=n/\sqrt{Xa}\) and
\(K(A,B)=h(\nabla_A\nu,B)\). Write \(k=K(N,N)\), where \(N=d/ds\)
is the intrinsic affine null tangent with \(h(N,\partial_{\varphi})=-1\) and
spatial projection directed along \(\tau\). Set
\[
 \gamma_\delta(X)=\min\{X^{3/2},\delta^{3/2}\},\qquad
 \mathcal O'_c[f]=-\frac{\delta_{f\nu}(\gamma_\delta H^4 k)}
                              {\gamma_\delta H^4}
                 = f_{ss}+V_\delta f.
\]
With this normalization the affine potential, on either side of the
cut, is
\begin{equation}\label{eq:cutoff-affine-potential}
 V_\delta=\Ric_h(N,N)+H^2k^2
 -\mathbf 1_{\{X<\delta\}}\tfrac32 k\,\partial_\nu\log X .
\end{equation}

\begin{lemma}[Explicit cutoff for positivity of the affine potential]
\label{lem:explicit-cutoff-affine-positivity}
Suppose \(c\) meets \(X=0\) at transverse angles
\(\omega_L,\omega_R\in(0,\pi/2]\), measured with the boundary line.
Choose \(\rho>0\) so that \(c\cap\{0<X\le\rho\}\) consists of two
endpoint graphs over \(X\). Define the signed profile
\[
 p=H^2\sqrt a\,X^{3/2}k=\sqrt a\,\widetilde\Psi,
 \qquad \widetilde\Psi=H^2X^{3/2}k .
\]
Write \(p_e(X)\) for its restriction to the graph at \(e=L,R\), and set
\[
 \eta=\frac{1-\max_{e=L,R}\cos\omega_e}{2},\qquad
 M=\max_{e=L,R}\sup_{0<X\le\rho}\frac{|p_e(X)-p_e(0)|}{X}.
\]
The isothermal coordinates \(X,Y\) need not coincide with the Ernst fields
\(\mathcal{X},\mathcal{Y}\). If \(X,Y\) satisfy the additional identity
\begin{equation}\label{eq:cutoff-reduced-ricci}
 \Ric_h(N,N)=\frac{(NX)^2+(NY)^2}{2X^2},
\end{equation}
then every $\delta$  satisfying
\begin{equation}\label{eq:cutoff-width}
 \boxed{\qquad 0<\delta\le\min\left\{\rho,\frac{\eta}{2M}\right\}\qquad}
\end{equation}
gives \(V_\delta>0\) on both sides of the cut. In the inner collar,
\[
 V_\delta\ge\frac{\eta(1+\eta)}{4H^2aX^3}.
\]
More generally, suppose
\[
 \left|H^2aX^3\Ric_h(N,N)-\tfrac12\right|\le C_R X
 \quad(0<X\le\rho).
\]
If one also takes \(\delta\le\eta(1+\eta)/(8C_R)\), then
\(V_\delta\ge\eta(1+\eta)/(8H^2aX^3)\) in the inner collar.
\end{lemma}

\begin{proof}
Set \(m=\sqrt{Xa}\), \(D=\log(\sqrt a/H)\). Define the signed
Euclidean curvature by \(\partial_{\ell_E}\tau=\kappa_E n\), with \(\ell_E\)
Euclidean arclength. The conformal curvature formula in the spatial
metric gives \(K(\tau/m,\tau/m)=m^{-1}(-\kappa_E+\partial_n\log m)\).
Since \(N=H^{-2}\partial_{\varphi}+H^{-1}\tau/m\), the \(\varphi\) term in
\(H^2k\) contributes \(-\partial_\nu\log H\). Consequently
\begin{equation}\label{eq:cutoff-profile-trace}
 p=\tfrac12 n^X+X(\partial_nD-\kappa_E),\qquad
 |p_e(0)|=\tfrac12\cos\omega_e .
\end{equation}
In particular \(\max_e|p_e(0)|=\tfrac12-\eta\).
Condition~\eqref{eq:cutoff-width} implies
\(|p|\le\tfrac12-\eta+M\delta\le(1-\eta)/2\) on the inner collar.

Put \(\mathcal R=H^2aX^3\Ric_h(N,N)\). Since
\(\partial_\nu\log X=n^X/(X\sqrt{Xa})\), equation
\eqref{eq:cutoff-affine-potential} gives the exact identity
\[
 H^2aX^3 V_\delta=\mathcal R+p^2-\tfrac32p\,n^X
 \qquad(0<X<\delta).
\]
Under~\eqref{eq:cutoff-reduced-ricci}, the spatial projection of \(N\)
has squared Euclidean length \(1/(H^2Xa)\), so \(\mathcal R=1/2\).
Using \(|n^X|\le1\) now gives
\[
 H^2aX^3 V_\delta\ge
 \bigl(\tfrac12-|p|\bigr)(1-|p|)
 \ge \frac{\eta(1+\eta)}4 .
\]
Under the more general Ricci bound one subtracts at most \(C_R\delta\),
which leaves half this margin. For \(X>\delta\) the last term in
\eqref{eq:cutoff-affine-potential} vanishes; in the exact reduced case
\(\Ric_h(N,N)=1/(2H^2aX^3)>0\) there as well.
\end{proof}

{\bf Note:} In all results in this subsection we used $\delta>0$ small enough. It is straightforward to notice
that the $\delta$ can be bounded below once we have ${\cal C}^2$ bounds on the metric components for
$h$ and the graph function $F$.  Thsi will also be true for all lower order terms $O(\delta^{\dots})$--we get upper bounds on those terms and lower bounds on the $\delta$ needed when we have ${\cal C}^2$ bounds on the metric components and on the graph function $F$.  The apriori bounds on the metric components will hold throughout in view of the apriori regularity assumption on the space-time metric.  The apriori ${\cal C}^2$ bounds on the graphing function will be true by virtue of the construction of the extensions of the curves $c$ that we will define.

\subsection{The extensions of  smooth pseudo-convex surfaces.}

We now present the construction of a continuous family of pseudo-convex extensions of the original
pseudo-convex surface, ${\cal S}=\partial\Omega$ in the case where
the former is one smooth ${\cal C}^2$ starting from one cut of $\partial{\cal E}^{2+1}$ (on the ``left'',
when thinking of the curve $c={\cal S}\bigcap \overline{\Sigma_\Omega}$) and extending to another one
(on the ``right'').
The extension will be in the \emph{outward} direction from $\Omega$.
This is the setting of the original surface $\partial\Omega_{\cal H}$ that we commence with.
This construction will be re-invoked locally in the setting of an initial curve that is only piecewise
${\cal C}^2 $,  with the local ${\cal C}^2$ segments joining at angles $\pi$.

As we have seen in Proposition \ref{local extn prop},  wherever such an extension is shown to exist, one
has a continuous
 extension of the Killing field $\tZ$ from inside $\overline{\Omega}$ along the leaves of this foliation.
 This also implies that the Papapetrou surface $\Sigma_\Omega$ extends outwards into
 the newly covered domain $\Omega'$, as a Papapetrou surface.  As we have seen,
 pseudo-convexity of a $\tZ$-invariant surface ${\cal S}\subset\Omega$
 corresponds to p-convexity of the curve $c={\cal S}\bigcap \Sigma_\Omega$.

Before stating our construction of new curves penetrating outward from $c(s)$ (in correspondence
with new surfaces penetrating outward from ${\cal S}$)
it will be useful to construct a
``candidate  extension''  $\tZ^{\rm cand}$ of $\tZ$ outward from $c$. \emph{Eventually},  after we have
constructed our continuous outward-expanding family of pseudo-convex surfaces  ${\cal S}_z$,  which
are invariant under the flow of $\tZ^{\rm cand}$,  we derive from Proposition \ref{extension prop} that
  $\tZ^{\rm cand}$ is in fact a Killing field, and all the curves that have been constructed from $c(s)$ can
  be $2\pi$-flowed  by $\tZ^{\rm cand}=\tZ$ to  produce  pseudo-convex surfaces.
\newcommand{\pr}{\partial}

The candidate $\tZ^{\rm cand}$ is extended along the curves $\pr_x$ (where $\pr_x$ is the geodesic
vector field emanating outward from ${\cal S}={\rm FLow}_\tZ[c]$),
 by requiring it to be a Jacobi field along $\pr_x$,
agreeing with $\tZ,\nabla_{\pr_x}\tZ$ on $c_i$.  By abuse of notation, we denote this extension
$\tZ^{\rm cand}$ by $\tZ$,
even though we do not yet know it is a Killing field. We do this by virtue of the silent invocation of
Proposition \ref{extension prop} across every localyl constructed 1-parameter family of pseudo-convex
surfaces.

We consider the two solutions of \(\mathcal O'_c[f]=0\)
regular at the left and right endpoints, respectively, with the
renormalized Dirichlet data of \eqref{eq:weighted-null-jacobi-dirichlet}.
We use the endpoint normalization of Lemma~\ref{lem:right-end-jacobi-defect}.

\begin{remark}[Dirichlet coefficients for unit endpoint speed]\label{Dir-val-lin}
Let \(w_e=\tau^X(s_e)\), \(a_e=a(c(s_e))\), and \(H_e=H(c(s_e))\)
for \(e=L,R\). Define
\[
A_L=\lim_{s\downarrow s_L}\frac{f(s)}{(s-s_L)^{1/3}},
\qquad
A_R=\lim_{s\uparrow s_R}\frac{f(s)}{(s_R-s)^{1/3}}.
\]
The coefficient giving endpoint velocity \(+\partial_Y\) at \(s_e\) is
\begin{equation}\label{unit-speed-req}
\boxed{\displaystyle
A_e^{(+Y)}=w_e\left(\frac{3a_e|w_e|}{2H_e}\right)^{1/3}.}
\end{equation}
More generally, the signed endpoint speed is
\(\dot Y_e=A_e/A_e^{(+Y)}\).
\end{remark}

 \begin{remark}[Value of the regular left solution at \(X=\delta\)]\label{Dir-val-delta}
Let \(s_\delta\) be the value of the affine parameters at which the left branch
meets \(X=\delta\), and let
\[
A_L=\lim_{s\downarrow s_L}\frac{f_L(s)}{(s-s_L)^{1/3}}.
\]
Writing \(w_L=\tau^X(s_L)>0\) and evaluating \(H_L,a_L\) at the
left endpoint, the regular left solution satisfies
\[
f_L(s_\delta)
=A_L\left(\frac{2H_L\sqrt{a_L}}{3w_L}\right)^{1/3}
 \sqrt{\delta}+O(\delta^{3/2})
\qquad(\delta\downarrow0).
\]
In particular, if the left endpoint moves with velocity \(+\partial_Y\),
then \(w_L=\sin\omega_L\) and
\[
\boxed{\displaystyle
f_L(s_\delta)=\sin\omega_L\,\sqrt{a_L\delta}
              +O(\delta^{3/2}).}
\]
Indeed, left regularity gives \(U_r(0)=0\) for \(U=f_L/\sqrt{Xa}\).
Since \(U_{rr}\) is bounded and \(r(s_\delta)=O(\sqrt{\delta})\),
one has \(U(r(s_\delta))=U(0)+O(\delta)\).
\end{remark}

Denote these solutions by \(f_L,f_R\), taking
\(\dot Y_L=1\) and \(\dot Y_R=-1\). Thus \(A_L=A_L^{(+Y)}\)
and \(A_R=-A_R^{(+Y)}\) in \eqref{unit-speed-req}.
We then let $\alpha(c,\delta) =\min_{e\in\{L,R\}}\{\sin\omega_e\,\sqrt{a_e\delta}\}$.
When we have uniform bounds on $a, \delta$ and $\omega_L,\omega_R$ we will just write $\alpha>0$.

\begingroup
Write \(J=\{s:X(c(s))\ge\delta\}\), an interval between the two
endpoint collars. By Remark~\ref{Dir-val-delta} and its right-hand
analogue, \(f_e\) vanishes at its own endpoint, is positive inside
its collar and exceeds \(\alpha/2\) at its first intersection with
\(X=\delta\), for \(\delta\) sufficiently small.
Let \(J_L,J_R\) be the maximal subintervals of \(J\) issuing from
its left and right ends, respectively, on which the corresponding
\(f_e\ge\alpha/2\).
\par\endgroup
\medskip

We distinguish three cases:

1. We could have  $f_L(s)\ge 0$ and $f_R(s)\ge 0$ for all $s\in[s_L, s_R]$.

\begingroup
2. If case 1 fails and \(J_L\cap J_R\ne\emptyset\), choose
\(s_*\in J_L\cap J_R\) with \(X(c(s_*))>\delta\).
Scale the solution with the smaller value at \(s_*\) up to
the larger one, rescaling its endpoint speed accordingly.
Then \(f_L(s_*)=f_R(s_*)\).
Thus \(f_L\ge\alpha/2\) on \([s_L,s_*]\cap J\) and
\(f_R\ge\alpha/2\) on \([s_*,s_R]\cap J\).

3. If cases 1 and 2 fail, put \(A=\max J_L\), \(B=\min J_R\).
Then \(A<B\),
\(f_L\ge\alpha/2\) on \([s_L,A]\cap J\) and \(f_R\ge\alpha/2\)
on \([B,s_R]\cap J\). At the first inward crossings of \(\alpha/2\),
strict concavity while positive gives \(f'_L(A)<0<f'_R(B)\).
\par\endgroup

\subsubsection{The constructions in scenarios 2 and 3.}
We will consider scenario 2 and 3 first. Scenario 1 will require more work and we proceed with it later.

\begingroup
In scenario 2 we construct the two $z$-parametrized  families \(c_e^z\), \(e=L,R\) of curves,
from their respective ends up to a short overlap close to  \(s_*\).
These are constructed out of the functions $f_e(s), e=L,R$, whcih stand for the \emph{linearizations} of the families $c^z_e$ in the parameter $z$.

Use the endpoint graphs \(Y=u_e(X,z)\) of
Lemma~\ref{lem:normal-preservation-endpoint-collar}, reversing the
\(Y\)-direction at the right end and scaling \(z\) by the chosen
endpoint speed in absolute value. At \(z=0\) the vertical velocity
is \(f_e/(w\sqrt{Xa})\). On compact interior subarcs use the original
affine label \(s\) and signed Euclidean normal distance \(t\).
With \(m=\sqrt{Xa}\) along \(c\), we have
\begin{equation}\label{Psi match}
 c_e^z=\{t=f_e^z(s)\},\qquad
 f_e^z=zU_e+o(z)\quad\text{in }C^1,\qquad U_e=\frac{f_e}{m}.
\end{equation}
Indeed, continue the collar graphs by the prescribed
\(\Psi_\delta\)-curvature equation with their position and tangent
as initial data. Use the transported labels on the collar, extending
them smoothly to the reference projection labels away from the collar.
On the overlap the two labellings agree to first order
at \(z=0\), since the initial variation at fixed projection is normal. Differentiating the regular
graph equation on either side of the transverse cut and matching
position and tangent at the moving cut gives
\(\mathcal O'_c[m\,\partial_z f_e^z|_{z=0}]=0\) by
Lemma~\ref{lem:cutoff-null-curvature-operator}. This proves
\eqref{Psi match} by uniqueness, since \(\nu=n/m\).

The Wronskian \(\mathcal W(f_L,f_R)=f_L f_R'-f_L'f_R\) is constant and positive.
Indeed, since case 1 fails, either \(f_L\) has a first zero to
the right of \(s_*\) or \(f_R\) has a last zero to its left.
Evaluating \(\mathcal W(f_L,f_R)\) at that zero gives the sign. Hence
\[
 (U_R-U_L)'(s_*)=\frac{\mathcal W(f_L,f_R)}{m(s_*)f_L(s_*)}>0.
\]
By \eqref{Psi match}, \((f_R^z-f_L^z)/z\) has a simple zero near
\(s_*\) for all small \(z>0\). The intersection \(Q(z)\) lies in
\(\{X>\delta\}\) and the outward angle is \(<\pi\).
\par\endgroup
The new
 curve formed by $c_L^z$ to the left of $Q(z)$ and by $c_R^z$ to the right of $Q(z)$ will be denoted by  $\tilde{c}^z(s)$.
 By construction, at all smooth points its
 $\widetilde\Psi$-curvature
 is uniformly negative and bounded uniformly above in absolute value.

On the reference intervals up to \(s_*\), where \(X\ge\delta\),
\(U_e\ge\alpha/(2\sup_c m)\). In the endpoint collars
\(U_e=w_e\dot Y_e+O(X)\), with \(w_e\dot Y_e>0\).
{On each compact interior subarc, \eqref{Psi match} and continuity
at the join therefore give an outward displacement of at least \(c_*z\)
in the Euclidean normal coordinate, for some \(c_*>0\) and small \(z>0\).}
Thus $\tZ$ has been extended to the new domain $\Omega'=\bigcup_{z\in [0,\zeta]}{\rm Flow}_{\tZ} \tilde{c}^z$.
This completes our extension procedure in scenario 2.
\medskip

Scenario 3 is an extension of this construction.  Recall now the operator ${\cal O}_c$ from above.
Use the same endpoint construction up to \(A\) and \(B\),
respectively. It remains to cover the middle interval
\([A,B]\subset J\) using \(\mathcal O_c\).

We will then consider solutions to ${\cal O}_c[f]=0$ on suitable subintervals $[s_l, s_r]$ that we will
define momentarily.  Recall that there are a universal upper and  lower bounds on the potentials $V$ of the
operators ${\cal O}_c$.  This means that there is a number $\sigma>0$ so that
if we consider the solution $f$ to ${\cal O}_c[f]=0$ with $f(s_*)=\alpha, f'(s_*)=0$ at the midpoint
$s_*=\frac{s_l+s_r}{2}$,  then $f'(s_r)<0$ and $f'(s_l)>0$ and moreover $f(s)\ge \alpha/2$ throughout
$[s_l, s_r]$ whenever $s_r-s_l\le\sigma$.  We call these conditions the ``midpoint conditions''.
We will then divide the interval $[A,B]$ (or a slight enlargement of it) into subintervals of length
 $\sigma>0$,--denote these by $[s_1,s_2],\dots,[s_{{n_{\rm c}}-2},s_{{n_{\rm c}}-1}]$ and the corresponding segments in $c$
  by $c_2, \dots, c_{{n_{\rm c}}-1}$.
Then  we consider the solutions   $f_i$ to ${\cal O}_{c_i}[f_i]=0$ with the midpoint conditions.

Out of each of these solutions to the linearized operator ${\cal O}_{c_i}$ we will construct a genuine
family of curves $c^z_i(s)$,  parametrized by a parameter $z\in [0,\zeta]$ with $c^0_i=c_i$.
{Adjacent curves meet at their endpoints for nearby values of \(z\) and \(z'\), so}

\[
c^z_i(s_i)=c^{z'}_{i+1}(s_i)
\]
for all $i$. Thus we can commence with $c_2$ and for all $z_2\in [0,\alpha]$
 construct the entire finite sequence of new curves
 \[
 C^z=\bigcup_{j=2}^{{n_{\rm c}}-1} c_j^{z_j}
 \]
where $z_3,\dots,z_{{n_{\rm c}}-1}$ are chosen precisely so that each $c^{z_j}_j$ joins up at its left
 endpoint with $c^{z_{j-1}}_{j-1}$.  By virtue of the signs of $f'_i$ at the left and right endpoints,
 it follows that the angles of intersection are $<\pi$ in the outward direction (the direction containing
 $\partial_t$).

 These curves will also join up with the curves $c^z_L, c^z_R$, for suitable values $z_L, z_R$.
This follows by inspection from the above constructed  functions $f_L(s), f_R(s)$ which are decreasing/increasing
at the points $A=s_1$ and $B=s_{{n_{\rm c}}-1}$. Thus we also derive that the angles of intersection
 of $c^{z_L}_L$ with $c_2$ and of  $c^{z_R}_R$ with $c_{{n_{\rm c}}-1}$ are also $<\pi$ in the outward direction.

We have thus obtained that for all $z\in [0,\zeta]$ we have obtained a piece-wise smooth curve

\[
\tilde{C}^z= c^{z_L}_L\bigcup C^z\bigcup c^{z_R}_R.
\]

This family of curves is clearly continuous in $z$.  Moreover the union
\[
\bigcup_{z\in [0,\zeta]} \tilde{C}^z
\]
{covers an outward strip of uniform positive width away from \(X=0\).}
\medskip

{Thus in scenarios 2 and 3 we can extend \(\tZ\) across a continuous
foliation by p-convex curves.}  But these curves across which we extend will not be ${\cal C}^2$ smooth,
  but can rather belong to the more general class of piecewise ${\cal C}^2$ curves
  joined at favourable angles.  In order to iterate this procedure we must consider extensions across such initial curves.
 This will be taken up in section \ref{sec: non smooth extn}.  Prior to doing this, we must still treat scenario 1.
This requires some additional work, due to the singular nature of solutions to the
operator ${\cal O}'_c[f(s)]=0$ as $s$ approaches the \emph{right} endpoint $s_R$.

\subsubsection{Construction of extensions in scenario 1.}

We start with a Corollary of Lemma~\ref{lem:right-end-jacobi-defect}:

\begin{corollary}[Sign of the right-end defect]
\label{cor:negative-right-end-defect}
Under the hypotheses of the preceding lemmas, assume that
\(0<\omega_R<\pi/2\). Then, for \(\delta>0\) sufficiently
small, every solution of
\[
\mathcal O'_c[f]=f_{ss}+V_\delta f=0
\]
which remains positive throughout a fixed neighborhood of
the right endpoint satisfies
\[
\boxed{d<0.}
\]
\end{corollary}

\begin{proof}
Put \(t=s_R-s\), \(F(t)=f(s_R-t)\), and let \(t_\delta\)
correspond to the right intersection with \(X=\delta\).
By the previously established asymptotics, on
\(t_\delta<t<t_0\) we have
\[
t^2V_\delta
=\frac29+\frac13\cot^2\omega_R+O(t^{2/3}).
\]
Thus, for some \(\beta\in(1/3,1/2)\) and sufficiently small
fixed \(t_0>0\),
\[
V_\delta\ge\frac{\beta(1-\beta)}{t^2}.
\]
Setting
\[
\phi(t)=t^\beta
\left(1-(t/t_0)^{1-2\beta}\right),
\]
we obtain
\[
(\phi F'-\phi'F)'
=\left(\frac{\beta(1-\beta)}{t^2}-V_\delta\right)
\phi F\le0.
\]
Since \(\phi(t_0)=0\) and \(\phi'(t_0)<0\), it follows that
\[
\frac{t_\delta F'(t_\delta)}{F(t_\delta)}
\ge\frac{t_\delta\phi'(t_\delta)}{\phi(t_\delta)}
=\beta-o(1).
\]

Let \(g_R\) be the regular right solution {of \(\mathcal O'_c[g_R]=0\)} with zero defect,
normalized by \(g_R/\sqrt{Xa}\longrightarrow1\).
By the right-end expansion,
\[
\frac{t_\delta g_R'(t_\delta)}{g_R(t_\delta)}
=\frac13+O(\delta).
\]
Since \(\beta>1/3\), the Wronskian \(g_RF'-g_R'F\) is strictly
positive at \(t=t_\delta\) for sufficiently small \(\delta\).
By its constancy and the right-end expansion, we conclude that
\[
0<\lim_{t\downarrow0}(g_RF'-g_R'F)
=-\frac{\sqrt{a_R}\,w_R^2}{2H_R}\,d,
\]
which proves the claim.
\end{proof}

We note that we can also consider the right solution $f_R(s)$ with data normalized at the right endpoint.
We can assume this solution also is positive for the entire interval $s\in [s_L, s_R]$; had this not been the case
we can reduce ourselves to the setting of scenario 2, by just choosing the Dirichlet data on the right endpoint
to satisfy
\[
\boxed{\lim_{s\to s_R^-}\frac{f_R(s)}{f_L(s)}>1.}
\]

This suggests that \emph{exclusively} in the case where the solutions $f_e$ to ${\cal O}'_c[f_e]=0$
with the prescribed smooth data at the left endpoint and at the right endpoint
 remain positive  for all $s$, we will need to modify this construction.
We will first put down a Lemma that seeks \emph{at the linearized level}
to perturb $\Psi_\delta$, so as to obtain a solution to an equation
$\mathcal O'_c[f]=\lambda b$,  whose solution $f$ \emph{does} remain smooth until the right endpoint.
This will be accomplished through a suitable choice of the RHS term.
Crucially,  the RHS term's sign that is needed to do this will \emph{enhance}
the pseudo-convexity of the (linearized) new curves that the solution $f$ defines.

\begin{lemma}[Interior correction of the right-end defect]
\label{lem:interior-correction}
Let
\[
 \mathcal O'_c[f]
 =f_{ss}+V_\delta f
 =-\frac{\Psi_\delta'[f]}{\gamma_\delta H^4},
 \qquad
 \gamma_\delta=\min\{X^{3/2},\delta^{3/2}\}.
\]
Let $f_L,g_R$ be solutions of $\mathcal O'_c[f]=0$
with positive regular Dirichlet data at the left and right
endpoints, respectively. Normalize $g_R$ by
\[
 \lim_{s\to s_R}\frac{g_R}{\sqrt{Xa}}=1.
\]
Assume that $\delta>0$ is chosen so that
\[
 f_L,g_R>0\quad\text{on }(s_L,s_R),
 \qquad d_L<0,
\]
where $d_L$ is the right-end coefficient of $f_L$.

Let $J\subset(s_L,s_R)$ be any open interval on which
$X\geq\delta$, and choose any nonzero
$b\in C_c^\infty(J)$, $b\geq0$.

Then there exists a unique $\lambda>0$ such that
the solution of
\[
 \mathcal O'_c[f]=\lambda b
\]
with the same left-end data as $f_L$ has vanishing
right-end coefficient $d=0$.

Moreover, $f\geq f_L>0$ throughout $(s_L,s_R)$ and
\[
 \boxed{
 \lambda=
 -\frac{\sqrt{a_R}\,w_R^2}{2H_R}
 \frac{d_L}{\displaystyle\int_J g_R b\,ds}>0.
 }
\]
Consequently, the linearized weighted curvature satisfies
\[
 \boxed{
 \Psi_\delta'[f]=-\lambda\delta^{3/2}H^4b\leq0,
 }
\]
with strict inequality wherever $b>0$ and equality
outside the support of $b$.
\end{lemma}

\begin{proof}
Set
\[
 I=\int_J g_R b\,ds>0,
 \qquad
 {\cal W}=f_L(g_R)_s-g_R(f_L)_s.
\]
The Wronskian is constant, and the right-end expansions give
\[
 {\cal W}=-\frac{\sqrt{a_R}\,w_R^2}{2H_R}d_L>0.
\]
Define
\[
 f(s)=\frac{1}{I}\left[
 f_L(s)\int_s^{s_R}g_R(t)b(t)\,dt
 +
 g_R(s)\int_{s_L}^s f_L(t)b(t)\,dt
 \right].
\]
Before the support of $b$ one has $f=f_L$, while
after its support one has
\[
 f=\frac{\int_J f_L b\,ds}{\int_J g_R b\,ds}\,g_R.
\]
Thus $f$ has the prescribed left-end data and is
regular at the right endpoint, whence $d=0$.

Direct differentiation gives
\[
 \mathcal O'_c[f]=\frac{{\cal W}}{I}b,
\]
proving the asserted formula for $\lambda$.
Uniqueness follows by integrating
\[
 \frac{d}{ds}\bigl(f(g_R)_s-g_R f_s\bigr)
 =-\lambda g_R b
\]
over $(s_L,s_R)$.

Furthermore,
\[
 \frac{d}{ds}\left(
 f_L^2\frac{d}{ds}\frac{f}{f_L}
 \right)=\lambda f_L b\geq0.
\]
Since $f/f_L=1$ before the support of $b$, it follows
that $f\geq f_L>0$ throughout the interval.

Finally, since $\gamma_\delta=\delta^{3/2}$ on
the support of $b$, the defining variation formula yields
\[
 \Psi_\delta'[f]=-\lambda\delta^{3/2}H^4b\leq0,
\]
as claimed.
\end{proof}

This construction allows us to start from a smooth curve
$c\subset{\cal S}\bigcap \overline{\Sigma_\Om}$ and to construct a continuous family of pseudo-convex
surfaces ${\cal S}^z, z\in [0,\epsilon]$
(across which $\tZ$ continuously extends, remaining tangential to each leaf), so that these surfaces
push \emph{outwards} from the initial curve  $c$ by a definite amount away from \(X=0\), and retain the smooth intersection with the boundary $\{X=0\}$ forming acute angles there.
 We perform this next:

\begin{corollary}[Nonlinear correction and tangential relabeling]
\label{cor:nonlinear-interior-correction}
Under the hypotheses of Lemma~\ref{lem:interior-correction},
let $c_{z}$ be the corresponding nonlinear family with initial
normal variation $f\nu$. Transport the affine parameter $s$
of $c_0$ to $c_{z}$ by flowing it along $\pr_{z}$ and put
\[
 P_\delta(s)=\Psi_\delta[c_0](s),\qquad
 B(s)=\delta^{3/2}H(c_0(s))^4b(s).
\]
Then
\[
 \Psi_\delta[c_{z}](s)=P_\delta(s)-\lambda_{\rm c}(z)B(s),
 \qquad \lambda_{\rm c}(0)=0,\quad \lambda_{\rm c}'(0)=\lambda>0.
\]
Consequently, for all sufficiently small $z>0$, the weighted
curvature is preserved outside $\operatorname{supp}b$
and strictly decreased wherever $b>0$.

If, moreover, $P_\delta$ is smooth and $P_\delta'\ne0$
on an open interval $I$ containing $\operatorname{supp}b$,
then, after a tangential reparametrization supported in $I$,
\[
 \boxed{\Psi_\delta[\widehat c_{z}](s)=P_\delta(s)}
\]
throughout the physical label interval.

Under the acute-angle assumptions, this interval shrinks
at both endpoints as $z$ increases from zero.
\end{corollary}

\begin{proof}
The first assertion follows from a simple approximation of non-linear ODEs by their linearizations,  as performed below in \ref{xtend one seg},
 and Lemma~\ref{lem:interior-correction}.

For the second, define
\[
 \phi_{z}=(P_\delta|_I)^{-1}
 \circ(P_\delta-\lambda_{\rm c}(z)B)
\]
on $I$ and extend it by the identity elsewhere.
For small $z$ this is an increasing diffeomorphism,
equal to the identity near $\partial I$.
Setting $\widehat c_{z}=c_{z}\circ\phi_{z}^{-1}$ gives
the prescribed curvature identity and preserves the
initial normal variation.

Finally, let $\ell_E$ denote Euclidean arclength on $c_0$
and put $U=f/\sqrt{Xa}$. By the preceding lemma,
$U_L,U_R>0$. The endpoint velocity formula gives
\[
 \dot{\ell}_{E,e}(0)=\frac{\tau_e^Y U_e}{w_e},
 \qquad e=L,R.
\]
Since $\tau_L^Y,\tau_R^Y>0$ and $w_L>0>w_R$, we obtain
\[
 \dot{\ell}_{E,L}(0)>0>\dot{\ell}_{E,R}(0),
\]
as claimed.
\end{proof}

{This completes the proof that \(\widetilde Z\) extends into a domain of
definite size starting from a \(C^2\), \(\widetilde Z\)-invariant surface in
\({\cal E}^{2+1}\) anchored at two distinct \(\widetilde Z\)-orbits on \(\{X=0\}\).
In scenarios 2 and 3, the new boundary is only piecewise \(C^2\).
In the next subsection we consider extensions across such boundaries
under additional regularity assumptions.}

\medskip

{For use in the next subsection, choose \(0<\delta_2\le\delta_1\) so that
all the smallness requirements on \(\delta\) in this subsection hold for
\(0<\delta\le\delta_2\). The estimates derived under the local staticity
assumption remain valid for sufficiently small \(\delta_2\) even if
\(\widetilde Z\) is not known to be static beyond \(\{X=0\}\).
Indeed, the \(O(X)\) corrections to the metric components contribute only
terms of lower order as \(X\downarrow0\) than the leading terms in
Lemma~\ref{lem:explicit-cutoff-affine-positivity} and Remark~\ref{Dir-val-delta}.}

 \subsection{The extension from non-smooth initial surfaces ${\cal S}\subset {\cal E}^{2+1}$.}
 \label{sec: non smooth extn}

  We now outline the construction we will perform to obtain a local foliation by pseudo-convex surfaces.
Our entire construction will be on a hypersurface inside ${\cal E}^{2+1}$ which \emph{will} be a
 Papapetrou surface one we have extended $\tZ$
across these hypersurfaces.  So each leaf of our foliation will be the finite union
$\bigcup_{i=1}^{{n_{\rm c}}} c_i$
 of a set of curves $c_i$,  which join at their endpoints.
The key strategy is that the individual curves themselves are all p-convex, with the curvature bounds of Definition~\ref{pseudo cvx curves}
(in particular they have uniformly controlled curvature), \emph{and} the angles between the curves in the outward direction  are all $\le \pi$.
This in particular implies that the joint curve is p-convex at all its points.  At a moral level, the construction we perform forces whatever singularity
the leaves of our foliation have to be purely contained in the angles of intersection of smooth surfaces ($\tZ$-lifted curves in fact) of uniformly
bounded $\Psi$ and $\widetilde{\Psi}$ curvature.

 The extension is constructed from each of the curves $c_i$ individually, by essentially two (very closely related) constructions.
 These will be based on solving for  a linearized version of keeping $\Psi_{\delta_*}$ invariant in the direction of extension, with suitable zeroth and first order conditions at points we will
 be choosing.
 We outline the constructions momentarily.  The goal is to maintain the p-convexity we had \emph{and} to ensure that the
 curves $\tilde{c}_i^z, z>0$ that we produce  continue to intersect at the favourable angles $\le\pi$.
There is some distinction between a thin zone $X\in[0,\delta_*,]$ and the rest where
 $X\ge  \delta_*$
 (here $\delta_*$ is a constant that will be specified below).
The two end curves $c_1, c_{{n_{\rm c}}}$ (also denote $c_L, c_R$ sometimes) are the only ones that lie in the region $\{X\le \delta_*\}$
(they are also allowed to extend  outside it);
all the other curves are entirely contained in $\{X\ge\delta_*\}$.

Starting with one initial piecewise smooth curve $\mathcal C=\bigcup_{i=1}^{{n_{\rm c}}} c_i$ we expand $\mathcal C$ outward to a family $\mathcal C^z, z\in [0,\alpha]$.
As the curves $c_i$  give rise  to further out curves $\tilde{c}^z_i$ the latter will undergo operations of \emph{truncation}, \emph{joining} and
\emph{elimination}.  We describe these in brief: \emph{Truncation} occurs where two adjacent curves $c_i, c_{i+1}$
initially intersected at two endpoints, but then the extended curves $\tilde{c}^z_i, \tilde{c}^z_{i+1}$ intersect at interior points, forming angles
$<\pi$. At that point we \emph{eliminate} the portion of the curves that does not bound our domain.
A version of this is when a curve $\tilde{c}^z_i$ gets truncated by its adjacent curves $\tilde{c}^z_{i+1}$ and $\tilde{c}^z_{i-1}$ and for some
value $z$ disappears.  At that point we discard the segment that just disappeared.  Finally,
it is still possible for adjacent curves $\tilde{c}^z_i, \tilde{c}^z_{i+1}$  that intersected transversally for $z<z_*$
 to become tangent at their point of intersection for $z=z_*$. At that point the curves will be \emph{joined}.

  A little further discussion on how the segments $\tilde{c}^z_i$ originating from each segment  $c_i$
   are constructed and why the transverse intersection is of outward angle $<\pi$ is warranted.
 In the previous subsection the discussion is more clean when we extend the curves $c_i$ where $i\in \{2,\dots, {n_{\rm c}}-1\}$.  In that case the construction
    of $\tilde{c}^z_i(s)$ from $c_i(s)$, $s\in [s_l,s_r]$  arises by requiring the weighted curvature $H^2\Psi$  to remain constant (for each $s$ fixed),
     \emph{and} the tangent vector at the middle  to be parallel-transported outward.
    The positivity of the sectional curvature $R_{N\nu N\nu}$ tells us that $\tilde{c}^z_i$
    \emph{bends towards} $c_i$ at the endpoints.
    This \emph{generates} the transverse intersections with outward angle $<\pi$.

     The extensions $\tilde{c}^z_1, \tilde{c}^z_{{n_{\rm c}}}$ of  $c_1, c_{{n_{\rm c}}}$
      in the region $\{X\in [0,\delta_*]\}$ will be constructed in essentially the exact way we performed the construction of curves
      via the functions $f_L, f_R$ solving ${\cal O}'_{c_e}[f_e]=0$, $e=L,R$.
       The boundary condition for both $c_1$ and $c_{{n_{\rm c}}}$ will be at $\{X=0\}$, via ``Dirichlet data''
      for the operator ${\cal O}'_{c_i}[f_i]=0$, as defined in Remark \ref{Dir-val-lin}.  We do \emph{not} need to worry about the issue of the solution having singular behaviour at the right endpoint because in this setting our solutions to ${\cal O}'_{c_i}[f_i]=0$ do not reach $X=0$ again, but rather end when they hit the adjacent curve $c_2$.
      It \emph{is} possible for us to obtain a smooth curve during this process that has two endpoints (left and right) on $\{X=0\}$. In that case we revert to the construction of the smooth initial curve.

\subsubsection{The class of non-smooth pseudo-convex surfaces. }

Some simple facts on the first variation of the second fundamental form component $K_{{\widehat N}{\widehat N}}$ under outward perturbations:
Assume that  $|{\rm Ric}({\widehat N},{\widehat N})|\le B$ for all $s\in [s_a, s_b]$.
{For a normal variation \(f\nu\) of \(\gamma(s)\), \(s\in[s_a,s_b]\),
we write \({\cal O}_\gamma[f]\) for the first variation of \(H^2\Psi\)
divided by \(H^2\). By \eqref{var KNN corr},}

\begin{equation}
\label{def O}
{\cal O}[f]={\cal O}_\gamma[f]=-\nabla_{{\widehat N}}\nabla_{{\widehat N}}f-  \big(\Psi^2+R_{\nu {\widehat N}\nu {\widehat N}}\big)f
\end{equation}
{Thus a solution of \({\cal O}_\gamma[f]=0\) preserves \(H^2\Psi\)
to first order under the normal variation \(f\nu\).
We use \({\cal O}_\gamma\) on segments
\(\gamma\subset{\cal E}^{2+1}_{\delta_*}\).
In the ribbon \(\{0\le X\le\delta_*\}\) we use \({\cal O}'\)
to preserve the weighted curvature
\[
 \Psi_{\delta_*}=X^{3/2}H^2\Psi=H^2\widetilde\Psi .
\]
}
\medskip

We define the class of surfaces that we will use:

\begin{definition}
\label{pseudo cvx curves}
Our piecewise pseudo-convex $\tZ$-invariant surfaces ${\cal S}\subset {\cal E}^{2+1}$ that bound a domain $\Omega\subset {\cal E}^{2+1}$
will be made up of a finite union of piecewise pseudo-convex segments, flowed by $\tZ$:

\[
{\cal S}={\rm Flow}_{\tZ}[{\cal C}],
\]
where ${\cal C}\subset \Sigma_{\Omega}$ ($\Sigma_\Omega$ is the Papapetrou surface associated with $\Omega$), is in the form:
\begin{equation}\label{C form}
{\cal C}=\bigcup_{i=1}^{{n_{\rm c}}} \{c_i(s), s\in [s_{i-1}, s_i]\}.
\end{equation}
 Here for all $i, 2\le i\le {n_{\rm c}}-1$, $|s_i-s_{i-1}|\le \sigma$ and $-\dot{c}_i(s_i), \dot{c}_{i+1}(s_i)$
form an outward angle that is $\le  \pi$.  We also require $c_i\subset \{X\ge\delta_*\}$.
Also $c_1 $ and $c_{{n_{\rm c}}}$ are curves  with one endpoint on $\{X=0\}$ (at values $Y_L, Y_R$) and the other endpoint with $X\ge \delta_*$.
These will have
curvature $\widetilde\Psi(s)$ being a ${\cal C}^1$ function up to $X=0$,
and satisfy the bound

\[
k_{\min}\le -\widetilde\Psi\le K_{\max}.
\]
We also assume that $c_1$, $c_{{n_{\rm c}}}$ have the feature that  the solution to ${\cal O}'_{c_i}[f_i]=0$ ($i=1$ or $i={n_{\rm c}}$)
 with the smooth Dirichlet data as in Remark \ref{Dir-val-lin}
 on $X=0$ satisfy $f_i(s)\ge \alpha/2$ on $\{X\ge\delta\}$ (with $\alpha$ defined after Remark \ref{Dir-val-delta}).

For the remaining segments $c_2,\dots, c_{{n_{\rm c}}-1}$ we impose the following bounds:
For \(D>0\) we require \(0<-H^2\Psi<D\).
Also
$\sigma>0$ will be  the upper  bound on the affine length of the smooth curves $c_2,\dots, c_{{n_{\rm c}}-1}$.
Such a $\cal C$ will be called a $(D,\sigma)$-pseudo-convex curve.
\end{definition}

For reasons that will become clear later we impose a restriction on the lengths of the segments
$c_2,\dots, c_{{n_{\rm c}}-1}$:

\begingroup
\noindent\textbf{Choice of \(\sigma\).}
Let \(\ell_i=s_i-s_{i-1}\) be the affine lengths of the middle
intervals \(I_i=[s_{i-1},s_i]\), and let \(L=\sum_i\ell_i\).
On \(X\ge\delta_*\), the bounds \(H\ge\mu>0\), \(H^2|\Psi|\le D\)
and \(0\le\operatorname{Ric}_h(\widehat N,\widehat N)\le B\) give
\[
 0\le V_i(s)
 =\frac{\operatorname{Ric}_h(\widehat N,\widehat N)+\Psi^2}{H^2}
 \le V_*:=\sup_j\sup_{I_j}V_j
 \le \frac{B\mu^4+D^2}{\mu^6}.
\]
We subdivide the middle arcs so that
\[
 \boxed{\qquad
 \max_i\ell_i\le \sigma\le
 \frac{4\mu^6}{(B\mu^4+D^2)\displaystyle\sum_i\ell_i}.
 \qquad}
\]
Since subdivision leaves \(L\) unchanged, this is always possible.
In particular,
\[
 \sum_i\ell_i^2\le \sigma L\le\frac{4\mu^6}{B\mu^4+D^2}.
\]
\par
\endgroup

\medskip

The key extension Proposition we then prove is the following:

\begin{proposition}
\label{extn pseudo cvx}
 Let \(\delta_*>0\) be chosen as specified immediately after Remark~\ref{rem:uniform-collar-bound} below.
 Let ${\cal S}=\partial\Omega$ be a pseudo-convex surface with associated curve
 ${\cal C}=\partial \Sigma_\Omega$,  which is $(D,\sigma)$-pseudo-convex, as in the previous definition.
 $\tZ$ is assumed to exist on $\Omega$.

 Assume the upper bounds  $\sup_{P\in {\cal S}\cap {\cal E}^{2+1}_{\delta_*}}\max\{H(P),\|\nabla\tZ\|(P)\}\le M$
 and the lower bound $H\ge\mu>0$.
 We then claim:

  There exists an open set $\Omega'$,
  $\Omega\subseteq\Omega'$ with
  $\overline{\Omega}\cap\{X\ge 3\delta_*\}\subset\Omega'$,
  into which $\tZ$ extends as a Killing field
  so that $\overline{\Omega'}\setminus \Omega$ is swept out
  by an outward increasing continuous family of $\tZ$-invariant surfaces
  ${\cal S}_{z}, z\in [0,\tau]$, with ${\cal S}_0={\cal S}$, ${\cal S}_\tau=\partial \Omega'$.
   All ${\cal S}_{z}$ are $(D,\sigma)$-pseudo-convex.

  Moreover, there exists $\eta=\eta(D,\mu M^{-1})>0$ such that
  the extension has $h$-thickness at least $\eta$ in
  $\mathcal E^{2+1}_{3\delta_*}:=\{X\ge 3\delta_*\}\cap\mathcal E^{2+1}$,
  in the sense of Remark~\ref{rem:restricted-thickness} below.
  This bound is uniform for fixed upper bounds on $D$ and $M/\mu$.
\end{proposition}

\begin{remark}\label{rem:restricted-thickness}
\begingroup
In Proposition~\ref{extn pseudo cvx} we measure thickness only in
$\{X\ge 3\delta_*\}$.  define the ``width'' (or ``thickness'')
\[
 w_{3\delta_*}(\Omega,\Omega')=\inf_\gamma L_h(\gamma),
\]
where $\gamma$ ranges over piecewise smooth curves in
$\overline{\Sigma_{\Omega'}\setminus\Sigma_\Omega}\cap
\mathcal E^{2+1}_{3\delta_*}$ joining the old and new outer boundaries.
Lengths are taken in the induced Riemannian metric on the Papapetrou
surface. We use this estimate while the two boundaries still admit
such a crossing. No uniform lower bound on the displacement is asserted
in $\{X<3\delta_*\}$.
\par\endgroup
\end{remark}
\medskip

We will be proving Proposition \ref{extn pseudo cvx}  for the rest of this section.
We will be  constructing the extension by first constructing a family of extensions $\tilde{c}^z_i(s)$ for
each $i=1,\dots, {n_{\rm c}}$ separately. These  remain pseudo-convex (with a fixed bound on their $\Psi$-convexity).
{We then assemble the segments \(\tilde c_i^z\) into a new curve \(\mathcal C^z\).}

We first consider the curves $c_1(s), c_{{n_{\rm c}}}(s)$ which terminate at $\{X=0\}$
at the left and right endpoints. We can also denote  these curves $c_L(s), c_R(s)$;
 we can call these the ``end curves'' to distinguish for the other ones whic are the ``middle curves''.

\subsubsection{The extension of the end curves.}

\begin{lemma}[Moving an endpoint with normal preservation of weighted curvature]
\label{lem:normal-preservation-endpoint-collar}
Fix \(\delta\in (0,\delta_2)\). Consider any domain $\Omega\subset{\cal E}^{2+1}$ where $\tZ$ is known to exist and $h$ takes the form:
\[
h=-H^2\,d\varphi^2+Xa(dX^2+dY^2).  {\rm Define:}
\qquad
\Psi_\delta[c]=H^{4}X^{3/2}K_c(N,N),
\qquad h(N,\partial_\varphi)=-1,
\]
where \(\partial_\varphi=\widetilde Z\) and \(H,a>0\) are smooth up to \(X=0\). Let
\(c_0=\{Y=u_0(X)\}\), \(0\le X\le R_0{}<\delta\), be a smooth
graph with \(u_0(0)=y_0\). Assume that its increasing-\(X\)
tangent at the endpoint makes an angle strictly between \(0\)
and \(\pi/2\) with \(+\partial_Y\). Let
\[
P_0(X)=\Psi_\delta[c_0](X,u_0(X))
\]
be ${\cal C}^1$ smooth up to \(X=0\).

There exist \(0<\delta_*<R_0\), \(z_*>0\), and a family of graphs
\[
c_z=\{Y=u(X,z):0\le X\le\delta_*\},
\qquad 0\le z\le z_*,
\]
continuous in the  \(C^2\) topology, (with respect tot he conformal coordinates) such that
\[
u(X,0)=u_0(X),\qquad u(0,z)=y_0+z,\qquad
\partial_z u(X,z)\ge\tfrac12.
\]
Write \(\tau=(w,b)=(1,u_X)/\sqrt{1+u_X^2}\) and take the
normal with positive \(Y\)-component. At every \(z\), the
\(h\)-normal speed
\[
f_z=\sqrt{Xa}\,w\,\partial_z u
\]
is positive on \(X>0\) and satisfies
\[
\boxed{\qquad {\mathcal O}'_{c_z}[f_z]=0.\qquad}
\]
Thus \(\Psi_\delta\) is conserved along the normal trajectories
throughout the deformation. (The initial profile \(P_0\) need not
be constant).
\end{lemma}

Since \(\delta_*<\delta\), we have
\(\Psi_\delta=\Psi_{\delta_*}=H^2\widetilde\Psi\) throughout the collar
\(0\le X\le\delta_*\). We shall use the notation \(\Psi_{\delta_*}\)
 below.

We remark that since the angle of intersection of a curve $c_z$ with $X=0$ is fully determined by $\Psi_{\delta_*}[c_z]$ at $X=0$,  the apriori upper and lower bounds on $\Psi_{\delta_*}[c_0]$ will give us aprioti upper and lower bounds on the intersection angles  of $c_z$ with $X=0$.
To keep track of the two intersections of $c$ with $\{X=0\}$: This defines the extensions of $c_L, c_R$,  which we denote by $c^z_L, c^z_R$.
By keeping track of the values $Y_L, Y_R$ where the constructed curves $c_z$
 intersect $\{X=0\}$ we denote the constructed curves by $c_L(Y_L), c_R(Y_R)$.

\begin{proof}
Put \(A=\sqrt a/H^2\), \(D=\tfrac12\log(a/H^2)\), and
\[
F(X,Y,b)=(-b\partial_X+w\partial_Y)D(X,Y),
\qquad w=\sqrt{1-b^2}.
\]
Write \(P(X,z)=\Psi_\delta[c_z](X,u(X,z))\). The graph
curvature equation and the normal-preservation equation are
\begin{align}
u_X&=\frac bw,
&
(\sqrt X\,b)_X&=-\frac{AP}{\sqrt X}+\sqrt X\,F,
\label{eq:normal-collar-graph}\\
P_z&=bw\,u_z P_X.
\label{eq:normal-collar-transport}
\end{align}
Indeed, the velocity \(u_z\partial_Y\) has Euclidean normal
component \(wu_z\) and tangential component \(bu_z\).
Subtracting the tangential derivative \(bu_z\,\partial_{\ell_E} P
=bw u_zP_X\) from \(P_z\) gives \eqref{eq:normal-collar-transport}.

We first describe how to obtain the transport velocity from a
given profile \(P\) and endpoint height \(y\). The bounded
solution of \eqref{eq:normal-collar-graph} satisfies
\[
u(X)=y+\int_0^X\frac bw\,dx,\qquad
b(X)=-\int_0^1\frac{(AP)(rX)}{\sqrt r}\,dr
       +X\int_0^1\sqrt r\,F(rX)\,dr ,
\]
where coefficients are evaluated along the graph. In particular,
\(b(0)=-2A(0,y)P(0)\). Initial acuteness gives
\(0<b(0)<1\), with a strict margin that persists for nearby
$z$. On a sufficiently short collar \([0,R]\),
these equations determine \(u,b\) uniquely: after substituting
the integral formula for \(u\), the map for \(b\) has Lipschitz
constant \(O(R)\).

Next determine \({V_{\rm gr}}=\partial_z u\). (note that by construction at $z=0$ $\partial_z|_{z=0}u=(sqrt{Xa}w)^{-1}f_e$, $e=L,R$.
Differentiating \eqref{eq:normal-collar-graph} using the required
law \(P_z=bw{V_{\rm gr}} P_X\) gives the linear system
\[
{V_{\rm gr}}(0)=1,\qquad J=w^3{V_{\rm gr}}_X,\qquad
(\sqrt X\,J)_X
=-\frac{(A b w P_X+A_Y P){V_{\rm gr}}}{\sqrt X}
 +\sqrt X\,(F_Y{V_{\rm gr}}+F_bJ).
\]
Take its bounded solution at \(X=0\). Integrating as above and
substituting \({V_{\rm gr}}=1+\int_0^X J/w^3\,dx\) gives a contraction
for \(J\) on a short collar. In particular, \(J\) is bounded
and \({V_{\rm gr}}=1+O(X)\). These bounds are uniform for nearby heights
and profiles in a bounded \(C^2\) set.

It remains to evolve \(P\). Denote the velocity just constructed
by \(v_{\rm tr}[y,P]=bw{V_{\rm gr}}\), and solve
\[
P_z-v_{\rm tr}[y_0+z,P]P_X=0,\qquad P(X,0)=P_0(X).
\]
For clarity, the local characteristic iteration applies here
because the integral formulas give
\[
\|v_{\rm tr}[y,P]\|_{C^2}\le C,\qquad
\|v_{\rm tr}[y,P]-v_{\rm tr}[y,\widehat P]\|_{C^1}
   \le C\|P-\widehat P\|_{C^1}
\]
on bounded \(C^2\) sets with the stated angle margin. To see
the derivative count, \({V_{\rm gr}}_X=J/w^3\), and the integral equation
for \(J\) involves only \(P,P_X\); differentiating it once
uses at most \(P_{XX}\).

Freeze \(v_{\rm tr}\) at the preceding iterate and solve each linear
transport equation by characteristics on \(0\le X\le R-Kz\),
where \(K>\sup v_{\rm tr}\). Since \(v_{\rm tr}>0\), characteristics exit at
\(X=0\), and no additional boundary profile is required there.
The \(C^2\) estimate keeps the iterates uniformly bounded for
short time. The \(C^1\) Lipschitz estimate and integration
along characteristics give convergence in \(C^1\), after
decreasing \(z_*\). The resulting solution is defined on the
common collar \(0\le X\le R/2\) if \(Kz_*<R/2\).

Finally, differentiating the reconstructed graph in \(z\) shows
by uniqueness of the linear integral system that \(u_z={V_{\rm gr}}\).
Hence \(u_z\ge\tfrac12\) after shrinking \(R\).
Equation \eqref{eq:normal-collar-transport} now gives
\(\mathcal O'_{c_z}[f_z]=0\) at every stage.
The graph integral equation, differentiated once in \(X\),
gives joint continuity of \(b_X\) up to \(X=0\); since
\(u_{XX}=b_X/w^3\), the graphs depend continuously on \(z\)
in \(C^2\).
\end{proof}

Let us see how far the original curve $c_0$ we have started with (defined on $X\in [0,\delta_*]$) can be extended
by the above Lemma.  We can keep track of the distance covered in three different ways: One is in terms of the parameter $z$; another is
by keeping track of the $Y$-coordinate on $\{X=0\}$ that the new curves $c^z$ originate from; yet another
is to keep track of the height $X=\delta_*$  where the new curves $c^z$.

\begin{remark}[Lower bound for the endpoint displacement]\label{rem:endpoint-displacement}
Fix \(0<\delta_*<R\), where \([0,R]\) is the initial collar on
which the estimates of Lemma~\ref{lem:normal-preservation-endpoint-collar}
hold. Let \(T_0>0\) be the local existence time supplied by those
estimates, \(d_Y>0\) the available endpoint displacement in the
\(Y\)-direction, and \(K>0\) an upper bound for the characteristic
speed \(\lvert bw\,\partial_z u\rvert\). Then the deformation on
\(0\le X\le\delta_*\) can be continued at least through
\[
\boxed{\qquad
0\le z\le z_*:=\frac12
\min\left\{T_0,\ d_Y,\ \frac{R-\delta_*}{K}\right\}.
\qquad}
\]
Indeed, a characteristic traced back from \(X\le\delta_*\)
travels a distance at most \(Kz\), so it remains within the
initial collar. In particular, if \(R=2\delta_*\), the last
term in the minimum is \(\delta_*/K\).

In particular  since we required our new curves $c_z$ to be graphs over the original curve
$c_0$, which forms an acute angle with all level sets of $X$,  all graphs $c_z$ extend to a
decreasing height in $X$ as $z$ grows.
However we create a small modification of our construction
that will allow us to iterate the construction and maintain a lower bound on $\delta_*$.
This \emph{assumes} that there exists a Killing field $\tZ$ all along our iteration at each step.
That cannot be derived now; it will be continuously obtained along our construction.

{To keep \(c_z\) defined up to \(X=\delta_*\) for all \(0\le z\le z_*\),
at each step we extend \(c_0\) to \(X=R\), where \(\delta_*<R<\delta\):
We just extend the initial profile \(P_0=H^2\widetilde\Psi[c_0]\) by setting
\[
 P_0(X)=P_0(\delta_*)\qquad (\delta_*<X\le R)
\]
and obtain the added segment by solving \eqref{eq:normal-collar-graph}.}
\end{remark}
 Let us next observe how assuming this Lemma is iterated with the modification we just introduced
 ensures the curves that we thus construct on $\{X\in [0,\delta_*]\}$
 (assuming we are able to keep extending the Killing field $\tZ$ to match the candidate
 $\tZ^{\rm cand}$ we constructed earlier, thus retaining uniform ${\cal C}^2$ bounds on the metric components) retains uniform ${\cal C}^2$ bounds
 on the curves $c^z$, for any number of iterations of the construction in Lemma \ref{lem:normal-preservation-endpoint-collar}.

\begin{remark}\label{rem:uniform-collar-bound}
We explain why $\delta_*>0$ can be chosen uniformly,  assuming that $\tZ$ exists in an open region around our initial curve $c_0$.
Retain the notation of the proof of Lemma~\ref{lem:normal-preservation-endpoint-collar}.
The transported profile \(P=H^2\widetilde\Psi\) agrees with
\(\Psi_{\delta_*}\) on \(0\le X\le\delta_*\). At the start of each step,
\(P\) is constant on the added segment by Remark~\ref{rem:endpoint-displacement}.

Assume $c\le b(0,z)\le 1-c$ uniformly, and put
$M=1+\|\partial_XP_0\|_\infty$.
We bootstrap
\[
 |wP_X|\le 2M,\qquad c/2\le b\le 1-c/2.
\]
By \eqref{eq:normal-collar-graph} and its integral form,
these imply
\[
 |b_X|\le C(1+M)=:K.
\]
On the other hand, differentiating
\eqref{eq:normal-collar-transport} gives, along normal
trajectories,
\[
 \frac{d}{dX}(wP_X)=-\frac{b_X}{b}(wP_X).
\]
Consequently, since these trajectories travel a distance
at most $\delta_*$ in the $X$-direction,
\[
 |wP_X|\le M e^{2K\delta_*/c},
 \qquad |b(X,z)-b(0,z)|\le K\delta_*.
\]
Choosing $\delta_*<c\log 2/(2K)$ closes the bootstrap.
Thus $|u_{XX}|=|b_X|/w^3$ is uniformly bounded,
independently of the number of extensions.
\end{remark}

\begingroup
\noindent\textbf{Choice of \(\delta_*\).}
$\delta_*\le \delta_2$ is chosen to satisfy two requirements:
The first is that $3\delta_*\le\delta_1$.

The second is that the $\delta_*$ satisfies the bound in Remark~\ref{rem:uniform-collar-bound}.
\par
\endgroup

\medskip

Our next step is to define extensions of the segments $c_2,\dots, c_{{n_{\rm c}}-1}$  that all lie in
 $\{X\ge\delta_*\}$.  We lay some groundwork for this.

As in Definition~\ref{pseudo cvx curves}, we require
\(f_i\ge\alpha/2\) only on the part of each end curve in
\(\{X\ge\delta_*\}\). If this bound fails, truncate the end curve
at the first inward crossing of \(\alpha/2\) in that region
and treat the excluded part as a middle interval.

Recall first that given the compactness  of ${\cal E}^{2+1}_{\delta_*}$ there is a uniform $\e=\epsilon(\delta_*)>0$ so that the injectivity radius (with respect to $h$)
on ${\cal E}^{2+1}_{\delta_*}$ is $\ge \e$.  This allows us to consider the normal vector field $\nu$ over any $c_i(s)$ and consider the exponential map.

{For each \(c_i\) in \eqref{C form}, the geodesic curvature
\(\kappa\) and the signed curvature \(\Psi\) are related by
\begin{equation}
 \boxed{\Psi=\kappa-\partial_\nu\log H.}
\end{equation}}
\begingroup
Since \(H^2|\Psi|\le D\), the initial geodesic curvature satisfies
\[
 |\kappa(c_i(s))|\le D/\mu^2+M/\mu.
\]
Write \({\rm Thick}_{\eta}[c_i]\) for the parametrized normal
ribbon \((s,x)\mapsto\exp_{c_i(s)}(x\nu)\), with \(x\) the outward
normal distance. We work before the first focal point. Indeed,
let \(\kappa_*=\sup_{i,s}|\kappa(c_i(s))|\) over the smooth parts
of the middle intervals. The normal Jacobi equation below gives
a regular ribbon for
\(0\le x\le\eta_+=c_0/(1+\kappa_*+D/\mu^2)\), with \(c_0>0\)
sufficiently small for the fixed curvature bounds. We use these coordinates
locally on each smooth piece.
\par\endgroup

In the ribbon $\{\delta_*\le X\le3\delta_*\}$ we rescale
the deformation parameter using a continuous cutoff $\chi$, equal to
$0$ on $X\le 3\delta_*/2$, linear on $[3\delta_*/2,3\delta_*]$ and
equal to $1$ on $X\ge3\delta_*$.
 Now, on our piecewise smooth curve $\bigcup_{j=1}^{{n_{\rm c}}} c_j$ we identify any maximal  sub-segment $\bigcup_{j=A}^Bc_j$ for which
$c_{A-1}$ and $c_{B+1}$ lie in $\{X> 3\delta_*\}$, yet the segments   $c_j, A\le j\le B$ all have nonempty intersection with
$\{X\le 3\delta_*\}$.  Call the set of these segments ${\rm Dip}[{\cal C}]$.

\begingroup
For $c_j\in{\rm Dip}[{\cal C}]$ put $\chi_j=\chi(\min_{c_j} X)$,
and set $\chi_j=1$ on the other middle segments. At each stage,
including after a restart, subdivide the middle segments meeting
this ribbon so that
$\operatorname{osc}_{c_j}X\le\delta_*/4$ and take the normal step
small enough that $X$ changes by at most $\delta_*/4$ there.
If a deformed piece of a segment in ${\rm Dip}[{\cal C}]$ reaches $X\ge 3\delta_*$, its initial segment
therefore has $\min_{c_j}X\ge 5\delta_*/2$ and hence $\chi_j\ge 2/3$.
Thus the rescaling costs at most a fixed factor in the thickness
estimate of Remark~\ref{rem:restricted-thickness}.
\par\endgroup

\subsubsection{The extension of the middle curves $c_i(s)$ $i=2,\dots, {n_{\rm c}}-1$.}

Our next goal is to seek solutions to ${\cal O}_{c_i}[f]=0$ on each $c_i$, where ${\cal O}_{c_i}$ is
defined in \eqref{def O}. We note that the $c_i$'s are assumed to be piecewise ${\cal C}^2$,
with the angle at joining points being $\pi$. (In particular the curves are ${\cal C}^{1,1}$).
\medskip

We  then consider the solution $f_i$ to
\begin{equation}
\label{lin eqn i}
{\cal O}_{c_i(s), s\in [s_{i-1}, s_i]}[f_i]=0
\end{equation}
 with the conditions
\begin{equation}\label{midpoint condns}
f_i(\frac{s_{i-1}+s_i}{2})=\alpha, f'_i(\frac{s_{i-1}+s_i}{2})=0,
\end{equation}
\noindent and build a foliation of new curves $\tilde{c}^z_i, z\ge 0$ that push outward from $c_i(s)$ from these solutions:

We recall that $f_i(s)\ge \alpha/2$ for all $s\in [s_{i-1}, s_i]$ and $f_i'(s_{i-1})>0, f_i'(s_i)<0$.

\begingroup
\begin{remark}[Uniform comparison of the deformation parameters]
\label{rem:uniform-middle-ratios}
Let \(f_i''+V_i f_i=0\) on \(I_i=[s_{i-1},s_i]\), with
\(f_i(m_i)=\alpha>0\) and \(f_i'(m_i)=0\) at the midpoint \(m_i\).
Choose \(z_i>0\) to match the linearized normal displacements,
\[
 z_i f_i(s_i)=z_{i+1}f_{i+1}(s_i).
\]
With the above choice of \(\sigma\), we have, for every pair of middle intervals,
\[
 \boxed{\qquad \frac12\le\frac{z_k}{z_j}\le 2 .\qquad}
\]
Indeed, put \(q_i=(B\mu^4+D^2)\ell_i^2/(4\mu^6)\), so that
\(\sum_i q_i\le1\). Up to a first zero on either side of \(m_i\),
concavity gives \(0\le f_i\le\alpha\). Integrating
\(f_i''\ge-\alpha(B\mu^4+D^2)/\mu^6\) twice from \(m_i\) yields
\[
 1\ge\frac{f_i(s)}{\alpha}\ge1-\frac{q_i}{2}\ge 2^{-q_i}
 \qquad(s\in I_i).
\]
The lower bound excludes a first zero, and the last inequality follows
by convexity of \(q\mapsto 2^{-q}\) on \([0,1]\).
The matching condition therefore gives
\[
 -q_i\log 2\le\log\frac{z_{i+1}}{z_i}\le q_{i+1}\log 2.
\]
Summing these inequalities for \(i=j,\ldots,k-1\), we obtain
\[
 \left|\log\frac{z_k}{z_j}\right|
 \le (\log 2)\sum_{i=j}^{k}q_i\le\log 2,
\]
which proves the claim independently of the number of intervals.
\end{remark}
\par
\endgroup

We have the following Lemma linking the solution to the linearized problem
that the functions $f_i(s)$ satisfy  to the issue of constructing the new curves $\tilde{c}^z_i$ (which satisfy a nonlinear equation).

\begingroup
\begin{lemma}\label{xtend one seg}
Let \(I_i=[s_{i-1},s_i]\) be a middle interval of length \(\ell_i\)
and midpoint \(m_i\). Normalize the solution of \eqref{lin eqn i}
by \(f_i(m_i)=1\), \(f_i'(m_i)=0\). After decreasing the upper
bound \(\sigma\) on the lengths if necessary, for
\(0\le z\le\eta_+/4\) there is a unique normal graph
\(\tilde c_i^z=\{x=y(s,z)\}\), \(y=\tilde f_i^z\), with
\(y(m_i,z)=z\), \(y'(m_i,z)=0\), satisfying
\begin{equation}\label{KN condn}
 \bigl[H^2\Psi\bigr]_{\tilde c_i^z}(s)
 =\bigl[H^2\Psi\bigr]_{c_i}(s).
\end{equation}
For \(0\le z_1<z_2\le\eta_+/4\) we have
\[
 \left|y(s,z_2)-y(s,z_1)-(z_2-z_1)\right|
 \le C|s-m_i|^2(z_2-z_1),\qquad
 \tfrac12 z\le y(s,z)\le 2z .
\]
Here \(C\) is uniform under the ribbon bounds specified below.
On each fixed smooth ribbon,
\(y=zf_i+O(z^2)\) in \(C^1\), with one-sided derivatives
at the joins of smooth pieces.
\end{lemma}

\begin{proof}
In the spatial metric \(g=dx^2+A(s,x)^2ds^2\) we have
\(A(s,0)=H(s,0)^{-1}\) and \(A_x(s,0)/A(s,0)=\kappa(c_i(s))\).
Write \(K_g\) for the Gauss curvature and
\(R_{\parallel}=\Ric_h(\widehat N,\widehat N)\) for the parallel curves.
The normal equations are
\[
 A_{xx}=-K_g A,\qquad H_{xx}=(R_{\parallel}-K_g)H .
\]
The second identity follows from
\(R_{\parallel}=K_g+H^{-1}\Hess_g H(\partial_x,\partial_x)\) in the static region.
For the scalar construction beyond that region, use these normal
equations to define auxiliary \(A,H\) with the same initial data.
Here take \(K_g\) to be the sectional curvature of the spatial plane
and \(R_{\parallel}=\Ric_h(u+e,u+e)\), parallel transporting \(u,e\) along
the normal geodesic. Uniqueness gives agreement on every initial
normal segment to which the symmetry extends.

Since \(H_x/H=\kappa-\Psi\) at \(x=0\), these equations give
two-sided positive bounds for \(A,H\) and bounds for their first
two \(x\)-derivatives on the above ribbon, for fixed bounds on
\(H(s,0)^{\pm1},\kappa_*,D,|K_g|,|R_{\parallel}|\).
Indeed, integrate twice, taking \(c_0\) small enough that each
coefficient stays within half its initial value.

Put \(P(s)=[H^2\Psi]_{c_i}(s)\). Write the unit tangent of the
graph as \(\cos\theta\, A^{-1}\partial_s+\sin\theta\,\partial_x\),
and set \(p=\sin\theta/H\), \(b=(1-H^2p^2)^{1/2}\).
Its geodesic curvature is
\((\cos\theta/A)(A_x-\theta')\). Substitution in
\eqref{KN condn} gives, with coefficients evaluated at \((s,y)\),
\[
 y'=\frac{AHp}{b},\qquad
 p'=\frac{A_x b}{H}-\frac{A H_x}{H^2 b}-\frac{A P(s)}{H^3},
 \qquad (y,p)(m_i)=(z,0).
\]
Both right-hand sides vanish at \((y,p)=(0,0)\) and are uniformly
Lipschitz in \((y,p)\) for \(|p|\le(2\sup H)^{-1}\). Only normal derivatives
of the coefficients occur. At a tangential join continue \(y,p\)
continuously, since the normal and its parallel frame agree there.

Write \(d=|s-m_i|\) and let \(\Delta\) denote differences of
solutions with initial heights \(z_2,z_1\). Gronwall's inequality
and integration of the second equation give
\[
 |\Delta y|+|\Delta p|\le C|\Delta z|,\qquad
 |\Delta p|\le Cd|\Delta z|.
\]
Comparison with zero yields \(|p|\le Cdz\). Since
\(\partial_y(AHp/b)=O(|p|)\), the first equation now gives
\(|\Delta y'|\le Cd|\Delta z|\). Integration proves the asserted
estimate. Taking \(\sigma\) small ensures \(Cd^2\le1/2\) and
\(|p|<(2\sup H)^{-1}\), so the graphs extend over \(I_i\).

At zero, \(AH=1\) and the normal equations give the linearization
\(Y'=P_1,\ P_1'=-V_iY\), where \((Y,P_1)=\partial_z(y,p)|_{z=0}\).
The data \((Y,P_1)(m_i)=(1,0)\) give \(Y=f_i\).
On a smooth ribbon Taylor's formula in \((y,p)\) and Gronwall's
inequality give the stated quadratic error. Its constant may also
depend on bounds for \(A_{xxx},H_{xxx}\). The uniform height
estimates above use no such bounds.
\end{proof}

\begin{remark}
In the region $\{\delta_*\le X\le 3\delta_*\}$, for segments inthe ${\rm Dip}$ pattern defined above,
the matching procedure is modified slightly to account
for the cutoff factors $\chi_i$. By Lemma~\ref{xtend one seg},
the ratios of successive matched positive initial heights
$\chi_i z_i$ are $1+O(\sigma^2)$ and hence can be made
uniformly as close to $1$ as desired by decreasing $\sigma$.
At the transition to a  segment that does not move (by virtue of lying in the Dip) we use a short
transition interval with one endpoint fixed and the
displacement at the other endpoint matched to that of
the adjacent moving segment. We omit the details of this
modification.
\end{remark}

For each moving middle segment outside the transition
intervals that partly lie in $\{3\delta_*\le X\le 3delta_*$ are belong to the ``Dip'' pattern,
 denoting by \(z\) its actual initial height,
we have, for \(0<z\le\zeta:=\eta_+/4\),
\par\endgroup
\begin{equation}\label{derivs ends}
(\tilde{f}_i^z)'(s_{i-1})>0,
(\tilde{f}_i^z)'(s_i)<0.
\end{equation}

{
Indeed, Lemma~\ref{xtend one seg} gives \(y=\tilde f_i^z\ge z/2>0\)
uniformly in the interval length. Denote by \(F(s,x)\)
the weighted pseudo-convexity $H^2\Psi$ of the parallel
hypersurfaces at distance \(x\). By the normal equations for
\(F=H^2(A_x/A-H_x/H)\), equivalently \eqref{var KNN corr} with \(f=1\),
and the null convergence condition,
\[
\partial_x F=-H^2\bigl(\Psi^2+
\operatorname{Ric}_h(\widehat N,\widehat N)\bigr)<0.
\]
At a zero of \(p\) the second equation in the proof gives
\[
 p'=\frac{A}{H^3}\bigl(F(s,y)-F(s,0)\bigr)<0,
\]
since \(F(s,0)=P(s)<0\). The same sign holds on both sides
of any tangential join. Thus \(p\) crosses zero only at \(m_i\),
from positive to negative. As \(y'\) has the sign of \(p\),
\eqref{derivs ends} follows.
}

On $\{X\ge 3\delta_*\}$ the preceding estimates
give a normal displacement bounded below by a uniform
positive multiple of the deformation parameter $z$.

\medskip

{\bf Derivation of Proposition \ref{extn pseudo cvx}:}
Building on these prior Lemmas that provide extensions $\tilde{c}^z_i(s)$ of each
$c_i(s)$ separately (in Gaussian coordinates over each $c_i$ separately, $i\in \{2,\dots, {n_{\rm c}}-1\}$ and in the collar neighborhood coordinates for $c_1, c_{{n_{\rm c}}}$),
we are now ready to prove the Proposition:
\begin{proof}
We will construct our desired surfaces out of p-convex curves, which are then flowed by
$\tZ$.
The curves will intersect at outward  angles, $\le \pi$ in the case of strict inequality
the pseudo-convexity at those points will be automatic; in equality it will also follow
because each of the joined segments are p-convex.

We recall that we are assuming we are \emph{not} in the special case where the entire curve is an end curve, which happens
when all adjoining angles equal $\pi$.
That special case was the  applicable setting  at the very first curve,  when we start with
$\partial\Omega_{\cal H}$.  We call this setting the ``smooth
$\bigcup_{i=1}^{{n_{\rm c}}} c_i$''. In this case only we write $c(s), s\in [s_L, s_R]$
for the entire curve.

Consider first the segments at the ends, $c_1, c_{{n_{\rm c}}}$. These are
$c_1=c_{\rm Left}(Y_L), c_{n_{\rm c}}=c_{\rm Right}(Y_R)$ for some numbers $Y_L, Y_R$.
We then consider the families of curves $c_{\rm Left}(Y_L+z_{\rm end}), c_{\rm Right}(Y_R-z_{\rm end})$.
We will choose suitable values of $z_{\rm end}$ momentarily, after we have constructed the
desired pseudo-convex curves inside ${\cal E}^{2+1}_{\delta_*}$.

We present our construction of the desired curves $\tilde{c}^z_i$, $i\in \{2,\dots {n_{\rm c}}-1\}$ under the assumption that these
 constructed curves remain outside $\{X\le \delta_*\}$.  We then explain how the construction is modified if we do get some
 $\tilde{c}^z_i$, $i\in \{2,\dots {n_{\rm c}}-1\}$
 intersecting $\{X=\delta_*\}$ for some $z\in (0,\zeta]$ and  $i\in \{2,\dots {n_{\rm c}}-1\}$.
\medskip

 We first note that for any pair
 $(i-1,i)$
if we restrict attention to  $z\in (0,\zeta)$ sufficiently small,
 then the curves $\tilde{c}_{i-1}^z,\tilde{c}^z_i$ will intersect, at angle $<\pi$ at a point $P_{i-1,i}(z)$ which equals:

\begin{equation}\label{inters pts}
P_{i-1,i}(z)= \tilde{c}_{i-1}^z(b_{i-1}(z))= \tilde{c}_{i}^{z'}(a_i(z)),
\end{equation}
where $b_{i-1}(z)\in [s_{i-2},s_{i-1}]$, $a_i(z)\in [s_{i-1},s_i]$.  This follows using that the curves $c_{i-1}, c_i$
formed an outward $\le \pi$ angle at $c_{i-1}(s_{i-1})=c_i(s_{i-1})$ and \eqref{derivs ends}.

Moreover, by continuity and the fact that we restrict to, $z\le \zeta$,  $\zeta$ sufficiently small to have all points move less than
the radius of injectivity,
it follows that if for some $z_*\in (0,\zeta)$ the two curves $\tilde{c}_{i-1}^z,\tilde{c}^{z'}_i$ intersect (in angle $< \pi$)
at a point $P\in {\cal E}^{2+1}_{\delta}$ which is \emph{not} one of their endpoints,
then for an open neighborhood of $z_*$ the curves $\tilde{c}_{i-1}^z,\tilde{c}^z_i$ continue to
intersect with angle $<\pi$  away from their endpoints.  This pattern stops when one of two things happens: Either for some
$z_*\in (0,\zeta)$ the curves  $\tilde{c}_{i-1}^z,\tilde{c}^z_i$ intersect at angle $\pi$ (so they are actually tangential), or the
point of intersection has become an endpoint.  In the case where the intersection point is an endpoint,  (say of
$\tilde{c}^{z_*}_{i-1}$) the curve is just discarded,  and we consider the intersection of $\tilde{c}^{z_*}_i$ with
$\tilde{c}^{z_*}_{i-2}$.  The argument then recommences using $z_*$ as the initial value instead of $0$, until we reach value
$\zeta-z_*$.
In the other scenario,  if the two adjacent curves at $z=z_*$ form an outward angle $\pi$ at their first point of intersection for some first
value $z=z_*$, then we adjoin the two curves $\tilde{c}^{z_*}_{i-1}, \tilde{c}^{z_*}_i$, and if the interval of definition in $s$ has
length more than $\sigma$ we divide them into two or more  curves. We can relabel all other curves $\tilde{c}^{z_*}_j, j\ne i-1,i$ if
necessary.  Having performed this reconfiguration at $z=z_*$, we then recommence the procedure, treating $z=z_*$ as $z=0$
and repeat the previous treatment.  We then need to increase the new $z'=z-z_*$ until the value $\zeta-z_*$.

 Finally, if any of the constructed curves $\tilde{c}^z_i(s)$ intersects $\{X=\delta_*\}$,
 we note that necessarily $i=2$ or $i={n_{\rm c}}-1$ and we
 \emph{discard}
 the portion of $\tilde{c}^z_i$ that has crossed
 into $\{X\le \delta_*\}$.  If the entire $\tilde{c}^z_i(s)$  has been discarded at some value $z_*$,  we then replace the curve
 with $c_3(s)$, relabel, etc.
 We note that the $\tilde{c}^z_2(s)$ can become tangent to the adjacent curve
  $\tilde{c}^{z'}_1(s)$ at chosen values $s,s'$.  If this happens, we will \emph{adjoin} $\tilde{c}^z_2(s)$  to
  $\tilde{c}^{z'}_1(s)$
  and denote the enlarged segment by $\tilde{c}^{z'}_1(s)$, for a larger interval for the parameter $s$.
  The extension for this interval for $z\ge z'$ then proceeds according
  to the procedure we will next outline for  the end segments:
\medskip

\emph{The treatment of the end curves $\tilde{c}^z_1,\tilde{c}^z_{{n_{\rm c}}}$:}
First recall that we are assuming that $c_1, c_{{n_{\rm c}}}$ join up with their  adjacent curves $c_2, c_{{n_{\rm c}}-1}$
at angles $<\pi$. This is by assumption,  otherwise  we would have the total curve $c(s)$ being smooth.

We present our construction of $\tilde{c}^z_i(s)$ for $i=1$--the construction or $i={n_{\rm c}}$ is entirely analogous.

We invoke Remarks \ref{Dir-val-lin}, \ref{Dir-val-delta} and define $\tilde{c}^z_1(s)$ as in
Lemma \ref{lem:normal-preservation-endpoint-collar}.
{In the collar, preservation of \(\Psi_{\delta_*}=H^2\widetilde\Psi\)
gives two-sided bounds on \(-\widetilde\Psi\) on \(\tilde c_1^z\),
with constants adjusted by the upper and lower bounds for \(H\).}
This implies that we have
uniform upper and lower bounds on the angle of intersection with $\{X=0\}$.  This follows since by construction
 all the curves $\tilde{c}^z_e(s)$ that we construct ($e=L,R$) we have the $\widetilde\Psi$
 being uniformly bounded above and below,  by the construction in Lemma \ref{lem:normal-preservation-endpoint-collar} and the
 relation of the angle of intersection with $\widetilde\Psi$ on $X=0$  with the angle $\omega_L$.

Remark~\ref{Dir-val-delta} describes the displacement of the
end curve. No uniform thickness estimate is needed in this collar.
As just discussed,  for small enough values $\tilde{c}^z_1, \tilde{c}^z_2$ join at angles $<\pi$, just by continuity.
At the first value $z'\in (0,\zeta)$ where $\tilde{c}^{z'}_1(s)$  joins up with the adjacent curve
 $\tilde{c}^z_2(s)$ at angle $=\pi$, we extend $\tilde{c}^{z'}_1(s)$ to include the adjacent
 $\tilde{c}^z_2(s)$ (thus expanding the interval for $s$).
We note that the curvature lower bounds of Definition~\ref{pseudo cvx curves} in the enlarged segment persist. And by construction the enlarged curve
will intersect its adjacent curve at angle $<\pi$, \emph{or} the entire curve $\bigcup_{i=1}^{{n_{\rm c}}} \tilde{c}^z_i(s)$ is smooth (and extends to the
right endpoint).
 In the former case, we recommence our construction at $z'$ seeking to continue until $\zeta$. In the latter case we
 revert to the construction in the setting of a smooth pseudo-convex curve.

 The fact that our constructions remain well-defined even in these cases where we drop a curve (once it has disappeared for a certain $z_*\in (0,\zeta)$),  extend a curve, and possibly divide curves, simply
 follows because the constructions we rely on require Lemmas \ref{xtend one seg},
 which supply the curves $\tilde{c}^z_i$ that we rely on until $z=\zeta$, independently of $i$.  We note the uniform
 bounds on the euclidean curvature $\kappa$ of the curves we control; this ensures that during
 this procedure we remain in one uniform compact set of curves,  with the $\Psi$-curvature
 on $\{X\ge\delta_*\}$ being at most $2K_{\max}$.
  We finally make a final modification to the curves we have produced at points where the $\Psi$-curvature has overcome $K_{\max}$: We can take the the segments in each $c_i$ where
  $|\Psi|\ge K_{\max}$.  Any one of these segments (call it $c'_i\subset c_i$ can be replaced (losing a region of arbitrarily small thickness)
  by a new sequence of segments $c'_{i,1},\dots, c'_{i,a}$ which are pseudo-convex with
  $|\Psi|\le K_{\max}$--this can be done by taking a sufficiently tightly packed sequence of points and considering
  the segments $c'_{i,j}$ that are tangent to $c_i$ at those points, and have of $\Psi=K_{\max}$  at the two endpoints $c'_{i,1}, c'_{i,a}$ we only keep the segments
  after the point of tangency, in all the intermediate ones we keep the portions of these curves in between the intersection points with thier immediate neighbours.  It follows easily that the angles at the points of intersection are $<\pi$, once the points on $c'_i$ are chosen close enough. We can then relabel all the segments we have,
  and commence the extension procedure with our new p-convex curves.
 \medskip

Finally, we must consider the case where
 we do have a  $\tilde{c}^z_i$ touching $\{X=\delta_*\}$ at a point $Q\in \{X=\delta_*\}$
 (and thus necessarily having with $\tilde{c}^z_i\subset \{\delta_*\le X\le 3\delta_*\}$ for all $i\in \{2,\dots ,  i_*-1\}$, or the corresponding statement for the curves $\tilde{c}^z_j$ for $j>i$, by virtue of the forbidding of intersections according to the ${\rm Dip}$ pattern).
We then make use of the next Lemma:

 \begin{lemma}
 \label{push fast}
 Consider ${c}^z_1\bigcup \tilde{c}^z_2\bigcup\tilde{c}^z_3\bigcup\dots\bigcup \tilde{c}^z_A$
 where each $\tilde{c}^z_i$ is p-convex, any two adjacent curves join at outward angles $\omega\in [0,\pi]$ and
 the last curve $\tilde{c}^z_A$ touches $\{X=\delta_*\}$ at some point $Q$.

  Then consider the region bounded by ${c}^z_1\bigcup \tilde{c}^z_2\bigcup\tilde{c}^z_3\bigcup\dots\bigcup \tilde{c}^z_A$ and
   $c_{\rm Left}(Q)$. Then $\tZ$ can be extended to this entire region.
 \end{lemma}

\begin{proof}
We first use just the level sets of $X$ which we know to be pseudo-convex to extend $\tZ$ to the region bounded by
${c}^z_1\bigcup \tilde{c}^z_2\bigcup\tilde{c}^z_3\bigcup\dots\bigcup \tilde{c}^z_A$ and $X=\delta_*$.
Once we have performed this extension we can then extend to the entire claimed region by foliating by the leaves
$c_{\rm Left}(Y)$ until we end with $c_{\rm Left}(Q)$.  We have then foliated the entire region we claimed by pseudo-convex curves,
and thus $\tZ$ extends.; the latter follows essentially by Proposition \ref{extension prop}, using the fact that $\tZ$ exists on
$\{X=\delta_*\}$.
\end{proof}

The upshot of this Lemma is that we can then replace the curve $\bigcup_{i=1}^{{n_{\rm c}}}\tilde{c}^z_i$ by the shorter curve
$c_{\rm Left}(Q_*)\bigcup_{i=A+1}^{{n_{\rm c}}}\tilde{c}^z_i$ and recommence.

As a consequence of this Lemma, we have attained the extension of $\tZ$ until the curve $c_{\rm Left}(Q)$ in the region $\{X\le \delta_*\}$.
We then \emph{discard} all the segments $\tilde{c}^z_1,\dots, \tilde{c}^z_{i_*-1}$ and the portion of $\tilde{c}^z_{i_*}$ to the left of $Q$.
We relabel the segments with $\tilde{c}^z_1=c_{\rm Left}(Q)$, the remaining piece of $\tilde{c}^z_{i_*}$ to the right of $Q$
as $\tilde{c}^z_2$ and onwards.  We then restart this procedure starting from this $z$ instead of from 0.
  \medskip

We have thus reached $z=\zeta$. The thickness estimate applies only on $X\ge3\delta_*$.  However  we have constructed this region
 by extending curves $c_i$ (and surfaces ${\cal S}_i$, which are the lifts of these curves) to new curves $\tilde{c}^z_i, z\le \zeta$  that \emph{intersect} at interior points (not on their boundaries).
So the new curves (and whatever further domain they enclose) do not fall under Definition \ref{pseudo cvx curves}.  We address this next:
  \medskip

The curves $\tilde{c}^z_i$ that  we have so far constructed are too large,  since they  intersect and no longer are a boundary of
a domain.
We next introduce the truncations of the curves $\tilde{c}^z_i$:
These will happen for each $z\in (0,\zeta]$ precisely at the points $P_{i-1,i}(z)$ defined
in  \eqref{inters pts}.
Accordingly we restrict  the intervals $[s_{i-1},s_i]$ for each curve
$\tilde{c}^z_i$ to the subintervals $[a_i(z), b_i(z)]$.

By construction, the union of all these truncated curves bounds an enlarged domain in $\bigcup_{i=1}^{{n_{\rm c}}}{\rm Thick}_{\eta}[c_i]$.
These curves join at angles $\in [0,\pi]$  at all the points of intersection. We can continue increasing $z$ until $\zeta$, with the provision
 that when $a_i(z)=b_i(z)$ on some curve
 $\tilde{c}^z_i$, the curve is entirely discarded--by construction this can only happen when $i\in \{2,\dots, {n_{\rm c}}-1\}$.
At that point we have the curves $\tilde{c}^z_{i-1}, \tilde{c}^z_{i+1}$ joining at an  angle
  $\le\pi$.
 We can then proceed with the construction for larger $z\in(0,\zeta)$ by replacing the previous study of points of intersection between $\tilde{c}^z_i$ with
 $\tilde{c}^z_{i-1}$, $\tilde{c}^z_{i+1}$ by only $\tilde{c}^z_{i-1}$, $\tilde{c}^z_{i+1}$.

 Since the piecewise smooth curves we have constructed are everywhere pseudo-convex and their outward angles at their points of
 intersection are in $(0,\pi]$
 we obtain the desired outward increasing family up to $z=\zeta$.

\end{proof}

\begin{remark}
Although it was not needed in the above proof, we can show rather easily that the outward angles between adjacent intercals $c_2,\dots, c_{{n_{\rm c}}-1}$ cannot become 0.
\end{remark}

Given the Proposition \ref{extension prop}, the above has the following immediate Corollary:

\begin{corollary}\label{cor tZ ext}
Consider the domain $\Omega'\subset{\cal E}^{2+1}$ constructed in Proposition \ref{extn pseudo cvx}. Then the Killing field $\tZ$ extends to $\overline{\Omega'}$ and
$\tZ$ is tangent to $\partial{\Omega'}$. Moreover the Papapetrou surface extends to $\Omega'$: $\Sigma_{\Omega'}\subset \Omega'$.
By construction $\tZ\perp \Sigma_{\Omega'}$.
  In fact  the constructed
exponential surfaces ${\rm Thick}_{\eta}[c_i]$ overlap with the $\Sigma_{\Omega'}$ in $\Omega'$.
\end{corollary}

\medskip

We wish to next iterate the extension  procedure, starting with $\partial\Omega'$. We now have $\Omega'$ admits the Killing field $\tZ$ and
 that  $\pr \Sigma_{\Omega'}$ still consists of a finite union of p-convex segments
 with the bounds required in Definition \ref{pseudo cvx curves}  and the angles of adjacent curves $\in [0,\pi]$.

  To reapply Proposition~\ref{extn pseudo cvx}, we need to assign to the new piecewise smooth and pseudoconvex curve $\partial\Sigma_{\Omega'}$
    a \emph{new} parameter $\ell_g$.
{The inherited parameter \(s\) is defined on intervals}
\([a_i(z),b_i(z)]\)
{which need no longer be adjoining, and \(s\) need no longer satisfy
\(h(d/ds,\tZ)=-1\) on the new null lift.}

Thus, we construct a new parameter \(\ell_g\) with \(h(d/d\ell_g,\tZ)=-H\)
 for the  null curve on ${\rm Lift}_{\tZ}[\bigcup_ic_i]$,
{joining the intervals at their points of intersection.
We recover the affine parameter \(s\) from \(ds=H\,d\ell_g\)
as in Definition~\ref{param s to N c}.
We divide any middle interval of affine length greater than
\(\sigma\) into equal intervals of length at most \(\sigma\).
Since \(0<-H^2\Psi<D\) on the new middle segments by construction,
we can apply Proposition~\ref{extn pseudo cvx} anew.}
 \medskip

{Our next goal is to show that finitely many applications of
Proposition~\ref{extn pseudo cvx} cover all of \({\cal E}^{2+1}_{\delta_*}\).}

  In order to do this, we need quantitative control of the parameters $\kappa, M,\mu$
  in the assumptions of the proposition; this will yield a  quantitative lower bound on the
  size of the domains that penetrate further into $\mathcal E^{2+1}_{3\delta_*}$ at each step.
  We will obtain this control in the next subsection.

\subsection{Construction of pseudoconvex foliations in the entire ${\cal E}^{2+1}$.}

We will consider any finite sequence of iterative applications of Proposition \ref{extn pseudo cvx},
starting with $\Omega_1=\Omega_{\cal H}$.  The Killing field $\tZ$ is extended at each step.
At each step the width $w_{3\delta_*}(\Omega_{i-1},\Omega_i)$
of Remark~\ref{rem:restricted-thickness} is bounded below in terms of
$M,D,\mu^{-1}$ on $\Omega_{i-1}$. The curvature and transport estimates
continue to be used on the larger region $\{X\ge\delta_*\}$.
\medskip

We will first show that we can obtain uniform bounds on all parameters $\kappa, M$
 purely in terms of the lower bound on the parameter
$\mu_{\Omega}={\rm inf}_{P\in \Omega\setminus \Omega_{\cal H}}  H(P)$.
We will subsequently prove a uniform lower bound for
$\mu_{\Omega}$ for \emph{any} domain $\Omega'$ that can be obtained by an iteration of pseudoconvex foliations.

\subsubsection{Apriori control of the regularity of the parameters $\kappa, M$ from the parameter $\mu$.}

We show the following two claims:

\begin{proposition}\label{kappa M mu}
Assume that we can produce a sequence of domains $\Omega_{\cal H}=\Omega_1\subset\Omega_2\subset\dots\subset \Omega_r$
by successive application of Proposition
 \ref{extn pseudo cvx}, and extension of $\tZ$ by Corollary \ref{cor tZ ext}.

Assume that there is a $\mu_*>0$ so that $\mu_{\Omega_l}\ge\mu_*, l\in \{1,\dots, r\}$.

As long as the two outer boundaries exist in
$\{X\ge3\delta_*\}$ as in Remark~\ref{rem:restricted-thickness}, we have
\[
  w_{3\delta_*}(\Omega_1,\Omega_r)\ge c\log r .
\]
Here $c$ is a uniform constant depending only on $\mu_*$ and the uniform apriori bound on the Ricci curvature of $h$ on ${\cal E}^{2+1}_{\delta_*}$.
\end{proposition}
(Recall that on ${\cal E}^{2+1}_{\delta_*}$ we have an apriori assumed bound on the Ricci curvature purely due to the apriori assumed smoothness).
We will rely on the following Lemma:

\begin{lemma}\label{tZ apriori}
Consider a connected domain $\Omega\subset{\cal E}^{2+1}_{\delta_*}$ containing $\Omega_{\cal H}$, on which
where $\tZ$ is known to extend.    Assume there exists a compact family of piecewise ${\cal C}^2$
curves joining points $P\in\Omega$ to $\Omega_{\cal H}$.

 Let $L(\Omega)>0$ be a number so that for every point $Q\in \Omega$ there exists a
 space-like piecewise smooth  curve $\ell(Q)\subset \Sigma_\Omega$ commencing at $Q$ and terminating at $\partial\Omega_{\cal H}$ so that
 its $h$-length is bounded above by $L(\Omega)$.

 Then there is a constant $C>0$ depending only on the curvature bounds on $\Sigma_\Omega$ so that

\[
|\tZ|_G,|\nabla\tZ|_G\le e^{C(\mu^{-1})\cdot L}
\]
\end{lemma}

\begin{proof}
We put down a propagation equation for $\nabla \tZ$.
Let
\[
F_{ij} := \nabla_i {\tZ}_j.
\]

Since \(\tZ\) is a Killing field,
\[
\nabla_i {\tZ}_j+\nabla_j {\tZ}_i = 0,
\]
so that
\[
F_{ij}=-F_{ji}.
\]

Differentiating and using the Ricci identity gives
\[
\nabla_i\nabla_j {\tZ}_k
   = R_{kji}{}^{\ell} {\tZ}_\ell,
\]
or equivalently
\[
\boxed{\nabla_i F_{jk}
   = R_{kji}{}^{\ell} {\tZ}_\ell.}
\]

Thus the pair \(({\tZ},F)\) satisfies the first-order system
\[
\nabla_i {\tZ}_j = F_{ij},
\]
\[
\nabla_i F_{jk}
   = R_{kji}{}^{\ell} {\tZ}_\ell.
\]

If  \(e_a(s)\) is a parallel orthonormal frame along \(\gamma\), then
\[
\frac{d}{ds} {\tZ}_k
   = F_{ik}\,\dot\gamma^i,
\]
and
\[
\frac{d}{ds} F_{jk}
   = \dot\gamma^i\,R_{kji}{}^{\ell} {\tZ}_\ell.
\]
Here $s$ is the arc-length parameter along $\gamma(s)$.

Note further that the G-magnitude  of the frame $e_a(s)$ and $\frac{d}{ds}$ are both uniformly bounded,
by virtue of the span of $T,Z$ being uniformly time-like on the space of curves that we are considering.  This in particular means that
there is a uniform upper bound  on the components of the curvature tensor evaluated against this frame.

In view of the assumed pointwise bounds on the curvature tensor,  the claim follows
from a simple bound for solutions to first order ODEs in terms of the pointwise bounds on their coefficients,
 and their initial condition.
\end{proof}

We now return to formula \eqref{kappa KNuN forms} and note that
we have an upper bound on $\kappa$ at all points in $\Sigma_\Omega$
joined to $\Omega_{\cal H}$ via a piecewise-geodesic curve of length $L$.
\[
|\kappa(c_i)|\le \mu^{-1} {\rm Max}|\Psi|+Be^{C\cdot L}\le \mu^{-1}D+Be^{C\cdot L}.
\]

\begingroup
For the steps preceding exhaustion of $\mathcal E^{2+1}_{3\delta_*}$, set
\[
 \lambda_n=w_{3\delta_*}(\Omega_n,\Omega_{n+1}),\qquad
 L_n=\sum_{j=1}^n\lambda_j .
\]
Every crossing in Remark~\ref{rem:restricted-thickness} from
$\partial_{\rm out}\Omega_1$ to $\partial_{\rm out}\Omega_{n+1}$
crosses each intervening layer. Hence
$w_{3\delta_*}(\Omega_1,\Omega_{n+1})\ge L_n$.
The thickening in Proposition~\ref{extn pseudo cvx} gives
\[
 \lambda_n\ge \frac{c'}{1+\sup_i\sup_s |\kappa(c_i(s))|},
\]
where the supremum is taken over the smooth portions of the initial
arcs used in this step on $\{X\ge\delta_*\}$ and $c'>0$ is uniform.
\par\endgroup

\begingroup
Let \(\zeta_j\) denote the total deformation parameter at step \(j\),
adding the increments at any restarts. We use the thickness estimate
in the proof of Proposition~\ref{extn pseudo cvx} in the form
\(\lambda_j\ge c\zeta_j\), with \(c>0\) uniform.
On each uninterrupted stage of size \(t\), the comparison of the
deformation parameters in Remark~\ref{rem:uniform-middle-ratios}
and the graph estimates of Lemma~\ref{xtend one seg} give
\(\lvert\tilde f_i^{\chi_i z_i}\rvert\le C\chi_i z_i\le C't\).
This upper estimate holds throughout \(X\ge\delta_*\), even where
\(\chi_i=0\). Since \(x\) is normal distance, each retained point is
joined to its base by a normal segment of \(h\)-length at most \(C't\).
Starting on the new boundary of \(\Sigma_{\Omega_{n+1}}\) in
\(\{X\ge\delta_*\}\), concatenate these segments backwards until
reaching \(\partial\Omega_{\cal H}\) or \(X=\delta_*\).
Their total length is at most
\(C'\sum_{j=1}^n\zeta_j\le (C'/c)L_n\).
Using the uniform bounds for \(\widetilde Z,\nabla\widetilde Z\)
on these two sets as initial data, the transport argument of
Lemma~\ref{tZ apriori} and the preceding curvature estimate give
\(\lvert\kappa\rvert\le C_0e^{C_1L_n}\) on every smooth boundary
arc in \(\{X\ge\delta_*\}\). Hence
\[
 L_{n+1}-L_n=\lambda_{n+1}\ge c_0 e^{-C_1 L_n}.
\]
\endgroup
\begingroup
Thus $e^{C_1L_{n+1}}-e^{C_1L_n}\ge c_0 C_1$.
Summing gives $L_n\ge c\log(n+1)$ for some uniform $c>0$.
This proves the asserted lower bound for crossings in $\{X\ge3\delta_*\}$.

If $\mu_{\Omega_n}\ge\mu_*>0$ uniformly in $n$, the
iteration exhausts $\mathcal E^{2+1}_{3\delta_*}$
after finitely many steps. Indeed, while a component of this compact region remains
uncovered, take a path of bounded $G$-length in that component from
the initial boundary to the first exit from $\Omega_{n+1}$.
Killing transport bounds $|\tZ|_G$ along the path. Its projection
along the rotational orbits onto the Papapetrou surface therefore
has bounded $h$-length, giving a uniform upper bound for $L_n$.
Consequently, for some finite $n_{\rm end}$ we obtain
\par\endgroup
\[
\bigcup_{n=1}^{n_{\rm end}} \Omega_n ={\cal E}^{2+1}\setminus {\rm Wedge}.
\]
Thus $\tZ$ has been extended to $\bigcup_{n=1}^{n_{\rm end}} \Omega_n $.

Here ${\rm Wedge}\subset{\cal E}^{2+1}$ is a subset of $\{X\le 3\delta_*\}$  bounded by two transversally intersecting  pseudo-convex $\tZ$-invariant surfaces.
These surfaces ${\cal S}_{\rm Left}, {\cal S}_{\rm Right}$ (and any further surfaces in between) intersect transversally along a $\T,\Z$-orbit.

This final region can be foliated in the $(3+1)$-space by the $\T$-conditionally pseudo-convex surfaces $\{X={\rm Const}\}$
by our choice of $\delta$'s.
Thus $\Z$ extends to the final remaining wedge in ${\cal E}^{3+1}$ and the theorem will be proven,  provided we can obtain the desired
uniform positive lower bound on $H$ on all $\Omega_n$.  This will be derived next:

\begin{proposition}
\label{prop lowr bds}
Assume we have a sequence of increasing domains $\Omega_n\subset{\cal E}^{2+1}$, $n\in \{1,\dots, R\}$
by iterative application of Proposition \ref{extn pseudo cvx} and Corollary \ref{cor tZ ext}.  $R\in\mathbb{N}$ can be any positive integer).

Then there exists a $\mu_*>0$ \emph{independent} of $R$ and the sequence  $\Omega_n\subset{\cal E}^{2+1}$ so that
$\mu_{\Omega_n}\ge\mu_*$ for all $n$.
\end{proposition}

This will be proven in the next subsection:

\subsubsection{ $\tZ$ remains time-like in the maximum domain of extendibility. }
\label{sec:t-like}
Let us now show Proposition \ref{prop lowr bds}:
\begin{proof}
We argue by contradiction.

Define the maximal domain of extension $\Omega_{Max}$ by iterative application of Proposition \ref{extn pseudo cvx}
to produce an expanding sequence of pseudo-convex domains  $\Omega_n$. $\Sigma_{Max}$ will be the corresponding Papapetrou surface.

Consider these in the  $(3+1)$ picture.  We first claim  that we cannot have $\Z$ becoming zero in some point in $\partial\Om_{Max}$ with the span
${\rm Span}(\T,\Z)$ remaining time-like.
This follows from the Lemma:

\begin{lemma}[Nonvanishing of the projected rotation]
\label{lem:projected-rotation-nonvanishing}
Let \((Q,h)\) be a smooth Lorentzian three-manifold and \(G\) a smooth
auxiliary Riemannian metric. Let \(\widetilde Z\) be a timelike Killing
field on an open set \(\Omega\subset Q\), with integrable orthogonal
distribution and complete flow satisfying \(\Phi^{\widetilde Z}_{2\pi}
=\operatorname{Id}\) on \(\Omega\). If \(p\in\partial\Omega\) and
\(|\widetilde Z|_G\) is bounded on \(\Omega\) near \(p\), then
\[
 \liminf_{\Omega\ni q\to p}|\widetilde Z(q)|_G>0 .
\]
\end{lemma}
\begin{proof}
Put \(H=\sqrt{-h(\widetilde Z,\widetilde Z)}\) and use the connection
and gradient of \(h\). The Killing equation and orthogonal integrability
give
\[
 \nabla_{\widetilde Z}\widetilde Z=H\operatorname{grad}H,
 \qquad
 \nabla_U\widetilde Z=U(\log H)\widetilde Z
 \quad (U\perp\widetilde Z).
\]
Indeed, the restriction of \(h(\nabla_U\widetilde Z,V)\) to the
orthogonal planes is both skew by the Killing equation and symmetric by
integrability. Since the flow preserves \(h\) and \(H\), it preserves
\(\operatorname{grad}H\). Thus along each orbit
\[
 \nabla_{\widetilde Z}\nabla_{\widetilde Z}\widetilde Z
 =H\nabla_{\operatorname{grad}H}\widetilde Z
 =\lambda^2\widetilde Z,\qquad
 \lambda^2=h(\operatorname{grad}H,\operatorname{grad}H)\ge0 ,
\]
where \(\lambda\) is constant along that orbit.

Choose a relatively compact \(G\)-ball \(B_{2r}(p)\) in a chart admitting
a function with timelike gradient, with \(|\widetilde Z|_G\) bounded on
\(\Omega\cap B_{2r}(p)\). For \(q\in\Omega\cap B_{r/2}(p)\), the orbit
\(\gamma(t)=\Phi_t^{\widetilde Z}(q)\) must leave this ball by time
\(2\pi\), since the chart contains no closed timelike curve.
Stop at \(t_*\le2\pi\) when its \(G\)-length first reaches \(r\).

Along the full parametrized orbit take a parallel Lorentz-orthonormal
frame, initially chosen from a smooth local frame. Let \(u(t)\) be the
time component of \(\dot\gamma(t)\) in this frame, with sign chosen so
that \(u>0\) on \(\mathbb R\). Then \(u''=\lambda^2u\).
On \([0,t_*]\) the frame and
its inverse have uniform bounds by the parallel transport equation
and the length bound \(r\). Timelikeness therefore gives
\(C^{-1}u\le|\dot\gamma|_G\le Cu\), with \(C\) independent of \(q\).

For \(\lambda>0\), integration of the scalar equation gives
\[
 r\le C\int_0^{t_*} u(t)\,dt
 =C\,\frac{u(0)+u(t_*)}{\lambda}\tanh(\lambda t_*/2).
\]
The endpoint values are uniformly bounded by hypothesis, so
\(\lambda\le C_0\) uniformly. Since \(u>0\) on \(\mathbb R\), both
coefficients of \(e^{\lambda t}\) and \(e^{-\lambda t}\) are nonnegative.
For \(\lambda=0\), positivity on \(\mathbb R\) forces \(u\) to be constant.
In either case \(u(t)\le e^{C_0t}u(0)\) for \(t\ge0\). Hence
\[
 r\le 2\pi C e^{2\pi C_0}u(0)
 \le 2\pi C^2 e^{2\pi C_0}|\widetilde Z(q)|_G ,
\]
as required.
\end{proof}
\begin{remark}
On the regular stationary quotient where \(\mathcal{X}>0\), circularity
gives the required integrability. Under the hypotheses above, if \(q_j\to p\) and \(H(q_j)\to0\),
a subsequence of \(\widetilde Z(q_j)\) converges in local coordinates
to a nonzero null vector. No bound on \(\nabla\widetilde Z\) is used.
\end{remark}

In view of this Lemma, if we have a sequence of points $Q_n\in\Omega_{Max}$ for which
$H(Q_n)\to 0$
and $Q_n\to Q_*\in {\cal E}^{2+1}$ this means that $\tZ$
must (sub-)converge to a \emph{non-zero} null vector at $Q_*$. We use this to obtain our contradiction:
We will then show that $\partial\Om_{Max}$ contains a complete totally geodesic (and thus smooth) 2-dimensional hypersurface.

First, let us note that $\Sigma_{Max}$ enjoys a  global p-convexity,  which we explain: Given any point $P\in \Sigma_{Max}$ there exists a continuous outward expanding  family of outward p-convex curves $c_t\subset \Sigma_{Max}$, $t\in [q,w]$ with $c_0$ being $\partial\Omega_{\cal H}\bigcap \Sigma_{Max}$ and $P\in c_w$. We call such a family of curves a continuous p-convex ``sweep-out''.

\begin{lemma}
 Assume $c_t, t\in [q,w]$ is a continuous p-convex sweep-out.
Then each $c_t$ is globally p-convex.
 \end{lemma}

\begin{proof}
 Choose any point $P\in c_t$ and any supporting vector $v$ of $c_t$
 at $P$.  Consider the supporting p-curve $p_v(P,s)$ and assume that this curve with $\pr\Sigma$ at some first time $s_*>0$.
 Then there exists a smaller $t_*\in (0,T)$ such that for all $t<t_*$  $c_{t}\bigcap p_v(P,[0,s_*])=\emptyset $, and
 $c_{t}\bigcap p_v(P,[0,s_*])\ne\emptyset $. Let us consider a point $Q\in c_{t}\bigcap p_v(P,[0,s_*])$, and let $\vec{V}$ be the tangent vector to
 $ p_v(P,[0,s_*])$ at $Q$.

 Then the tangent vector $\vec{V}$ must be a supporting vector for $c_{t_*}$ at $Q$: If this were not true, then it must be tranverse to any supporting vector of $c_{t_*}$ at $Q$.
 But this would contradict the fact that $c_{t}\bigcap p_v(P,[0,s_*])=\emptyset $ for all $t<t_*$.

 But now if $V$ is a supporting vector, then $p_v(P,[0,s_*])$ should lie \emph{inside} $\bigcup_{t\le t_*}c_t$. This is clearly a contradiction.

\end{proof}

Using the compactness of ${\cal E}^{2+1}$ away from its boundary, we can consider the points $\tilde{Q}_n\in\Sigma_{Max}=\Sigma_{\Omega_{Max}}$
which arise from $Q_n$ by flowing along ${\tZ}$ until they hit $\Sigma_{Max}$.  Consider a sequence of maximally
extended supporting p-curves at $\tilde{Q}_n$, which will live in $\Sigma_{Max}$ since $\Sigma_{Max}$ is globally p-convex;
call them $c_n(s), s\in [-m_1^n, m_2^n]$.
Consider the lifts of these p-curves $\mathcal S_n={\rm Lift}_{{\tZ}}[c_n]$.
 These surfaces are time-like and must lie entirely in $\Om_{Max}$.  This means that any sequence
 of points $Y_n\in \mathcal S_n$ that converge to some point $Q\in{\cal E}^{2+1}$
 as $n\to\infty$ must lie entirely in
 $\overline{\Om_{Max}}$.
Now,  if ${\rm lim}_{n\to\infty} {\tZ}(Q_n)$ becomes null,  we may pass to a subsequence to points $Q_n$ so
that the tangent planes $T_{Q_n}\mathcal S_n$ converge to a  2-plane $\Pi$ at $Q_*$.
$\Pi$ must be null,  with its null direction being ${\tZ}(Q_*)$.  Consider a complementary
(space-like) direction $\nu\in \Pi$ at $Q_*$; this must be
 the limit of ${\tZ}$-normal space-like vectors $\nu(Q_n)$ at $Q_n$,  since the space-like geodesics
 $\gamma_{\nu(Q_n)}$ originating from $\nu(Q_n)$ must lie entirely in $\Omega_{Max}$.
 Consider the space-like geodesics $\gamma_{\nu(Q_*)}$
 emanating from $\nu(Q_*)$ at $Q_*$.
These space-like geodesics lie in the limit of the surfaces  $\mathcal S_n\subset\overline{\Omega_{Max}}$; thus
 the space-like geodesic $\gamma_\nu(Q_*)$ lies in $\overline{\Om_{Max}}$.  So there exists a complete null totally geodesic surface $\mathcal S_*\subset\pr\Om_{Max}$, on which $\tZ$ is null (but not zero).
 We note that the surface $\mathcal S_*$ is achronal,  and embedded.

This now leads to a contradiction, via the following Lemma in the 3+1-picture

\begin{lemma}[Nonexistence of complete invariant null hypersurfaces]
\label{lem:no-complete-invariant-null-hypersurface}
Let $({\mathcal M}^{3+1},g)$ be a smooth, time-oriented,
four-dimensional spacetime with an asymptotically flat end.
Let $\mathcal D$ be its domain of outer communications.
Assume that:
\begin{enumerate}
    \item $\mathcal D$ is globally hyperbolic;
    \item there is a complete stationary Killing field $T$
    approaching a time translation at infinity, and a global
    stationary splitting
    \[
        \mathcal D\simeq\mathbb R\times\Sigma_0,
        \qquad T=\partial_t,
    \]
    where $\Sigma_0$ is a spacelike Cauchy hypersurface;
    \item the null convergence condition holds:
    \[
        \operatorname{Ric}_g(L,L)\ge0
        \qquad\text{for every null vector }L.
    \]
\end{enumerate}
In particular, the last condition holds under  the dominant energy condition.

Then $\mathcal D$ contains no nonempty smooth embedded
$T$-invariant null hypersurface $S$, without boundary, which
is totally geodesic and complete for its induced affine
connection.

Here completeness means that every  geodesic
initially tangent to $S$ is defined for all affine parameters
and remains in $S$. No assumption on the presence or not of an  event horizon
 is made.
\end{lemma}

This Lemma will rule out the ${\cal S}_*$ that we have derived.

\begin{proof}
Suppose such a hypersurface $S$ exists and set
$\mathcal K=\overline S^{\,\mathcal D}$.
By completeness and total geodesicity, any sequence
$p_j\in S$ converging to $p\in\mathcal K$, with
$T_{p_j}S\to\Pi$, gives
\[
 \exp_p(\Pi\cap B_\varepsilon(0))\subset\mathcal K
\]
for sufficiently small $\varepsilon>0$.
The limiting null hyperplane $\Pi$ is unique, since otherwise
transverse intersection of two limiting disks would imply
transverse intersection of the approximating disks in $S$,
contradicting embeddedness.

Thus $\mathcal K$ is a union of pairwise disjoint,
$T$-invariant, totally geodesic null leaves.
By continuous dependence of geodesics on their initial data,
every maximally extended null geodesic in $\mathcal D$
initially tangent to a leaf remains in $\mathcal K$.

Hence $\mathcal K$ is an invariant quasi-horizon in the
sense of \cite[Definition~2.3]{ChruscielGalloway},
contradicting \cite[Theorem~2.5]{ChruscielGalloway}.
\end{proof}

This completes the proof of Proposition \ref{prop lowr bds}.

\end{proof}

\medskip

Now, combining Propositions \ref{prop lowr bds}, \ref{extn pseudo cvx}, \ref{foln extension},
\ref{extension prop} we derive our Theorem \ref{thm1}.

\subsection{Theorem \ref{thm1} implies Theorem \ref{thm2} and Corollaries \ref{cor1}, \ref{cor2}.}

To obtain  Theorem \ref{thm2} let us enumerate by ${\cal H}^+_i\bigcup{\cal H}^-_i$,
$i=1,\dots,n_{\rm H}$ the connected components of the event horizon. All of them are assumed to be bifurcating
from smooth disconnected  2-spheres ${\cal B}_i$.  Each of these has its own ergoregion ${\cal E}_i$ to which
Theorem \ref{thm1} can be applied.  We  note that for any of the ergoregions ${\cal E}_i$ already our first extension of $\Z_i$ off of ${\cal H}^+_i\bigcup{\cal H}^-_i$ extends to an open neighborhood of the complement of ${\cal E}_i$.

Using the analyticity of the vacuum metric where $\T$ is time-like,  we can obtain that these rotational Killing fields $\Z_i$ extend to ${\cal E}^c$.

We then have:

\begin{lemma}[Uniqueness of the rotation on the common timelike exterior]
\label{lem:unique-rotation-timelike-exterior}
Let $(\mathcal M^{3+1},g)$ be a smooth stationary spacetime with
stationary Killing field $T$. Set $\mathcal{X}=g(T,T)$, and let $\mathcal U$
be the connected component of $\{\mathcal{X}<0\}$ containing the chosen
asymptotically flat end. Assume that the stationary flow on
$\mathcal U$ is complete, approaches a time translation at infinity,
and that $(\mathcal U,g)$ satisfies the asymptotic hypotheses of
\cite[Theorem~1.1]{BeigChrusciel}, including timelike ADM
four-momentum.

Let $Z_1,Z_2$ be Killing fields on $\mathcal U$, each commuting
with $T$ and generating an effective isometric circle action of
 period $2\pi$ on $\mathcal U$. Suppose there exists
$p\in\partial\mathcal U$ such that
\[
\mathcal{X}(p)=0,
\qquad
g^{-1}(d\mathcal{X},d\mathcal{X})(p)>0.
\]
Then there is a single sign $\sigma\in\{-1,1\}$ such that
\[
Z_2=\sigma Z_1\qquad\text{throughout }\mathcal U.
\]
\end{lemma}

\begin{proof}
By \cite[Theorem~1.2]{BeigChrusciel}, the identity component of
the isometry group of $(\mathcal U,g)$ is either
$\mathbb R\times U(1)$ or $\mathbb R\times SO(3)$.
Every circle subgroup projects trivially to the $\mathbb R$ factor.
Consequently, if $Z_2\ne\pm Z_1$, the two fields generate distinct
circle subgroups of $SO(3)$. Their infinitesimal generators and
their bracket span $\mathfrak{so}(3)$. Since $T$ commutes with
both fields, it commutes with this $SO(3)$ action.

Put $\tau=T^\flat$. The principal $SO(3)$ orbits are two-spheres,
as seen near infinity. At each point of a principal orbit, the
isotropy group rotates its tangent plane. Hence the invariant
one-form $\tau$ annihilates that plane and descends to the
two-dimensional principal orbit space. It follows that
$\tau\wedge d\tau=0$ on the principal stratum and, by density,
throughout $\mathcal U$.

Now $\mathcal L_T\tau=0$ and $\iota_T\tau=\mathcal{X}$, so Cartan's formula
gives $\iota_Td\tau=-d\mathcal{X}$. Contracting the preceding identity with
$T$ yields
\[
0=\iota_T(\tau\wedge d\tau)=\mathcal{X}\,d\tau+\tau\wedge d\mathcal{X}
\qquad\text{on }\mathcal U.
\]
Since $g$ and $T$ are smooth at $p$, this identity holds at $p$
by continuity. As $\mathcal{X}(p)=0$, it gives $\tau(p)\wedge d\mathcal{X}(p)=0$.
Moreover, $d\mathcal{X}(p)\ne0$ implies $T(p)\ne0$, since
$d\mathcal{X}(V)=2g(\nabla_VT,T)$. Thus $d\mathcal{X}(p)$ is proportional to the
nonzero null covector $\tau(p)$, contradicting
$g^{-1}(d\mathcal{X},d\mathcal{X})(p)>0$.
\end{proof}

This then implies that $({\cal M}^{3+1},g)$ admits a unique rotational Killing field $\Z$  throughout.
This shows Theorem \ref{thm2}.

Now,  if there is \emph{only one} component of the bifurcate event horizon,  we derive that
$({\cal M}^{3+1},g)$ is isometric to a subextremal Kerr exterior by invoking the Carter-Robinson theorem
\cite{Carter, Robinson, CC}.  This shows Corollary \ref{cor1}.
If there are multiple connected components of the bifurcate,  subextremal rotating  event horizon,  we invoke \cite{HKWX} to
derive that so such black hole can exist, proving Corollary \ref{cor2}.
\medskip

In Section~\ref{sec:matter-extension} we consider how the argument for extending rotational symmetry applies to Einstein--matter systems with arbitrary cosmological constant.

\section[Extension of symmetry for general $\Lambda$ and uniqueness for $\Lambda=0$]{Extension of symmetry for general $\Lambda$\\and uniqueness for $\Lambda=0$}\label{sec:matter-extension}
We will show here in brief how the arguments presented above  for the existence of the rotational symmetry throughout the
ergoregion and ultimately the entire space-time extend  in a straightforward way
to cover the Einstein equations coupled to suitable matter fields in the presence of any cosmological constant, $\Lambda$

\begin{equation}\label{eq:einstein-matter-general}
\begin{cases}
\displaystyle
\operatorname{Ric}_{\mu\nu}(g)
-\frac12 R(g)\,g_{\mu\nu}
+\Lambda g_{\mu\nu}
=8\pi {\mathsf T}_{\mu\nu}[g,\MatterField],\\[6pt]
\mathcal{E}_{g}(\MatterField)=0,
\end{cases}
\end{equation}
where $\mathcal{E}_{g}(\MatterField)=0$ denotes the matter field equations
and $\Lambda$ is the cosmological constant.
The stress-energy tensor satisfies
\begin{equation}
\nabla^\mu {\mathsf T}_{\mu\nu}=0.
\end{equation}

For $\Lambda=0$, we also obtain black hole uniqueness for the matter models satisfying the hypotheses of Theorem~\ref{gen thm}.
 Regarding the extension of symmetry argument, we recall the steps that were followed:

 \begin{enumerate}
 \item Assuming the non-degeneracy of the bifurcate event horizon and its rotation,  one derives the existence of a formal
  jet of a second Killing field tangent to  the bifurcate horizon,  which satisfies the Killing equation to any order (as allowed by the metric).

\item This formal jet of a Killing field is extended to a genuine Killing field in an open neighborhood
$\Omega_{\cal H}$ of the bifurcate horizon ${\cal H}$.

 \item Further extensions of $\Z$ to larger and larger domains require the Proposition \ref{extension prop}
  which can be summarized as
 $\T$-conditional pseudo-convexity of a $\T$-invariant time-like hypersurface $Y$ into the side $Y^+$,  \emph{and} the existence of a Killing field
 on the side $Y^-$ implies the local extension of $\Z$ into $Y^+$,  locally.  Call this the ``symmetry extension by pseudo-convexity step''.  One then needs to foliate the entire ergoregion by such hypersurfaces.

 \item The existence of a pseudo-convex foliation $\{Y_{z}\}$  is based on a combination of three elements.
The main one is the favorable sign of the null curvature component $R_{N\nu N\nu}$ in the projected picture.  To bring this to conclusion
we also relied on the Papapetrou splitting of the space-time,  and the totally geodesic surfaces that it provides.
This allowed us to construct strips of extension for $\tZ$ of definite thickness in $\{X\ge3\delta_*\}$,
using the distance function of the projected metric on the Papapetrou
surfaces.  A key link was the relation of the p-convexity coefficient $\Psi$ with the geodesic curvature of the p-curve on the Papapetrou
 surface. In particular keeping $\Psi$ bounded ensured some bounds on the geodesic curvature of the smooth curves $c_i$ inside any $Y_{z}$.

 \item The sign of $R_{N\nu N\nu}$ and the construction of suitable Jacobi fields for $\Psi,\widetilde{\Psi}$ and $\Psi_{\delta_*}$ extrinsic curvatures  is what allowed us to extend
 piecewise smooth p-convex surfaces by a definite amount, by preserving the ${\cal C}^2$ bounds
  of the smooth portions, at the cost of introducing angles between the smooth parts.
  The fact that these angles are \emph{favorable} for p-convexity is a direct reflection of the sign of $R_{N\nu N\nu}$
  in the reduced Einstein equations.

 \item To join all this together, it was necessary to perform a special construction of
 p-convex curves near the boundary of the ergoregion $\pr{\cal E}$.
 This step uses condition~\eqref{eq:exterior-ergosurface},
 namely $g^{-1}(d\mathcal{X},d\mathcal{X})\ne0$ on
 $\{\mathcal{X}=0\}\cap\mathcal D$.

 \item For Theorem \ref{thm2} at the very end we invoke the Carter-Robinson theorem to derive that $({\cal M}^{3+1}, g)$ is isometric to
 Kerr  for vacuum in $\Lambda=0$.
 \end{enumerate}

We briefly describe how these steps are affected by the presence of matter fields and $\Lambda\ne 0$.

\begin{enumerate}
\item The main goal is to construct a rotational vector field $\Z$ which annihilates the metric \emph{and} the matter fields throughout the black hole exterior.
So $\Z$ is  a true symmetry of the space-time metric \emph{and} the matter present.

\item The existence of a formal jet is not affected by $\Lambda\ne 0$. It is however affected by the types of matter allowed. Indeed,  even the formal jet can fail to exist
even just on the bifurcate horizon,  for certain matter models like complex Klein-Gordon, see  \cite{ChodoshShlapentokhRothman2017}.  We identify below \emph{some} types of matter field for which
the existence of a jet of a $\Z$ annihilating $g$ \emph{and} the matter fields is possible on the bifurcate horizon.

\item Once this has been attained, the extension of the symmetry step  in the presence of pseudo-convexity or $\T$-conditional pseudo convexity
just carries over, for a suitable class of matter fields of wave type. The most effective method to do this is using the techniques in \cite{IK-JAMS}. This is sketched below in section \ref{sec:extn}.

\item This brings us to the challenge of constructing a pseudo-convex foliation of $\cal E$.  Here also the two requirements of the Papapetrou splitting
and the favorable sign of $R_{N\nu N\nu}$ \emph{persist}.  In fact the presence of a matter field even \emph{strengthens} the favorable sign of
$R_{N\nu N\nu}$,  while $\Lambda\ne 0$ does not affect this term at all.
{
The Papapetrou splitting persists provided that the matter
fields inherit both symmetries and their stress-energy tensor
satisfies the circularity conditions
\[
\T^\flat\wedge\Z^\flat\wedge\mathsf{T}(\T,\cdot)=
\T^\flat\wedge\Z^\flat\wedge\mathsf{T}(\Z,\cdot)=0
\]
wherever the rotational Killing field $\Z$ has been
constructed. We assume these conditions throughout.
}
The upshot is that the construction of piecewise ${\cal C}^2$
foliations that cover a uniform width  at each step
carries over essentially verbatim:  Given that this step requires only the geometry of the space-time,
the only difference is due to the the presence of the stress-energy tensor
in the first variation equations for $K_{NN}$ via this extra term; imposing the dominant energy condition,
given the apriori assumed bounds on the smoothness of the matter fields, the changes
required are minimal, and obvious.

\item The special treatment of the collar neighborhood of $\pr{\cal E}$ remains as it was.
There is no effect of the matter fields beyond adding some extra terms in the
expansions  in Lemma \ref{KNN Ric asymptotics} and Remark \ref{Dir-val-lin},
which are controlled under the same exterior ergosurface
hypothesis~\eqref{eq:exterior-ergosurface}.

\begingroup
\begin{remark}\label{rem:quasi-horizon-lambda}
For $\Lambda\ne0$, ruling out a null limit of $\operatorname{span}\{T,Z\}$
in Proposition~\ref{prop lowr bds} requires a generalization of the
Chru\'sciel--Galloway theorem \cite[Theorem~2.5]{ChruscielGalloway}
used in Lemma~\ref{lem:no-complete-invariant-null-hypersurface}.
The cosmological term drops out of the null convergence condition.
We retain the stationary splitting with $T=\partial_t$ and $t$ a time function.

For $\Lambda<0$, instead of asymptotic flatness we assume a smooth,
globally hyperbolic conformal completion of the exterior with timelike
conformal infinity, compact spacelike constant-$t$ cuts and $T$ timelike there.

For $\Lambda>0$, one needs to impose a genuine additional assumption.
In the globally hyperbolic exterior, one must assume the existence of a
stationary timelike cylinder $\mathcal T$ separating the spatially compact
ergoregion from the cosmological horizon, with
$\mathcal K\subset I^+(\mathcal T)\cap I^-(\mathcal T)$.
The compact spacelike cuts of $\mathcal T$ will be assumed to have strictly
negative future and past inward null expansions. In both cases one would
adapt the time-of-flight argument using
\cite[Proposition~3.3]{ChruscielGallowaySolis}. We do not perform this here.
\end{remark}
\endgroup

\item For the final classification we restrict to $\Lambda=0$. Once rotational symmetry has been
established, we apply the no-hair theorems of Section~\ref{sec:nohair} under the hypotheses stated there.
The scalar fields and sigma-model maps are then constant, and the Proca field, if present, vanishes.
Only the Maxwell field can contribute to the stress-energy tensor. The vacuum and electrovacuum uniqueness theorems then identify the exterior with Kerr and Kerr--Newman, respectively.
\end{enumerate}

We put down the results needed for the formal jet of a symmetry on the horizon, for the extension of symmetry, for the positivity
of the reduced Einstein equations and
for Carter-Robinson type theorems in the next subsections.
\medskip

The culmination of these is the theorem:

\begin{theorem}
\label{gen thm}
\begingroup
Consider a smooth stationary solution of the Einstein--matter
equations on $(\mathcal M^{3+1},g)$ with $\Lambda=0$, stationary Killing
field $T$ and a connected, nondegenerate, rotating bifurcate event
horizon. With $\mathcal{X}=g(T,T)$, assume that
\[
 g^{-1}(d\mathcal{X},d\mathcal{X})\ne0
 \qquad\text{on }\{\mathcal{X}=0\}\cap\mathcal D ,
\]
where $\mathcal D$ is the open domain of outer communications, excluding
the event horizon. Assume further that
$\mathcal E=\{p\in\mathcal D:\mathcal{X}(p)>0\}$ is connected and contains
the event horizon in its closure.\par
\endgroup

 Assume further that the matter fields fall under the classes identified in the three sections \ref{sec:extn},
\ref{sec:jet}, \ref{sec:nohair}
 below.
In particular the matter field is such so that:

\begin{enumerate}
\item One can derive the jet of a rotational Killing field on ${\cal H}^+\bigcap {\cal H}^-$ which annihilates both the jet of the space-time metric and the jet of the matter fields.

\item The local extension of symmetry across a $\T$-conditionally pseudo-convex hyprsurfaces for both the metric and the matter fields holds.

\item One has a Carter-Robinson (or ``no hair'') theorem for this matter model in the presence of \emph{both} a stationary Killing field $\T$ and a rotational Killing field $\Z$ which commutes with $\T$.
 \end{enumerate}

Then the space-time metric  $({\cal M}^{3+1}, g)$ is isometric to a Kerr or Kerr-Newman exterior.
\end{theorem}

Under the geometric hypotheses above, the first two conditions suffice to extend $\Z$
throughout the exterior of a single black hole. The third condition enters only in the classification of the exterior.
For $\Lambda<0$, identifying the exterior with Kerr--AdS or Kerr--Newman--AdS would require
an analogue of the Carter--Robinson theorem with appropriate boundary conditions at conformal
infinity. We are not aware for such a theorem.

In the remainder of this section we will provide the ingredients needed to show the above, based on the proof of theorems
\ref{thm1}, \ref{thm2} and their Corollaries.  The steps needed were listed just above.  Let us first note that regardless of the matter field, one can obtain the existence of the Hawking Killing field on a non-degenerate horizon in  stationary space-time.

 Let ${\cal H}^+$ and ${\cal H}^-$ denote the future and past event
horizons of a regular stationary vacuum black hole, and let $\T$ be
the stationary Killing field. Under the usual hypotheses of the area
theorem, each component of ${\cal H}^+$ and ${\cal H}^-$ is
non-expanding. This conclusion holds before one constructs the Hawking
Killing field or establishes axisymmetry; see \cite[Sec.~4.3]{CC}.

Indeed, fix a component of ${\cal H}^+$ and choose a compact spacelike
cross-section $S$ whose stationary translates foliate the horizon
towards the future. Let $\ell$ be a future-directed null generator.
Along $S$ write
\[
\T=\alpha\ell+Y,\qquad \alpha>0,\qquad Y\in TS.
\]
If $q$ denotes the induced metric on $S$, the null expansion is
$\theta_\ell=\tfrac12\operatorname{tr}_q{\cal L}_\ell g$.
Taking the trace over $TS$ of the Killing equation gives
\[
0=\tfrac12\operatorname{tr}_q{\cal L}_{\T}g
  =\alpha\theta_\ell+\operatorname{div}_S Y.
\]
Since $S$ is closed, integration yields
\[
\int_S\alpha\theta_\ell\,dA_q=0.
\]
The area theorem gives $\theta_\ell\geq0$ on ${\cal H}^+$.
As $\alpha>0$, it follows that $\theta_\ell=0$ pointwise on $S$,
and hence on its stationary translates. The same argument with the
time orientation reversed gives vanishing expansion on ${\cal H}^-$.

This argument applies for either sign of the cosmological constant,
since $\operatorname{Ric}(\ell,\ell)=\Lambda g(\ell,\ell)=0$ in
Einstein vacuum. For an affinely parametrized generator in four
spacetime dimensions, the Raychaudhuri equation then gives
\[
0=\ell(\theta_\ell)
  =-\tfrac12\theta_\ell^2-|\sigma_\ell|_q^2
   -\operatorname{Ric}(\ell,\ell)
  =-|\sigma_\ell|_q^2.
\]
Thus the shear also vanishes, and the full null second fundamental
form vanishes on both ${\cal H}^+$ and ${\cal H}^-$.

 Now,  \emph{for certain matter fields} this can be upgraded to the existence of a jet of a symmetry on a bifurcate horizon, which annihilates not the metric and the matter fields \emph{on the bifurcate horizon}:

\subsection{Rotational symmetry of matter jets on a bifurcate event horizon. }\label{sec:jet}

\newcommand{\jet}{j^\infty_{\HH}}
\newcommand{\doi}[1]{\href{https://doi.org/#1}{doi:\,#1}}

Write $\HH=\HH^+\cup\HH^-$ and $\BB=\HH^+\cap\HH^-$. For a spacetime tensor $Q$, the notation $\jet Q=0$ means that $\nabla^k Q|_{\HH}=0$ for every $k\geq0$, including derivatives transverse to the horizon (for spacetimes of finite regularity it shoudl mean until the derivatives are defined). For maps and bundle sections the same condition on their infinitesimal variations can be read in local coordinates and frames.

\begin{theorem}
Let $(\mathcal M,g)$ be a smooth connected time-oriented four-dimensional stationary spacetime. Suppose its event horizon has a smooth nondegenerate bifurcate component with compact bifurcation sphere $\BB\simeq S^2$. Assume the stationary Killing field $T$ has complete, nonperiodic flow, preserves each branch, and satisfies $T|_{\BB}\not\equiv0$. Consider the portions of $\HH^\pm$ ruled by null generators issuing from $\BB$. Assume the matter fields are smooth through $\BB$.

{For the application of this theorem to the global
extension of rotational symmetry when $\Lambda\ne0$, we impose in addition
the hypotheses of Remark~\ref{rem:quasi-horizon-lambda}.}

Then there is a rotational Killing jet $Z$ on $\HH$. Its restriction to $\BB$ generates an effective circle action of period $2\pi$, it commutes with $T$, and
\[
                            \jet(\Lie_Z g)=0 .
\]
Near $\BB$ it admits a smooth representative with $2\pi$-periodic flow.

\smallskip\noindent\textup{(i) Stationary matter.}
The same $Z$ satisfies $\jet(\Lie_Z\MatterField)=0$ for every smooth tensor field $\MatterField$ invariant under $T$ near $\HH$. In fact, for tensors it suffices that $\jet(\Lie_T\MatterField)=0$. This includes, simultaneously, the following stationary fields:
\begin{itemize}
\item real and neutral complex Klein--Gordon fields with smooth potential, real scalar multiplets, and wave maps into a Riemannian target with smooth potential;
\item source-free Maxwell fields, Abelian field strengths of arbitrary degree, and massive real Proca one-forms;
\item a neutral scalar coupled to Maxwell via any smooth positive kinetic coefficient $a(\phi)$, including $a=1$ and $a=e^{-2\alpha\phi}$, when $T\phi=0$ and $\Lie_T F=0$.
\end{itemize}
For a charged Einstein--Maxwell--Klein--Gordon field, assume that $T$ lifts to a symmetry of the smooth $U(1)$ connection and the charged section. Then $Z$ also has an infinitesimal lift preserving their horizon jets. In a local gauge with
 $D={\rm d}-iqA$, there exists a real $\chi_Z$ with
\[
 \jet(\Lie_ZA-{\rm d}\chi_Z)=0,\qquad
 \jet(Z\Phi-iq\chi_Z\Phi)=0,\qquad \jet(\Lie_ZF)=0 .
\]
The period asserted above is that of the spacetime rotation.

\smallskip\noindent\textup{(ii)Matter  Inheriting its stationarity from the metric.}
Suppose the Einstein equations hold and that the indicated field is the sole matter source with its standard minimally coupled Lagrangian. The matter-stationarity hypothesis can be dropped for
\begin{enumerate}
\item one canonical minimally coupled real scalar, with any smooth potential;
\item one real source-free Abelian field strength of degree $1$, $3$, or $4$;
\item one free real Proca one-form of strictly positive mass.
\end{enumerate}
For Proca, the conclusion concerns its full horizon jet. For a single source-free Maxwell two-form, \textup{(i)} also applies whenever a separate inheritance theorem supplies $\Lie_TF=0$, as in asymptotically flat electrovacuum under the hypotheses of \cite[Sec.~3 and Thm.~5.1]{CNTV}.
\end{theorem}

{\bf Note:} the explanation in the proof below covering al the long list of matter fields listed is
AI-generated.  This is the one part of the paper where the author just wishes to list this text, without verifying all claims.

\begin{proof}
\emph{The return map.}
The restriction of $T$ is a nonzero Killing field of the Riemannian sphere $(\BB,\gamma)$. It has a zero, at which its differential generates a nontrivial rotation of the tangent plane. Since a connected-manifold isometry is determined by its value and differential at one point, $T|_{\BB}$ has a least positive period $P$. The isometry $I=\exp(PT)$ fixes $\BB$ pointwise. On the two normal null lines its differential acts by $c$ and $c^{-1}$, with $c>0$. The factor is constant because $dI$ preserves the normal connection and that connection preserves each null line. If $c=1$, the first jet of $I$ at any point of $\BB$ would be the identity. Then $I$ would be the identity on spacetime, contradicting nonperiodicity.

Use the normal exponential map of $\BB$, writing $(x,u,v)$ for the base point and the two null normal coordinates. Equivariance of the exponential map gives
\[
 I(x,u,v)=(x,cu,c^{-1}v),\qquad
 {D_{\rm b}}=u\partial_u-v\partial_v,\qquad
 Z=\frac{P}{2\pi}\left(T-\frac{\log c}{P}{D_{\rm b}}\right).
\]
The boost field ${D_{\rm b}}$ is independent of the choice of ordered null frame. The flow of $T$ preserves these null lines and commutes with ${D_{\rm b}}$. The time-$2\pi$ map of $Z$ is thus the identity as a germ along $\BB$, and $Z|_{\BB}=(P/2\pi)T|_{\BB}$. Shrinking the tube around the compact sphere gives a circle action.

\emph{Jets on both branches.}
If $I$ preserves a tensor jet, each transverse coefficient $h(u)=\partial_v^j Q_{\boldsymbol\alpha}(x,u,0)$ satisfies $h(cu)=c^k h(u)$ for an integer $k$ depending on the indices and $j$. Use the inverse return if necessary so $c>1$. At $u=0$ Taylor expansion allows only the term of degree $k$ if $k\ge0$, and no term otherwise. The remainder $r$ is flat at zero. For any integer $n>\max(k,0)$ and all positive integers $p$,
\[
 |r(u)|=c^{pk}|r(c^{-p}u)|\le C_n |u|^n c^{p(k-n)}.
\]
Taking $p\to\infty$ gives $r=0$. Every such coefficient is therefore invariant with its weight under the \emph{continuous} boost. Interchanging $u,v$ gives the same conclusion on the other sheet. Thus $\jet(\Lie_{{D_{\rm b}}} Q)=0$. Apply this to $g$ and every stationary matter jet. For a map use target coordinates. On either branch the contracting iterates along an affine null generator take any point into the tube about $\BB$. The inverse iterates propagate the jets consistently to the whole ruled branch. In particular the induced screen metric has weight zero and is constant along the affine generators, so both null second fundamental forms vanish.

For the charged field, identify the bundle along normal rays by radial parallel transport from $\BB$. The lifted return preserves the connection and covers the identity on $\BB$, so its fiber action there is a constant element of $U(1)$ on the connected sphere. In radial frames the same element acts over the whole ray. The local connection form then has the ordinary tensor weights. The scalar coefficient equation acquires a constant factor $\eta$ with $|\eta|=1$. If $\eta\ne1$ no Taylor degree is allowed and the same flat-remainder estimate gives $h=0$. For $\eta=1$ the original argument applies. Lift ${D_{\rm b}}$ by keeping the radial fiber identification fixed and combine it with the given lift of $T$ in the displayed formula for $Z$. This proves (i).

\emph{One real scalar or form.}
Set $w=T\phi$. The Lie derivative of the trace-reversed Einstein equation is
\[
 {\rm d} w\otimes{\rm d}\phi+{\rm d}\phi\otimes{\rm d} w+V'(\phi)w\,g=0 .
\]
The first two terms have rank at most two. Hence $V'(\phi)w=0$ and ${\rm d} w=0$ wherever ${\rm d}\phi\ne0$. On the interior of the critical set $w=0$, and continuity gives ${\rm d} w=0$ everywhere. At a maximum of $\phi|_{\BB}$, tangency of $T$ gives $w=0$. This handles even a constant potential. See also \cite{Smolic}. For form degree $1$ or $3$, the trace-reversed stress determines $\alpha\otimes\alpha$, where $\alpha=F$ or $\alpha=*F$. It determines the real one-form up to sign at each nonzero point. Continuity of the stationary flow fixes the sign. A source-free four-form is a constant multiple of the volume form.

\emph{One real Proca field.}
Let $F_{\rm P}={\rm d} B$ with $\nabla^aH_{ab}=m_{\rm P}^2B_b$ and $m_{\rm P}>0$. On either branch let $L$ be an affine null generator and $e_A$ an orthonormal screen frame. Raychaudhuri's equation and the Einstein equation give
\[
 0=\mathsf T(L,L)=\sum_{A=1}^2 F_{\rm P}(L,e_A)^2+m_{\rm P}^2 B(L)^2 .
\]
At $\BB$ both generator conditions apply. Let $b=B|_{T\BB}$, $E=F_{\rm P}(L,\underline L)$ for $g(L,\underline L)=-1$, and $M=*_{\gamma}{\rm d} b$. The angular stress is
\[
 \mathsf T_{AB}=\tfrac12(E^2+M^2)\gamma_{AB}
       +m_{\rm P}^2\bigl(b_A b_B-\tfrac12|b|_\gamma^2\gamma_{AB}\bigr).
\]
The positive eigendirection and eigenvalue of its trace-free part recover $b$ up to sign where $b$ is nonzero. The stationary flow thus preserves $b$, then $M$, and by the trace also $E^2$ and $E$. Here $E$ is independent of the rescaling of the normalized null pair.

Set $C=\Lie_T B$ and $G={\rm d} C$. Since $B(L)=F_{\rm P}(L,e_A)=0$, Cartan's identity shows that the pullback of $B$ to a sheet is the pullback of $b$ under projection along its generators. This projection commutes with the stationary flow. Hence $C$ pulls back to zero on each sheet, and at $\BB$ it vanishes as a full covector. Invariance of $E$ gives $G(L,\underline L)=0$ at $\BB$. On a sheet $G(L,e_A)=0$, so $\iota_L(*G)$ pulls back to zero. The pullback of $*C$ also vanishes. As $T$ is Killing, $C$ solves the linear Proca equation. Pulling ${\rm d} *G=\pm m_{\rm P}^2 *C$ back to the sheet and using Cartan's identity transports the pullback of $*G$ as zero from $\BB$. Consequently $G(L,n)=0$ for a complementary null normal $n$ with $g(L,n)=-1$.
There $C=kL^\flat$. From $\operatorname{div}C=0$ and $G(L,n)=0$ one obtains
\[
 2(\nabla_L C)(n)=\sum_A(\nabla_{e_A}C)(e_A)=k\theta_L=0 .
\]
Since $L$ is affine this gives $Lk=0$, with zero corner value. Thus $C$ vanishes as a spacetime covector along both sheets. Finally it solves the homogeneous wave equation
$\nabla^a\nabla_a C_b=\Ric_b{}^a C_a+m_{\rm P}^2 C_b$.
In double-null coordinates its successive transverse derivatives obey transport equations along each generator. When all lower derivatives vanish, the equation is homogeneous and the corner value is zero because the transverse coordinate line there lies in the other sheet. Induction gives $\jet C=0$. This uses the characteristic transport equations only; for the intersecting-null-hypersurface method see \cite{Rendall}. Now apply (i).
\end{proof}

\noindent\emph{Relation to published rigidity theorems.}
In vacuum, Alexakis--Ionescu--Klainerman \cite{AIK-GAFA} obtain a genuine commuting rotation in an open neighborhood of the bifurcation sphere.
Hollands--Ishibashi \cite[Sec.~3, (57) and (62)]{HI} give the all-orders horizon equations for stationary scalar multiplets and Maxwell fields with scalar-dependent kinetic matrix. R\'acz \cite[Corollaries 5.2 and 6.1]{Racz} treats several coupled systems with stationary matter or an adapted stationary gauge. In pure electrovacuum Yu \cite[Theorem 1.2]{Yu} obtains an actual rotational Killing field on a full neighborhood of $\BB$ and proves $\Lie_ZF=0$ there when $\Lie_TF=0$. Section~3 of \cite{CNTV} discusses the exceptional null Maxwell case with variable duality rate. The Proca conclusion in (ii) is the horizon calculation given above.

\begin{remark}[Failure under metric stationarity alone]
Chodosh--Shlapentokh-Rothman \cite[Theorem 1.1 and Sec.~11.1]{ChodoshShlapentokhRothman2017} construct smooth asymptotically flat rotating black holes with nondegenerate bifurcate event horizons and a neutral complex massive scalar of the form
\[
 \Phi=e^{i(m\varphi-\omega t)}\psi,\qquad m\ne0,\qquad \omega=m\Omega_{\rm ang} .
\]
For their axial Killing field $Z_0$, the horizon generator satisfies $(T+\Omega_{\rm ang} Z_0)\Phi=0$, whereas $Z_0\Phi=im\Phi$ is nonzero where the horizon amplitude is nonzero. This also rules out a different rotation. The amplitude is positive off the axis on $\BB$ and vanishes at the poles. In a regular corotating azimuthal coordinate the phase winds $m$ times. Thus the real differential of $\Phi|_{\BB}$ has rank two on an open set where the amplitude varies.   Writing $\Phi=\phi^1+i\phi^2$ gives the same failure for a two-real-scalar multiplet with quadratic potential and for a flat two-dimensional sigma-model target with that potential.
\end{remark}
Having listed the fields for which inheritance of symmetry on the horizon can be derived (either
\emph{assuming} or \emph{deriving} that the fields themselves enjoy the stationarity assumption) we proceed to study whether the rotational symmetry \emph{on the horizon} (both for the metric and the matter fields)  can be extended to the entire spacetime.

The main tool is now an extension of symmetry for Einstein-Matter, across pseudo-convex (and $\T$-conditionally pseudo-convex) hypersurfaces. Again this is true ro \emph{certain} types of matter.  We discuss this next.

\subsection{Extension of symmetry for Einstein-Matter systems,  general $\Lambda$. }\label{sec:extn}
\newtheorem*{extension}{Local extension theorem}
\newcommand{\Rm}{\operatorname{Riem}}
\newcommand{\PsiT}{\mathcal T}
\newcommand{\MD}{\mathfrak D}

\begin{extension}
Let $(\mathcal M,g,\MatterField)$ be a smooth solution of the Lorentzian
Einstein--matter equations near $p$, with tensorial matter fields $\MatterField$.
Assume that $\Rm(g)$ and $\MatterField$ belong to a finite list $\PsiT$ of
spacetime tensors natural in $g,\MatterField$ and their covariant derivatives,
and that each member of this list satisfies
\begin{equation}\label{eq:closed}
  \Box_g\PsiT_A=\mathcal F_A(g,\PsiT,\nabla\PsiT),
  \qquad \Box_g=\operatorname{tr}_g\nabla^2,\qquad 1\le A\le N .
\end{equation}
Each $\mathcal F_A$ is a smooth pointwise function of the displayed
arguments, equivariant under changes of frame. There are no prescribed
background fields on spacetime.

Let $T=\{\rho=0\}$ be a smooth timelike hypersurface through $p$,
with $d\rho(p)\ne0$, and put $\OO=\{\rho<0\}$. Assume $\OO$ is strictly
null-convex at $p$ in the sense that
\begin{equation}\label{eq:convex}
  \nabla^2\rho(V,V)<0
  \quad\text{for every }0\ne V\in T_p L\text{ with }g(V,V)=0 .
\end{equation}
If $\Lie_Zg=0$ and $\Lie_Z\MatterField=0$ for a smooth vector field $Z$ on
$\OO$, then $Z$ has a unique extension as a germ at $p$ satisfying both
identities in a full neighborhood of $p$.
\end{extension}

\begin{proof}
\emph{The Jacobi extension.}
Choose a congruence of affinely parametrized geodesics transverse to
$\Sigma$ with tangent $L$ and $L\rho(p)>0$. Shrink to a flow box in
which each geodesic crosses a common section contained in $\OO$. Use
the given $(Z,\nabla_LZ)$ on this section as initial data for
\begin{equation}\label{eq:jacobi}
   \nabla_L\nabla_L Z=R(L,Z)L,
   \qquad R(X,Y)=[\nabla_X,\nabla_Y]-\nabla_{[X,Y]} .
\end{equation}
The local flow of a Killing field takes affinely parametrized geodesics
to affinely parametrized geodesics. Hence the original field is Jacobi
along each such curve, and ODE uniqueness shows that the extension
agrees with $Z$ on the known side.

\emph{Geometric transport.}
Following Ionescu--Klainerman \cite[Sec.~2.1]{IK-JAMS}, set
$\pi=\Lie_Zg$ and solve for a two-form $\omega$, initially zero, by
\[
  \nabla_L\omega_{ab}=\pi_{ac}\nabla_bL^c-\pi_{bc}\nabla_aL^c .
\]
Define
\[
  B_{ab}=\tfrac12(\pi_{ab}+\omega_{ab}),\qquad
  \dot B=\nabla_L B,\qquad
  P_{abc}=\nabla_a\pi_{bc}-\nabla_b\pi_{ac}-\nabla_c\omega_{ab}.
\]
For a covariant tensor $S$, let $B\odot S$ denote the sum over its
slots of the action $S_{\ldots i\ldots}\mapsto
B_i{}^j S_{\ldots j\ldots}$. Use the negative dual action on upper indices.
Put
\[
  \MD S=\Lie_Z S-B\odot S,\qquad
  \UU_A=\MD\PsiT_A,\qquad {\cal W}_{\rm R}=\MD\Rm,\qquad {\cal J}_{\rm tr}=(B,\dot B,P).
\]
Here ${\cal W}_{\rm R}$ is one of the components of $\UU$. The transport identities
of \cite[Lemmas~2.6--2.7]{IK-JAMS} give
\begin{equation}\label{eq:transport0}
  \nabla_L{\cal J}_{\rm tr}=C_1{\cal J}_{\rm tr}+C_2{\cal W}_{\rm R}
\end{equation}
for smooth bundle maps $C_1,C_2$ determined by the background geometry
and $L$. These identities follow from \eqref{eq:jacobi}, curvature
commutation and the uncontracted Bianchi identity, so they hold with
arbitrary Ricci tensor. Commuting \eqref{eq:transport0} once with
$\nabla$ adds only terms linear in $\nabla L\otimes\nabla {\cal J}_{\rm tr}$ and
$R(L,\cdot){\cal J}_{\rm tr}$, besides the derivative of its right-hand side. Thus for
$\VV=({\cal J}_{\rm tr},\nabla {\cal J}_{\rm tr})$,
\begin{equation}\label{eq:transport}
  |\nabla_L\VV|\le C\bigl(|\VV|+|{\cal W}_{\rm R}|+|\nabla {\cal W}_{\rm R}|\bigr).
\end{equation}
All inequalities use a fixed positive definite norm in a relatively
compact coordinate neighborhood.

\emph{Commuting the matter equations.}
The tensorial construction enters here. The operator $\MD$ is a
derivation commuting with contractions, and $\MD g=0$ since
$B_{ab}+B_{ba}=\pi_{ab}$. For a covariant tensor $S$, write
$I=(i_1,\ldots,i_k)$ and let $I(s:j)$ replace $i_s$ by $j$. Then
\begin{equation}\label{eq:commute}
  (\MD(\nabla S))_{aI}
  =\nabla_a(\MD S)_I-B_a{}^j\nabla_j S_I
   -\tfrac12\sum_{s=1}^k P_{i_s b a}\,g^{bj}S_{I(s:j)} .
\end{equation}
Indeed, lowering the upper index of the connection variation gives
\[
 g_{jc}(\Lie_Z\nabla)^c{}_{ai}
 =\tfrac12(\nabla_a\pi_{ij}+\nabla_i\pi_{aj}-\nabla_j\pi_{ai})
 =\nabla_a B_{ij}+\tfrac12 P_{ija}.
\]
The term $\nabla_a B_{ij}$ cancels when one differentiates
$\MD S=\Lie_Z S-B\odot S$. This cancellation allows the same
commutator to be used for tensors of every rank, including the matter
tensors. Applying \eqref{eq:commute} twice and tracing yields
\begin{equation}\label{eq:commwave}
 |[\MD,\Box_g]S|
 \le C_S\bigl(|B|+|\nabla B|+|P|+|\nabla P|\bigr),
\end{equation}
where $C_S$ depends on $S,\nabla S,\nabla^2S$ and $g$. In particular,
the potential second derivatives of $B$ have combined with the
derivative of $\Lie_Z\nabla$ into $\nabla P$. This is precisely the
derivative controlled by commuting the transport equations once.

To see why a smooth nonlinear $\mathcal F_A$ also commutes in the
required sense, write $\MD=\nabla_Z+D\odot$ with
$D_{ab}=\nabla_a Z_b-B_{ab}$ skew. The $\nabla_Z$ term obeys the chain
rule in a parallel frame. The $D\odot$ term obeys the same rule by
infinitesimal frame equivariance. Since $\MD g=0$, we obtain
\[
  \MD\mathcal F_A
  =(\partial_{\PsiT}\mathcal F_A)[\UU]
    +(\partial_{\nabla\PsiT}\mathcal F_A)[\MD(\nabla\PsiT)] .
\]
Equation \eqref{eq:commute} bounds the last argument by
$C(|\nabla\UU|+|B|+|P|)$. Applying $\MD$ to \eqref{eq:closed} and
using \eqref{eq:commwave} therefore gives
\begin{equation}\label{eq:wave}
  |\Box_g\UU|\le C\bigl(|\UU|+|\nabla\UU|+|\VV|\bigr).
\end{equation}

\emph{Unique continuation.}
On $\OO$, the flow of $Z$ preserves $g,\MatterField$ and hence every natural
tensor $\PsiT_A$. Also $\pi=\omega=0$ there, so $\UU=\VV=0$.
In a smooth local frame the lower-order connection terms are absorbed
by the right-hand sides of \eqref{eq:transport} and \eqref{eq:wave}.
Since \eqref{eq:convex} holds and $L\rho(p)\ne0$, the wave--transport
unique-continuation lemma \cite[Lemma~2.10]{IK-JAMS} applies to
the components of $(\UU,\VV)$. Its Carleman argument goes back to
\cite[Lemma~3.4 and Appendix~A]{AIK-GAFA}. Consequently both collections
vanish near $p$. Now $B=0$ gives $\pi=0$, and
$\UU_{\MatterField}=\MD\MatterField=0$ gives $\Lie_Z\MatterField=0$. Any other Killing extension
has the same Jacobi data on the interior section, so it coincides with
$Z$ after shrinking the neighborhood.
\end{proof}

We next list some matter fields that fulfill the requirements of the theorem.

\subsubsection*{Matter fields that are covered by the above class.}
Suppose the matter field is a spacetime tensor (or a finite collection
of tensors) and the equations take the form
\[
   \Ric=Q(g,\MatterField,\nabla\MatterField),\qquad
   \Box_g\MatterField=F(g,\MatterField,\nabla\MatterField)
\]
with smooth natural $Q,F$. Then \eqref{eq:closed} holds for
\[
   \PsiT=(\Rm,\MatterField,\nabla\MatterField,\nabla^2\MatterField).
\]
Indeed, the curvature wave equation involves quadratic curvature terms
and contractions of $\nabla^2\Ric$. Substitution of $Q$ uses at most
$\nabla^3\MatterField$. To commute the matter equation twice, observe that for
any tensor $S$ the commutator $[\Box_g,\nabla]S$ consists of
$\Rm*\nabla S$ and $(\operatorname{div}\Rm)*S$, where $*$ denotes
metric contractions. The contracted Bianchi identity expresses
$\operatorname{div}\Rm$ in terms of $\nabla\Ric$. Hence the only
second derivative of curvature arising in $[\Box_g,\nabla^2]\MatterField$
is of the form $\nabla\operatorname{div}\Rm$, expressible through
$\nabla^2 Q$. The highest orders left are $\nabla\Rm$ and
$\nabla^3\MatterField$, both first derivatives of the displayed collection.

This criterion covers minimally coupled scalar multiplets with smooth
potentials, including Klein--Gordon fields, and wave maps in a local
target chart. For a free massive Proca one-form the divergence constraint
reduces its equation to a rough wave equation with an algebraic Ricci
term, to which one substitutes $Q$. For a source-free Maxwell field
$F$, $\Ric$ is algebraic in $F$ and $\Box_g F=\Rm*F$, so
$(\Rm,F,\nabla F)$ already closes. In this case the extension theorem
was proved by Giorgi \cite[Theorem~1.1]{Giorgi-extension}. The same
choice of tensors works for a minimally coupled source-free Abelian
form with the standard quadratic kinetic term, by the Weitzenb\"ock
formula for differential forms.
For a gauge connection, a lift of the symmetry and a gauge-covariant
commutator argument are required to obtain the corresponding statement.

\paragraph{Matter models covered by the extension argument.}
Write $\Box_g=\nabla^a\nabla_a$ and use signature $(-,+,+,+)$.
Each of the following matter systems is coupled to the Einstein
equation with its standard stress--energy tensor. Assume that the
known side of the hypersurface is $\T$-conditionally  null-convex and that the
Killing field $Z$ preserves the matter fields on that side.

\begin{enumerate}
\item \emph{Real Klein--Gordon fields.}
For a real scalar field $\phi$ of mass $m\geq 0$ with smooth
self-interaction potential $U$, the equation is
\[
   (\Box_g-m^2)\phi=U'(\phi).
\]
This includes the free massive Klein--Gordon equation ($m>0$, $U=0$)
and the massless scalar wave equation ($m=0$, $U=0$).
The symmetry condition is $Z\phi=0$.

\item \emph{Neutral complex Klein--Gordon fields.}
For $\Phi=\phi_1+i\phi_2$, a smooth phase-invariant potential
$\tfrac12m^2|\Phi|^2+\tfrac12W(|\Phi|^2)$ gives
\[
   (\Box_g-m^2)\Phi=W'(|\Phi|^2)\Phi .
\]
The symmetry condition is $Z\Phi=0$, equivalently
$Z\phi_1=Z\phi_2=0$.

\item \emph{Interacting scalar multiplets and nonlinear sigma models.}
A finite collection of real scalars may have a smooth joint potential
$V$, with $\Box_g\phi^I=\partial_I V(\phi)$.
More generally, for a wave map into a fixed Riemannian target
$(\mathcal N,{G_{\rm tar}})$, the equations with potential are
\[
   \Box_g\phi^I+
   \Gamma^I{}_{JK}({G_{\rm tar}})(\phi)\,\nabla_a\phi^J\nabla^a\phi^K
   ={G_{\rm tar}}^{IJ}(\phi)\,\partial_J V(\phi).
\]
The symmetry condition is $d\phi(Z)=0$.

\item \emph{Maxwell fields, Abelian forms, and massive Proca fields.}
For a source-free Maxwell field, or more generally an Abelian
field strength with the standard quadratic kinetic term, the equations
are $dF=0$ and $d(*_gF)=0$, and the symmetry condition is
$\mathcal L_ZF=0$.
For a free Proca one-form $B$ of mass $m_{\rm P}>0$, the equations are
\[
    F_{\rm P}=dB,\qquad \nabla^a (F_{\rm P})_{ab}=m_{\rm P}^2 B_b.
\]
They imply $\nabla^a B_a=0$. The symmetry condition is
$\mathcal L_ZB=0$.

\item \emph{Neutral scalar--Maxwell systems, including dilaton coupling.}
Let $a(\phi)>0$ and $V(\phi)$ be smooth. The matter Lagrangian
\[
   -\tfrac12\nabla_a\phi\,\nabla^a\phi
   -V(\phi)-\tfrac14a(\phi)F_{ab}F^{ab}
\]
gives
\[
   dF=0,\qquad
   \nabla_a\!\left(a(\phi)F^{ab}\right)=0,\qquad
   \Box_g\phi=V'(\phi)+\tfrac14a'(\phi)F_{ab}F^{ab}.
\]
Taking $a=1$ and $V(\phi)=\tfrac12m^2\phi^2$ gives the neutral
Einstein--Maxwell--Klein--Gordon system. Taking
$a(\phi)=e^{-2\alpha\phi}$ gives a direct dilaton coupling.
In both cases one assumes $Z\phi=0$ and $\mathcal L_ZF=0$.

\item \emph{Charged Einstein--Maxwell--Klein--Gordon.}
There is also a gauge-covariant version for an electrically charged
complex scalar. In a local trivialization, put $F=dA$ and
$D_a=\nabla_a-iqA_a$. With scalar kinetic term
$-\tfrac12\overline{D_a\Phi}D^a\Phi$, the equations are
\[
 \begin{aligned}
   (D^aD_a-m^2)\Phi &=W'(|\Phi|^2)\Phi,\\
   \nabla^a F_{ab}
     &=q\,\operatorname{Im}\!\left(\Phi\,\overline{D_b\Phi}\right).
 \end{aligned}
\]
Here one assumes that $Z$ lifts to a symmetry of the connection and
the charged field. In the chosen trivialization this means that there
is a real function $\chi$ on the known side such that
\[
   \mathcal L_Z A=d\chi,\qquad Z\Phi=iq\chi\Phi .
\]
It is this lifted symmetry that extends across the hypersurface.

\end{enumerate}

\medskip

One next needs the reduced Einstein equations with matter that satisfy the dominant energy condition.  In particular we will see that  the favourable
sign of $R_{N\nu N\nu}$ in the projected picture is only enhanced in the presence of matter:

\subsection{The reduced Einstein equations in the presence of a matter field.}
\begin{lemma}[Null positivity of the reduced Ricci tensor]
Let $(\mathcal M,g)$ be a smooth, oriented, time-oriented
four-dimensional Lorentzian manifold, of signature $(-,+,+,+)$,
satisfying
\[
\operatorname{Ric}_g-\frac12 R_g g+\Lambda g
   =8\pi\mathsf T,
\]
where $\mathsf T$ satisfies the dominant energy condition.
Let $T$ be a Killing field which is spacelike on an open set $U$,
and set
\[
\mathcal{X}=g(T,T)>0.
\]
On the local space of orbits of $T$, define
\[
q=\gamma=g-\mathcal{X}^{-1}T^\flat\otimes T^\flat,
\qquad
h=\mathcal{X}q.
\]
Let $\omega$ denote the twist one-form,
\[
\omega_\alpha
 =\epsilon_{\alpha\beta\gamma\delta}
   T^\beta\nabla^\gamma T^\delta.
\]
For a vector $A$ on the quotient, denote its lift orthogonal to $T$
by ${A^{\rm hor}}$, and define
\[
\operatorname{Ric}_g^\perp(A,B)
   :=\operatorname{Ric}_g({A^{\rm hor}},{B^{\rm hor}}).
\]

Then
\[
\boxed{
\operatorname{Ric}_h
 =
 \frac{d\mathcal{X}\otimes d\mathcal{X}+\omega\otimes\omega}{2\mathcal{X}^2}
 +\operatorname{Ric}_g^\perp
 +\frac{\operatorname{Ric}_g(T,T)}{\mathcal{X}^2}\,h.
}
\]
In particular, for every $h$-null vector $N$,
\[
\boxed{
\operatorname{Ric}_h(N,N)
 =
 \frac{(N\mathcal{X})^2+\omega(N)^2}{2\mathcal{X}^2}
 +8\pi\,\mathsf T({N^{\rm hor}},{N^{\rm hor}})
 \ge
 \frac{(N\mathcal{X})^2+\omega(N)^2}{2\mathcal{X}^2}
 \ge0.
}
\]
The dominant energy condition can be replaced by the null energy
condition.
\end{lemma}

\begin{proof}
Put $r=\sqrt {\mathcal{X}}$, so that $h=r^2q$. Let $D$ be the Levi--Civita
connection of $q$, and write
\[
\Box_q r=q^{ab}D_aD_b r,
\qquad
|\omega|_q^2=q^{ab}\omega_a\omega_b.
\]
Here $|\omega|_q^2$ denotes a Lorentzian contraction and is not
assumed nonnegative.

The standard Killing reduction identities give
\[
\operatorname{Ric}_q
 =
 \operatorname{Ric}_g^\perp
 +r^{-1}D^2r
 +\frac{1}{2r^4}
   \bigl(\omega\otimes\omega-|\omega|_q^2q\bigr)
\]
and
\[
\Box_q r
 =
 -\frac{|\omega|_q^2}{2r^3}
 -\frac{\operatorname{Ric}_g(T,T)}{r}.
\]
These identities follow from the Killing equation and the Ricci
commutation identity; they do not require the vacuum equations
or closedness of the twist.

Since the quotient has dimension three, the conformal
transformation $h=r^2q$ gives
\[
\operatorname{Ric}_h
 =
 \operatorname{Ric}_q
 -r^{-1}D^2r
 +2r^{-2}dr\otimes dr
 -r^{-1}(\Box_qr)\,q.
\]
Substituting the preceding identities, the Hessian terms and
the terms proportional to $|\omega|_q^2q$ cancel. Hence
\[
\operatorname{Ric}_h
 =
 \operatorname{Ric}_g^\perp
 +2r^{-2}dr\otimes dr
 +\frac{\omega\otimes\omega}{2r^4}
 +\frac{\operatorname{Ric}_g(T,T)}{r^2}\,q.
\]
Using $\mathcal{X}=r^2$ and $h=\mathcal{X}q$ proves the asserted tensor identity.

If $h(N,N)=0$, its horizontal lift satisfies
\[
g({N^{\rm hor}},{N^{\rm hor}})
 =q(N,N)=\mathcal{X}^{-1}h(N,N)=0.
\]
Consequently, contracting the Einstein equations with
${N^{\rm hor}}$ twice yields
\[
\operatorname{Ric}_g({N^{\rm hor}},{N^{\rm hor}})
 =8\pi\,\mathsf T({N^{\rm hor}},{N^{\rm hor}}),
\]
because both the scalar-curvature term and the cosmological
term vanish in this contraction. The formula for
$\operatorname{Ric}_h(N,N)$ follows.

Finally, the dominant energy condition implies the null energy
condition. Indeed, for every future-directed timelike vector $v$,
the vector
\[
J=-\mathsf T^\sharp(v)
\]
is future-directed causal or zero. Thus
\[
\mathsf T(v,v)=-g(J,v)\ge0.
\]
Approximating a future-directed null vector $k$ by
future-directed timelike vectors and using continuity gives
\[
\mathsf T(k,k)\ge0.
\]
The same conclusion holds for past-directed null vectors.
Applying this to ${N^{\rm hor}}$ proves the claimed inequalities.
\end{proof}

Now,  for the matter fields that staisfy \emph{both} propoerties (the existence of the full jet of  asymmetry
on a nondegenerate horizon \emph{and} the extension of symmetry result when coupled with Einstein), we
can extend to the ergoregion of a single-black hole stationary space-time with the allowed stationary
matter present.  To obtain the analogue of theorem \ref{thm2}
on needs a no-hair theorem for stationary \emph{and} axi-symmetric solutions of the Einstein-matter
system, with the matter inheriting both symmetries.  We next discuss the settings where such a theorem is
known:

\subsection{No-hair theorems in the presence of symmetry-inheriting matter. }\label{sec:nohair}

\newtheorem*{nohair}{Theorem}

\begin{nohair}
Let ${\cal D}$ be the domain of outer communications of a smooth, four-dimensional,
asymptotically flat, $I^+$-regular black hole solving the Einstein equations
with $\Lambda=0$. Use $I^+$-regularity in the sense of
\cite[Def.~2.1]{CCH}. Suppose ${\cal D}$ admits a complete stationary Killing field
$T$, unit timelike at infinity, and a commuting axial Killing field $Z$
generating an effective $2\pi$-periodic action with regular axis. Assume
that $\operatorname{span}\{T,Z\}$ is timelike off the axis in ${\cal D}$.
Suppose the event horizon is connected and is a Killing horizon of
\[
   \chi=T+\Omega_{\rm ang} Z,\qquad \Omega_{\rm ang}\ne0,\qquad
   \nabla_\chi\chi=\kappa_H\chi,\qquad \kappa_H\ne0 .
\]

Allow an ordinary Maxwell two-form $F$ satisfying ${\rm d} F={\rm d}{\star F}=0$,
including $F\equiv0$. All fields are smooth at the horizon and axis. Assume
that each matter field $\MatterField$ satisfies $\Lie_T\MatterField=\Lie_Z\MatterField=0$ throughout
${\cal D}$. At infinity take $F=O(r^{-2})$. For scalars assume
$\Phi-\Phi_\infty=O(r^{-1})$ and $\partial\Phi=O(r^{-2})$ in asymptotically
Cartesian coordinates and a target chart. Suppose the additional matter
content is one of the following. All couplings to gravity are minimal and
the Maxwell field couples to the additional matter only through the metric.

\begin{enumerate}
\item \textbf{Electrovacuum.} There is no additional field \cite{CCH}.
\item \textbf{Canonical neutral scalars.} A real multiplet $\Phi$ has flat
target, canonical kinetic term, and potential $V$ with
$V(\Phi_\infty)=0$, $\nabla V(\Phi_\infty)=0$, and
\[
    (\Phi-\Phi_\infty)\cdot\nabla V(\Phi)\ge0
    \quad\text{on the field range}.
\]
This includes free real and complex Klein--Gordon fields of mass $\mu\ge0$.
For a complex field, both real components inherit both symmetries
\cite{Bekenstein,GJ}.
\item \textbf{Ungauged sigma models.} A map $\Phi$ into a Riemannian
target $(\mathcal N,{G_{\rm tar}})$ has Lagrangian
$-\tfrac12\operatorname{tr}_g\Phi^*{G_{\rm tar}}-V(\Phi)$.
Either $V\equiv0$, or $V(\Phi_\infty)=0$, ${\rm d} V(\Phi_\infty)=0$, and
$\Hess_{{G_{\rm tar}}} V\ge0$ on the field range. The target may have arbitrary sectional
curvature \cite{Heusler,YD}.
\item \textbf{Noncanonical real scalars.} The Lagrangian is a smooth
$P(\phi,X_\phi)$, where $X_\phi=-\tfrac12 g^{-1}({\rm d}\phi,{\rm d}\phi)$ and
$P(\phi_\infty,0)=P_\phi(\phi_\infty,0)=0$. Throughout the field range,
$P_{X_\phi}>0$ and
$(\phi-\allowbreak \phi_\infty)P_\phi\le0$ \cite{GJ}.
\item \textbf{Free neutral Proca field.} A real one-form $B$ satisfies
\(\nabla_a({\rm d}B)^{ab}=m_{\rm P}^2B^b\), with \(m_{\rm P}>0\).
Assume circularity, i.e.\ $\{T,Z\}^{\perp}$ is integrable off the axis
in ${\cal D}$, and sufficient decay at infinity, for instance
$B,\nabla B=o(r^{-2})$ in an asymptotically inertial frame \cite{BL}.
\end{enumerate}

Then throughout ${\cal D}$ every scalar or sigma-model map equals its asymptotic
value, and the Proca field, when present, vanishes. The exterior is the
subextremal Kerr--Newman exterior with ADM mass $M$, angular momentum $J$,
and Maxwell charges $Q_{\rm e},Q_{\rm m}$. For $Q_{\rm e}=Q_{\rm m}=0$ it is
the subextremal Kerr exterior. In particular a free scalar of positive mass
vanishes identically.
\end{nohair}

\subsubsection{Justification and references}
For the canonical multiplet the multiplier $\Phi-\Phi_\infty$ gives the
integrand $|d\Phi|_g^2+(\Phi-\Phi_\infty)\cdot\nabla V$.
For $P(\phi,X_\phi)$ the corresponding integrand is
$P_{X_\phi}|d\phi|_g^2-(\phi-\phi_\infty)P_\phi$. The squared gradients are
nonnegative because the fields are constant along the timelike Killing
two-planes. Integrate over a stationary time slab.

The contributions from the two spacelike boundary
hypersurfaces cancel by stationarity,
the horizon flux vanishes since $\Lie_\chi\Phi=0$, and the stated decay
removes the flux at infinity. Each nonnegative integrand vanishes,
so the field is constant. These identities hold in the presence of an independent
Maxwell field \cite{Bekenstein,GJ}.

For the sigma model with potential, the map equation gives
\[
  \Box_g(V\circ\Phi)
  =\operatorname{tr}_g\!\big(\Phi^*\Hess_{{G_{\rm tar}}} V\big)
    +|\operatorname{grad}_{{G_{\rm tar}}} V|_{{G_{\rm tar}}}^2 .
\]
Both terms are nonnegative. The same flux argument gives
$\operatorname{grad}_{{G_{\rm tar}}} V=0$ on the image and hence
$V\circ\Phi=V(\Phi_\infty)=0$. The problem reduces to Heusler's
harmonic-map theorem, including its Maxwell extension
\cite[concluding paragraph]{Heusler}. See also \cite[Secs.~5.4--5.5]{YD}.

For Proca alone the vanishing theorem is \cite[Sec.~III]{BL}. The case with
an independent Maxwell field follows from the same identity. Indeed,
invariance and the Maxwell equations make $F(T,Z)$ and $(\star F)(T,Z)$
constant, and both vanish on the axis. For a unit timelike observer in
the Killing plane perpendicular to $Z$, the electric and magnetic fields
therefore have zero component along $e=Z/|Z|$. Thus
${\mathsf T}^{\rm EM}(e,e)=(|E|^2+|B|^2)/(8\pi)\ge0$. The Maxwell tensor is
trace-free, so its contribution to $\Ric(Z,Z)$ in
\cite[Eq.~(44)]{BL} has the required sign. Once the additional matter
stress tensor vanishes, the exterior classification in every case follows
from \cite[Thm.~3.2]{CCH}.

\begingroup
\subsubsection{Matter models with hairy black holes:}

For suitable matter models, there exist black holes which are \emph{both}
stationary and axisymmetric and whose matter fields inherit both symmetries
(up to gauge where appropriate), but whose exterior metrics are neither
Kerr nor Kerr--Newman. All these examples have $\Lambda=0$.
We present some rigorous derivations and some numerical results.

\paragraph{Rigorous existence and explicit examples.}
\emph{Einstein--Yang--Mills.}
Smoller, Wasserman and Yau~\cite{SWY} proved that for every prescribed
horizon radius $r_H>0$ there exist infinitely many asymptotically flat,
static, spherically symmetric black holes in four-dimensional $SU(2)$
Einstein--Yang--Mills theory. These \emph{coloured black holes} have a
nontrivial, purely magnetic Yang--Mills field outside the horizon, yet
their Yang--Mills charges at infinity vanish. Compare any one of these solutions with
Schwarzschild of the same ADM mass. Both have $J=0$ and vanishing gauge
charges, but their exterior metrics differ since the Yang--Mills stress
tensor is nonzero for the coloured black hole.

The connection is stationary and inherits the rotational symmetries up to
gauge. The dominant energy condition holds since, in an orthonormal basis
of $\mathfrak{su}(2)$ for an invariant inner product, the stress tensor
is a sum of Maxwell stress tensors. Thus symmetry inheritance and the
dominant energy condition alone do not imply a no-hair theorem.
The static solutions have $\Omega_{\rm ang}=0$. We next give explicit
rotating examples, still in $3+1$ dimensions with $\Lambda=0$.

\emph{The G\"urses--G\"ursey metrics.}
Replace the Kerr mass $M$ by $m(r)$~\cite{GursesGursey}, for instance
$Me^{-\ell/r}$~\cite{GhoshKerr} or
$M(r/(r+\ell))^3$~\cite{MaedaRotating}. For fixed $0<|a|<M$ and
sufficiently small $\ell>0$, the outer horizon $r=r_+$ persists.
The effective source is an anisotropic fluid with density $\rho>0$,
radial pressure $p_r=-\rho$ and two equal transverse pressures $p_\perp$.
For either profile, substitution in
\cite[Eqs.~(4.2a)--(4.2b)]{BeltracchiGondolo} gives
$0<1-p_\perp/\rho\le 4\ell/r_+<1$ for $r\ge r_+$.
Hence the dominant energy condition holds and
$R_g=16\pi(\rho-p_\perp)>0$, excluding Kerr--Newman.
The geometry determines these stresses without specifying independent
fluid equations.

\emph{Einstein--Maxwell--dilaton.}
Consider the action
\[
 \frac{1}{16\pi}\int
 \big(R_g-2\nabla_a\phi\,\nabla^a\phi
       -\mathcal A(\phi)F_{ab}F^{ab}\big)\,d\mu_g,
 \qquad \mathcal A(\phi)=e^{-2\alpha\phi}.
\]
The scalar and Maxwell terms both satisfy the dominant energy condition.
The direct coupling of $\phi$ to $F$ falls outside the hypotheses of the
preceding no-hair theorem. At $\alpha=\sqrt{3}$ the equations arise by
dimensional reduction of the five-dimensional vacuum Einstein equations.
Frolov, Zelnikov and Bleyer~\cite{FrolovZelnikovBleyer} adjoined a flat
fifth direction to Kerr, applied a boost along it and reduced to four
dimensions. The resulting electrically charged rotating black holes have
a nonconstant dilaton, with
\[
 T\phi=Z\phi=0,\qquad \mathcal L_TF=\mathcal L_ZF=0.
\]
Since the dilaton gradient is spacelike wherever it is nonzero in the
exterior, the trace identity $R_g=2\nabla_a\phi\,\nabla^a\phi$
distinguishes these metrics from Kerr--Newman.

This is an example of \emph{secondary hair}. For fixed $\phi_\infty$,
the mass and electric charge determine the leading asymptotic coefficient
of the dilaton in this family. More generally, for $0\le\alpha^2\le3$,
Yazadjiev~\cite{YazadjievEMD} proved that, under his hypotheses including
analyticity and a connected nondegenerate horizon, there is at most one
rotating black hole solution for prescribed horizon interval length in
the orbit space, angular momentum, electric and magnetic charges and
$\phi_\infty$. This uniqueness statement allows a nonconstant dilaton.

\emph{Kerr--Sen.}
Sen~\cite{SenHair} obtained rotating charged black holes by applying a
charging transformation to Kerr in the four-dimensional low-energy
theory of the heterotic string. The dilaton $\Phi$, the Maxwell field
$F=dA$ and the three-form $H_3=dB_2-\tfrac14 A\wedge F$ inherit both
Killing symmetries. In the Einstein frame the matter Lagrangian is
\[
 -\tfrac12\nabla_a\Phi\nabla^a\Phi
 -\tfrac18 e^{-\Phi}F_{ab}F^{ab}
 -\tfrac1{12}e^{-2\Phi}(H_3)_{abc}(H_3)^{abc}.
\]
Each term satisfies the dominant energy condition. For the three-form
this follows by taking its Hodge dual, a one-form with the same
algebraic stress tensor.

\paragraph{Numerical constructions.}
\emph{Rotating Einstein--Yang--Mills black holes.}
Kleihaus, Kunz and Navarro-L\'erida~\cite{KKNRotating} constructed
stationary, axisymmetric families which approach the static coloured
black holes above as the angular momentum tends to zero. The rotating
solutions carry a non-Abelian electric charge. The connection inherits
the axial symmetry up to a gauge transformation.

\emph{Scalarized Kerr--Newman black holes.}
In the scalar--Maxwell action above, set $\mathcal A(\phi)=e^{\beta\phi^2}$
with $\beta>0$. Since $\mathcal A(0)=1$ and $\mathcal A'(0)=0$,
Kerr--Newman with $\phi=0$ remains a solution.
Guo, Wang, Wu and Yang~\cite{GuoScalarized} also found rotating charged
solutions with a nonconstant real scalar inheriting both symmetries.
The positive coupling preserves the dominant energy condition.
To see where the preceding multiplier argument fails, take
$\phi_\infty=0$ and use the scalar equation to obtain
\[
 \nabla_a(\phi\nabla^a\phi)
 =|\nabla\phi|_g^2+\tfrac14\phi\,\mathcal A'(\phi)F_{ab}F^{ab}.
\]
The second term can be negative where the electric field dominates,
even though $\phi\,\mathcal A'(\phi)\ge0$.

\emph{Counterrotating horizons.}
For $\mathcal A(\phi)=e^{-2\alpha\phi}$ with $\alpha>\sqrt{3}$,
Kleihaus, Kunz and Navarro-L\'erida~\cite{KKNCounter} found black holes
carrying both electric and magnetic charges for which the horizon angular
velocity and the total angular momentum have opposite signs,
$J\Omega_{\rm ang}<0$. Their dilaton has the opposite sign convention.
For Kerr--Newman, $J\Omega_{\rm ang}>0$ whenever $J\ne0$.

\emph{Black holes surrounded by a fluid torus.}
In these examples a vacuum region separates the horizon from the matter.
Ansorg and Petroff~\cite{AnsorgPetroffRings} solved the coupled
Einstein--Euler equations for a black hole surrounded by a uniformly
rotating perfect-fluid torus of constant energy density $\rho$.
The pressure, density and four-velocity $u=u^t(T+\Omega Z)$ inherit
both symmetries. The dominant energy condition requires $|p|\le\rho$
throughout the torus.

Dyba, Kulczycki and Mach~\cite{DybaKulczyckiMach2020} constructed
differentially rotating tori with polytropic equation of state
$p=K\rho_0^\Gamma$, where $\rho_0$ is the rest-mass density. For
$\Gamma=4/3$ or $5/3$ the total energy density satisfies
$\rho=\rho_0+p/(\Gamma-1)\ge p\ge0$, giving the dominant energy
condition. One of their examples with $\Gamma=4/3$ has a separate
toroidal ergoregion.
\par\endgroup

\end{document}